%% file: main.tex
\documentclass[lettersize,journal]{IEEEtran}

\newif\ifsubmission
\submissionfalse   

\newcommand{\versionswitch}[2]{\ifsubmission #1\else #2\fi}

\input{definitions}

\begin{document}

\title{A Parametric Disjunctive Normal Form for Sampling-Based Kinodynamic Planning under Signal Temporal Logic}

\author{\versionswitch
  {Anonymous Authors%
   \thanks{Author names and affiliations withheld for double-anonymous review.}}
  {Gregorio Marchesini, Nicola De Carli, and Dimos V. Dimarogonas%
   \thanks{The authors are with the Division of Decision and Control Systems,KTH Royal Institute of Technology, Stockholm, Sweden.\\
   This work was supported by the WASP NEST DISCOWER project, the
Digital Futures/VINNOVA I-SEE project, the Swedish Foundation for
Strategic Research (SSF), the Knut and Alice Wallenberg (KAW) Foundation,
and the Swedish Research Council (VR).}}
}
\markboth{Journal of \LaTeX\ Class Files,~Vol.~14, No.~8, August~2021}%
{Shell \MakeLowercase{\textit{et al.}}: A Sample Article Using IEEEtran.cls for IEEE Journals}


\maketitle

\begin{abstract}
\input{sections/abstract}
\end{abstract}


\section{Introduction}\label{sec:intro}
\input{sections/introduction}

\section{Preliminaries}\label{sec:preliminaries}
\input{sections/preliminaries}

\section{Problem Formulation}\label{sec:problem}
\input{sections/problem_formulation}

\section{Step 1: Disjunctive Normal Form in STL}\label{sec:dnf}
\input{sections/dnf_conversion}

\section{Step 2: From DNF to time-varying sets}\label{sec:tvs}
\input{sections/tvs}

\section{Step 3: Kpiece Planner}\label{sec:kpiece}
\input{sections/kpiece_planner_sa}


\section{Numerical Experiments}\label{sec:numerical experiments}
\input{sections/simulation}

\section{Conclusion}
\input{sections/conclusion}

\input{sections/appendix}
\bibliographystyle{IEEEtran}
\bibliography{biblio}

\end{document}

%% file: definitions.tex
\usepackage{amsmath,amsfonts}
\usepackage{algpseudocode}
\usepackage{algorithm}
\usepackage{array}
\usepackage[caption=false,font=normalsize,labelfont=sf,textfont=sf]{subfig}
\usepackage{textcomp}
\usepackage{stfloats}
\usepackage{url}
\usepackage{verbatim}
\usepackage{graphicx}
\usepackage{cite}
\usepackage{tikz}
\usetikzlibrary{trees, positioning,arrows.meta, calc, shapes.geometric, fit,
    backgrounds}
\usepackage{booktabs}
\usepackage{multirow}
\usepackage{tabularx}
\usepackage{bm}
\usepackage{mathtools}
\usepackage{xcolor}
\usepackage{tcolorbox}
\usepackage{amsthm}
\usepackage{amssymb}
\usepackage{array}
\usepackage{hyperref}

\usepackage{todonotes}

\newtcolorbox{graybox}{
    colback=gray!20,
    colframe=gray!20,
    arc=0mm,
    top=0mm,
    bottom=0mm,
    left=0mm,
    right=0mm,
    boxsep=0mm,    
}

\renewcommand{\vec}[1]{\bm{#1}}

\newcommand{\true}{\top}
\newcommand{\false}{\bot}

\newcommand{\DNF}{\mathrm{DNF}}

\theoremstyle{plain} 
\newtheorem{problem}{\textbf{Problem}}
\newtheorem{proposition}{\textbf{Proposition}}
\newtheorem{definition}{\textbf{Definition}}

\theoremstyle{definition} 
\newtheorem{remark}{\textbf{Remark}}
\newtheorem{example}{\textbf{Example}}

\newcommand{\horizon}{\text{hr}}
\newcommand{\StateSetFree}{\mathbb{X}_{\text{free}}}
\newcommand{\changeto}{\rightrightarrows}

\newcommand{\bb}{\mathfrak{b}}
\newcommand{\config}{\vec{x}}

\newcommand{\Output}{\vec{y}}
\newcommand{\Input}{\vec{u}}
\newcommand{\OutputSet}{\mathbb{Y}}
\newcommand{\InputSet}{\mathbb{U}}
\newcommand{\StateSet}{\mathbb{X}}
\newcommand{\OutputWorkspace}{\mathbb{Y}_{\text{ws}}}

\newcommand{\parent}{\text{parent}}
\newcommand{\child}{\text{child}}

\newcommand{\tlower}{\underline{t}}
\newcommand{\tupper}{\bar{t}}
\newcommand{\maxiter}{\text{it}_{\text{max}}}
\newcommand{\iter}{\text{it}}
\newcommand{\cell}{\text{cell}}
\newcommand{\outputdim}{n_{y}}

\newcommand{\term}{\phi^{\land}}
\newcommand{\tree}{\text{Tree}}

\newcommand{\defined}{\,:\,}
\newcommand{\taupar}{\vec{\tau}}
\newcommand{\tvsland}{\mathcal{B}^{\land}}

\algdef{SE}[MATCH]{Match}{EndMatch}[1]
    {\textbf{match} #1 \textbf{with}}
    {\textbf{end match}}

\algnewcommand{\Case}[2]{%
    \State \textbf{case} $#1$:
    $\mathcal R \gets \mathcal R_{#2}$%
}



%% file: sections/abstract.tex
We propose a sampling-based motion planner for nonlinear dynamical systems subject to Signal Temporal Logic (STL) specifications and input constraints. Our approach first transforms a given STL specification into a sound parametric Disjunctive Normal Form (DNF) through a finite sequence of formula transformations. The resulting representation enables the identification and pruning of logically and dynamically infeasible alternatives. Each remaining DNF term is then translated into a time-varying feasible set whose satisfaction guarantees satisfaction of the original STL specification. Building on this representation, we develop a variant of the Kinodynamic Planning by Interior-Exterior Cell Exploration (KPIECE) algorithm that incrementally constructs dynamically feasible trajectories guided by the STL-induced constraints. The proposed framework avoids mixed-integer formulations and convex workspace decompositions while allowing parallel exploration of alternative task realizations. Numerical experiments involving a quadrotor, a differential-drive robot, and a seven-degree-of-freedom manipulator demonstrate its applicability to nonlinear robotic systems. Comparisons with existing STL planning methods further illustrate its computational performance.

%% file: sections/introduction.tex
Robotic missions often involve requirements not only on where a robot should move, but also on when and for how long certain conditions must be satisfied. Signal Temporal Logic (STL) \cite{maler2004monitoring} provides a formal framework for expressing such spatiotemporal requirements, including deadlines, ordered tasks, and recurring objectives. However, synthesizing trajectories satisfying these specifications while accounting for nonlinear dynamics, actuation limits, and obstacle avoidance remains computationally challenging \cite{tumova2026temporal}.

\paragraph*{\textbf{Related Work}}
Motion planning and control under Signal Temporal Logic specifications have been approached through different paradigms (see \cite{tumova2026temporal} for a
recent overview). Mixed-integer programming is among the most established approaches to STL trajectory synthesis \cite{first_mpc_stl,sadraddini,kurtz2022mixed,planningcbf_milp,joris_temporally_robust}. By introducing binary variables to encode the logical structure of STL specifications, these methods formulate the planning problem as a mixed-integer linear or convex program. While these methods provide a systematic way to enforce STL specifications, their computational complexity can increase significantly with the formula size and planning horizon, limiting their scalability. A second class of approaches formulates STL planning as a trajectory optimization problem to find trajectories minimizing the STL quantitative robustness semantics \cite{fainekos2009robustness}. Namely, gradient-based solvers are enabled by approximate/exact smooth reformulations of the robust semantics \cite{gilpin2020smooth,kurtz2020trajectory,mehdipour2019arithmetic,exact_smooth_reformulation_stl}, while other methods rely on sequential convex and convex--concave programming \cite{takayama2025stlccp,uzun2026successive}, penalty-based block-coordinate optimization \cite{vlahakis2026multi}, ADMM \cite{pries2026fast}, or piecewise B\'ezier parameterizations that enforce continuous-time satisfaction \cite{yuan2024signal,joris_temporally_robust}. The resulting problems are generally nonconvex, with a strong dependence on the initial trajectory. The framework of Graphs of Convex Sets (GCS) \cite{marcucci2023motion} has been recently proposed to mitigate this sensitivity by casting planning as a shortest-path problem over interconnected convex regions covering the planning workspace \cite{de2026stl,chen2026signal,you2026motion}. However, constructing a suitable convex decomposition can be costly in complex or high-dimensional environments. Learning-based methods have also been explored to tackle the problem, mainly leveraging differentiable STL semantics to learn planning policies via backpropagation \cite{leung2023backpropagation,meng2023signal} or via diffusion models \cite{liu2026zero,eappen2026generalizable}. While these methods enable online planning, they require intensive offline training, and performance may degrade for tasks, environments, or dynamics not explored during training. A third line of work, also related to the present approach, recasts STL planning within feedback-control frameworks using tools such as Control Barrier Functions and Prescribed Performance Control \cite{lindemann2025formal,maria,rousseas2026operator}. These methods are well suited for planning in reactive dynamic environments \cite{rousseas2026feasibility}, dealing with nested formulas \cite{xiao_stl,rousseas2026operator}, and operating within small online computational budgets \cite{rousseas2026feasibility,sewlia2023cooperative}. However, their application to high-order nonlinear dynamics with input constraints and within cluttered environments remains challenging. Sampling-based methods provide a complementary approach by constructing the trajectory incrementally rather than optimizing it as a whole \cite{valise_sampling,ilyes2023stochastic,sewlia2023cooperative,linard2023real}. While these methods scale to nonlinear systems \cite{valise_sampling}, a challenge arises in that they require a notion of partial task satisfaction to build a satisfying trajectory incrementally. This problem has been addressed by defining notions of partial satisfaction \cite{chatrola2025multi,ahmad2026rrt,vasile2020reactive,karlsson2020sampling,linard2023real}, or, similar to the present work, by recasting task specifications as time-varying constraints \cite{myrrt} following the control-theoretic framework proposed in \cite{lindemann2025formal}. 
\paragraph*{\textbf{Contributions}}
We propose STL-KPIECE, a sampling-based framework for planning trajectories of nonlinear dynamical systems subject to bounded-time STL specifications and input constraints. We select KPIECE to navigate the workspace in the presence of obstacles, while we recast the STL tasks into a set of time-varying constraints to guide planner exploration toward task satisfaction. We do not require neither an initial trajectory guess nor a convex decomposition of the collision-free workspace. In particular, we list the following contributions: \\
\textbf{1)} Our main contribution is a sound transformation of continuous-time STL specifications into a parametric Disjunctive Normal Form (DNF), which terminates after finitely many rewriting operations. This transformation decomposes the original specification $\phi$ into a disjunction of alternative conjunctive specifications,
$\psi_{\DNF} = \lor_{j=1}^{N} \phi^{\land}_{j}$,
such that satisfying any one of the specifications $\phi^{\land}_{j}$ guarantees satisfaction of $\phi$. The resulting representation exposes alternative ways of satisfying the original task and provides a systematic basis for treating them as separate planning problems. In particular, each task $\phi^{\land}_{j}$ can be recast as a convex set of time-varying constraints $\mathcal{B}(t)$ through the solution of a convex program. This connects the logical decomposition to a set-based representation suitable for trajectory planning, while allowing the alternative tasks to be addressed independently and in parallel.\\
\textbf{2)} Building on this transformation, we develop a variant of KPIECE~\cite{kpiece} to plan trajectories for nonlinear dynamical systems under STL specifications in obstacle-cluttered environments. The planner integrates the time-varying constraints related to each conjunctive task into incremental sampling-based exploration, while enforcing input and collision avoidance constraints. By the disjunctive structure of $\psi_{\DNF}$, parallel planning over alternative task realizations is naturally enabled.\\
\textbf{3)} We evaluate the resulting framework on three reference nonlinear systems: a quadrotor, a differential-drive robot, and a seven-degree-of-freedom manipulator. Comparisons with existing planners demonstrate comparable performance on a set of standard problems proposed in~\cite{kurtz2022mixed}.

Compared to~\cite{myrrt}, the central advance is the systematic transformation of STL specifications into a parametric DNF, removing the assumption that specifications are supplied in this form. Building on this representation, we also extend the planning framework to nonlinear dynamics and enable parallel exploration of alternative task representations.
\paragraph*{\textbf{Organization}} In Sections \ref{sec:preliminaries} and \ref{sec:problem} we provide preliminaries and problem formulation. In Section \ref{sec:dnf} we develop our DNF transformation for STL formulas based on the notion of parametric formulas, while in Section \ref{sec:tvs} we define the approach we consider to compute time-varying constraints to satisfy the given formulas. Finally, in Section \ref{sec:kpiece} we propose our STL-KPIECE planner, followed by Section \ref{sec:numerical experiments} where we show numerical experiments showcasing the performance of our solver against state-of-the-art methods. 
\paragraph*{\textbf{Notation}} Bold letters denote column vectors and capital letters indicate matrices and sets. The sets $\mathbb{N}$, $\mathbb{Z}$, $\mathbb{R}$ and $\mathbb{R}_{\geq 0}$ represent natural, integer, real, and non-negative real numbers, respectively. $\top$ and $\bot$ denote logical \textit{True} and \textit{False}. For a set $\mathcal{S}$, $|\mathcal{S}|$ denotes the cardinality. Standard 2-norm, 1-norm, and $\infty$-norm are denoted as $\|\vec{x}\|$,$\|\vec{x}\|_1$, $\|\vec{x}\|_{\infty}$, respectively. Vector inequalities $A\vec{x} \leq \vec{b}$ with $\vec{x} \in \mathbb{R}^n$, $A\in \mathbb{R}^{p\times n}$ and $\vec{b} \in \mathbb{R}^p$ are interpreted element-wise. We refer to a set $\mathcal{P} = \{\vec{x} \in \mathbb{R}^n \mid A \vec{x}\leq \vec{b} \}$ as a \textit{polyhedron}. For a vector $\vec{y}\in \mathbb{R}^{n}$, then $\vec{y}_j$ represents its $j$-th component.

%% file: sections/preliminaries.tex
Let the second-order nonlinear dynamics
\begin{equation}\label{eq:single agent dynamics}
\ddot{\config}(t) = f(\config(t), \dot{\config}(t),\Input(t)), 
\end{equation}
where $\config \in \mathbb{X} \subset \mathbb{R}^{n_x}$ represents the system 
configuration, $\dot{\config} \in \dot{\mathbb{X}} \subset \mathbb{R}^{n_x}$ represents the system velocity (or twist), and $\Input  \in \mathbb{U} \subset \mathbb{R}^{n_u}$ represents the system input. Here $\config$ could represent, for example, the joint space of a manipulator, the vector $\dot{\config}$ represents the joint velocity, and $\vec{u}$ represents the joint torques. By this analogy, the set $\mathbb{X}$ might represent the set of allowed joint angles for a manipulator, the set $\dot{\mathbb{X}}$ represents the maximum joint velocities, while $\mathbb{U}$ represents the allowed joint torques.  We assume the sets $\mathbb{X}$, $\dot{\mathbb{X}}$ and $\InputSet$ are compact, and under a measurable and bounded control input signal $\Input : [t_0,t_1] \rightarrow \mathbb{U}$ the system admits a unique solution given by the absolutely continuous function $\config : [t_0,t_1] \rightarrow \mathbb{R}^{n_x}$ satisfying \eqref{eq:single agent dynamics} with initial state $(\config_0, \dot{\config}_0) \in \mathbb{X} \times \dot{\mathbb{X}}$.  

\subsection{Signal Temporal Logic}
Signal Temporal Logic (STL) is a continuous-time predicate logic to define temporal specifications on \textit{output signals} from \eqref{eq:single agent dynamics}. For instance, for a robotic manipulator, a system output could be the end-effector position and velocity given by the forward kinematics. Formally, an output is the mapping 
\begin{equation}\label{eq:output}
\vec{y} =\vec{y}(\config, \dot{\config}),
\end{equation}
where we assume that $\vec{y} : \mathbb{X}\times \dot{\mathbb{X}} \rightarrow \mathbb{Y} \subseteq \mathbb{R}^{n_y}$, $n_y\geq 1$, is continuously differentiable in its arguments, and $\mathbb{Y}$ is a compact set (since $\vec{y}$ is continuous and $\mathbb{X}$, $\dot{\mathbb{X}}$ are compact). Together with the output space $\mathbb{Y}$, we define the \textit{output workspace} $\OutputWorkspace \subset \mathbb{Y}$  
\begin{equation}
\OutputWorkspace := \{ \vec{y}\in \mathbb{Y} \mid -\bar{y}_{j} \leq \vec{y}_{j} \leq \bar{y}_{j}, \forall j = 1, \ldots, n_y \},
\end{equation}
where $\bar{y}_{j}$ is a bound for each coordinate $\vec{y}_{j}$.  We will plan trajectories for the system \eqref{eq:single agent dynamics} whose output lies in $\OutputWorkspace$.

The first element to define STL is a set of output \textit{linear predicate functions} $\{h_i(\Output)\}_{i = 1}^{n_p}$, $h_i: \mathbb{Y} \rightarrow \mathbb{R}$, with $n_p\geq 1$, 
\begin{equation}\label{eq:general form predicate}
h_i(\Output)  :=\vec{d}_i^\top \Output +c_i,\\
\end{equation}
for $\vec{d}_i \in \mathbb{R}^{\outputdim}$ and $c_i \in \mathbb{R}$. The corresponding \textit{predicate set} is
\begin{equation}\label{eq:general predicate set}
\mathcal{H}_i := \{\Output \in \OutputSet \mid h_i(\Output) > 0\}.
\end{equation}
representing a region of interest for planning. For example, if we consider that the output $\vec{y}(\vec{x}) = [y_x(\vec{x}),y_y(\vec{x}),y_z(\vec{x})] \in \mathbb{R}^3$ is the position of a manipulator's end-effector given by the joint angles $\vec{x}$, then the predicate function $h = [0,0,1]^\top \vec{y} + c$, represents all the positions of the end-effector such that $y_z > c$. Membership in $\mathcal{H}_i$ is encoded by the Boolean predicate 
$$
\mu_i(\Output) :=\left\{
\begin{array}{ll}
\true &\text{if} \; h(\Output) > 0 \\
\false &\text{if} \; h(\Output)<0 \\
\text{Undefined}&\text{if} \; h(\Output)=0 \\
\end{array}\right. 
$$
where we leave the predicate undefined for $h(\Output)=0$.

The second element of STL is a \textit{grammar} to define specifications from the composition of predicates and operators \cite{maler2004monitoring}:
\begin{equation}\label{eq:general fragment}
\phi::= \top \mid  \mu \mid \neg \phi \mid \phi_1 U_{[a,b]} \phi_2 \mid  \phi_1 R_{[a,b]} \phi_2   \mid \phi_1 \land \phi_2,\\
\end{equation}
where $U$ and $R$ are the temporal \textit{until} and \textit{release} operators, with time interval $[a,b] \subset \mathbb{R}_{\geq 0}$. The operators $\neg$ and $\land$ represent logical negation and conjunction operators. The disjunction operator $\lor$  derives from these by De Morgan's laws as $\phi_1 \lor \phi_2 = \neg (\neg \phi_1 \land \neg \phi_2)$. The temporal \textit{always} and \textit{eventually} operators derive from the \textit{until} as $ G_{[a,b]}\phi \equiv \neg(\top U_{[a,b]} \neg \phi)$ and  $F_{[a,b]}\phi \equiv \top U_{[a,b]} \phi$, respectively.

Finally, the semantics of STL determine whether an output signal $\Output:[t_0,t_1]\rightarrow\OutputSet$ satisfies a given formula $\phi$. Namely, let $(\Output,t)\models \phi$ denote that the signal $\Output$ satisfies $\phi$ from the \textit{reference time} $t\in [t_0,t_1]$, then the Boolean semantics of STL are recursively defined as \cite{maler2004monitoring}:
\begin{subequations}\label{eq:boolean semantics}
\begin{align}
(\Output,t)\models \mu_i
&\Leftrightarrow h_i(\Output(t))>0,
\label{eq:predicate boolean}\\
(\Output,t)\models \neg\phi
&\Leftrightarrow (\Output,t)\not\models\phi,
\label{eq:negation boolean}\\
(\Output,t)\models \phi_1\wedge\phi_2
&\Leftrightarrow
(\Output,t)\models\phi_1
\;\land\;
(\Output,t)\models\phi_2,
\label{eq:conjunction boolean}\\
(\Output,t)\models G_{[a,b]}\phi
&\Leftrightarrow
\forall \tau \in [a,b] :
(\Output,t+\tau)\models\phi,
\label{eq:always boolean}\\
(\Output,t)\models F_{[a,b]}\phi
&\Leftrightarrow
\exists \tau \in [a,b] :
(\Output,t+\tau)\models\phi,
\label{eq:eventually boolean}\\
(\Output,t)\models \phi_1 U_{[a,b]}\phi_2
&\Leftrightarrow
\exists \tau\in[a,b] : \\
&\hspace{-1.1cm}\Big[
(\Output,t)\models F_{[\tau,\tau]}\phi_2
\;\land\;
(\Output,t)\models G_{[0,\tau]}\phi_1
\Big],\notag
\label{eq:until boolean}\\
(\Output,t)\models \phi_1 R_{[a,b]}\phi_2
&\Leftrightarrow
\forall \tau\in[a,b] :\\
&\hspace{-1.1cm}\Big[
(\Output,t)\models F_{[\tau,\tau]}\phi_2
\;\lor\;
(\Output,t)\models F_{[0,\tau]}\phi_1
\Big]\notag,
\label{eq:release boolean}
\end{align}
\end{subequations}
as we recall that for a singleton interval $[\tau,\tau],\;\tau \in \mathbb{R}_{\geq 0}$:
\begin{equation}\label{eq:singleton trick}
(\Output,t+\tau) \models \phi \Leftrightarrow (\Output,t) \models G_{[\tau,\tau]}\phi \Leftrightarrow (\Output,t) \models F_{[\tau,\tau]}\phi.
\end{equation}

\subsection{Formula tree}
\begin{figure}[b]
\centering
\input{images/tree_image}
\caption{Formula tree $\tree(\mathcal{V}(\phi),\mathcal{E}(\phi))$ for $\phi = G_{[a,b]} ( F_{[c,d]} \mu_1 \land (\mu_2 U_{[e,f]} (G_{[g,h]}\mu_3)))$, and an example subformula $\phi_v$ in gray.}
\label{fig:formula-tree}
\end{figure}
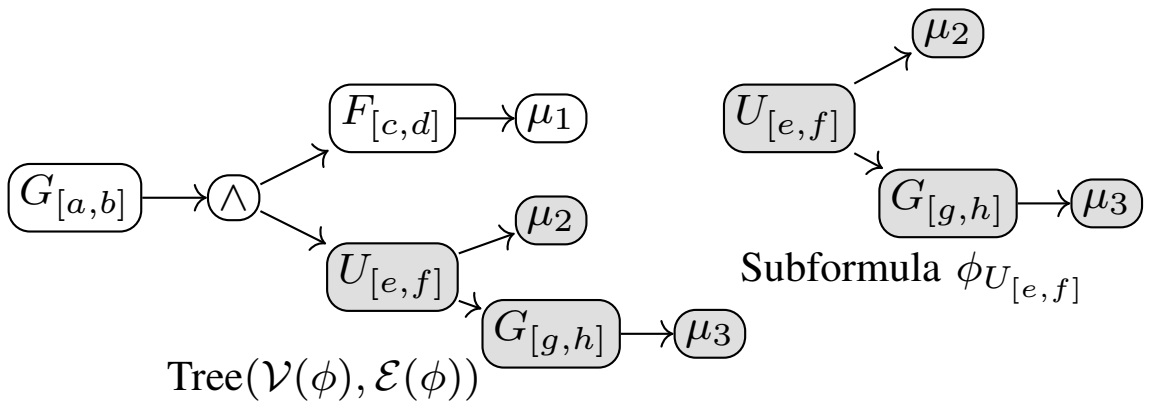

By the recursive structure of the grammar in \eqref{eq:general fragment}, any formula $\phi$ can be represented as a rooted tree \cite{rousseas2026operator,xiao_stl} (see Fig.~\ref{fig:formula-tree}). We define such tree as the tuple $\tree(\mathcal{V}(\phi),\mathcal{E}(\phi))$ where $\mathcal{V}(\phi) = \mathcal{V}_{\text{bool}}(\phi) \cup \mathcal{V}_{\text{temp}}(\phi) \cup \mathcal{V}_{\text{pred}}(\phi)$ is the set of vertices corresponding to Boolean operators ${\land,\lor,\neg}$, temporal operators ${U,G,F,R}$, and predicates, respectively. Each vertex represents a distinct occurrence of an operator or predicate in $\phi$. The directed edge set $\mathcal{E}(\phi)\subseteq\mathcal{V}(\phi)\times\mathcal{V}(\phi)$ connects each operator to its operands, with predicates forming the leaf vertices. For any vertex $v \in \mathcal{V}(\phi)$, let $\phi_v$ denote the subformula rooted at $v$, i.e., the subformula represented by the subtree consisting of $v$ and all its descendants (see right side of Fig.~\ref{fig:formula-tree}). Let $\mathcal{L}(v,\phi)$ denote the subset of predicates $\{\mu_i\}$, with $\mu_i \in \mathcal{V}_{\text{pred}}(\phi_v)$, appearing in the subformula $\phi_v$. We define the \emph{predicate distance} of the node $v$ in $\phi$ as 
\begin{equation}
\label{eq:predicate-distance-formula}
d(v,\phi) := \max_{\mu \in\mathcal{L}(\phi,v)} \operatorname{dist}(v,\mu) \in \mathbb{N},
\end{equation}
where $\operatorname{dist}(v,\mu)$ is the maximum number of edges along a directed path from $v$ to a predicate vertex corresponding to an occurrence of $\mu$ in $\phi_v$. We give an example to clarify these proposed concepts:
\begin{example}
Consider the formula tree represented in Fig.~\ref{fig:formula-tree}. We have
$\mathcal{L}(G_{[a,b]},\phi)=\{\mu_1,\mu_2,\mu_3\}$ and
$d(G_{[a,b]},\phi)=4$. Similarly,
$\mathcal{L}(U_{[e,f]},\phi)=\{\mu_2,\mu_3\}$ and
$d(U_{[e,f]},\phi)=2$.
\end{example}

\subsection{Main Assumptions}

In the presentation, we assume all time intervals $[a,b] \subset \mathbb{R}$ in a formula $\phi$ to be bounded with $0 \leq a \leq b$. We introduce the \textit{time horizon} of $\phi$ as \cite{maler2004monitoring}:
\begin{subequations}\label{eq:horizon times}
\begin{align}
&\hspace{-0.24cm}\horizon(\mu_i) = 0, \;\; \horizon(\neg \phi) = \horizon(\phi), \\
&\hspace{-0.24cm}\horizon(\phi_1 T_{[a,b]} \phi_2) = \max\{\horizon(\phi_1),\horizon(\phi_2)\}  + b, T\in \{U,R\}\\
&\hspace{-0.24cm}\horizon(\phi_1 \star \phi_2) = \max\{\horizon(\phi_1), \horizon(\phi_2)\}, \; \star \in \{\land, \lor\}.
\end{align}
\end{subequations}
The time horizon $\horizon(\phi)$ characterizes the maximum future interval required to evaluate \(\phi\).

Second, we assume a coordinate-wise output rate upper bound is known for each output component as 
\begin{equation}\label{eq:output max}
\dot{\bar{y}}_j \geq \max_{(\config,\dot{\config},\vec{u})\in \mathbb{X}\times \dot{\mathbb{X}}\times \mathbb{U}} |\dot{\vec{y}}_j(\vec{x},\dot{\vec{x}},\vec{u})|
\end{equation}
for all $j=1, \ldots, n_y$, such that we let an output rate workspace
\begin{equation}\label{eq:output rate bound}
    \dot{\mathbb{Y}}_{\mathrm{ws}} := \{ \dot{\vec{y}} \in \mathbb{R}^{n_y} \mid  - \dot{\bar{y}}_j \leq \dot{\vec{y}}_j \leq  \dot{\bar{y}}_j,\; \forall j = 1, \ldots, n_y  \}.
\end{equation}
These bounds will be used to derive lower bounds on the time required to transition between predicate sets. Computing the exact maximum output rates on the right-hand side of \eqref{eq:output rate bound} may be challenging for general nonlinear dynamics, since this is a non-convex optimization problem with several potential local minima. This is why we only assume knowledge of a conservative upper bound $\dot{\bar{y}}_j$.

%% file: images/tree_image.tex
\begin{tikzpicture}[
    scale=0.75,
    grow=right,
    level distance=1.4cm,
    level 1/.style={sibling distance=2.0cm},
    level 2/.style={sibling distance=1.4cm},
    level 3/.style={sibling distance=1.cm},
    level 4/.style={sibling distance=1.0cm},
    every node/.style={
        draw,
        rounded corners,
        inner sep=2pt,
        font=\footnotesize
    },
    edge from parent/.style={
        draw,
        ->,
    },
    hl/.style={fill=gray!25}  
]

\node at (0,0) {$G_{[a,b]}$}
    child {
        node {$\land$}
        child {
            node[hl] {$U_{[e,f]}$}
            child {
                node[hl] {$G_{[g,h]}$}
                child {
                    node[hl] {$\mu_3$}
                }
            }
            child {
                node[hl] {$\mu_2$}
            }
        }
        child {
            node {$F_{[c,d]}$}
            child {
                node {$\mu_1$}
            }
        }
    };

\begin{scope}[level 1/.style={sibling distance=1.5cm}]
\node[hl] at (6.3,0.7) {$U_{[e,f]}$}
    child {
        node[hl] {$G_{[g,h]}$}
        child {
            node[hl] {$\mu_3$}
        }
    }
    child {
        node[hl] {$\mu_2$}
    };
\end{scope}

\node[draw=none, font=\footnotesize] at (2.2,-1.6) {$\tree(\mathcal{V}(\phi),\mathcal{E}(\phi))$};
\node[draw=none, font=\footnotesize] at (7.4,-.7) {Subformula $\phi_{U_{[e,f]}}$};

\end{tikzpicture}

%% file: sections/problem_formulation.tex
\begin{figure}[th!]
    \centering
    \includegraphics[width=\linewidth]{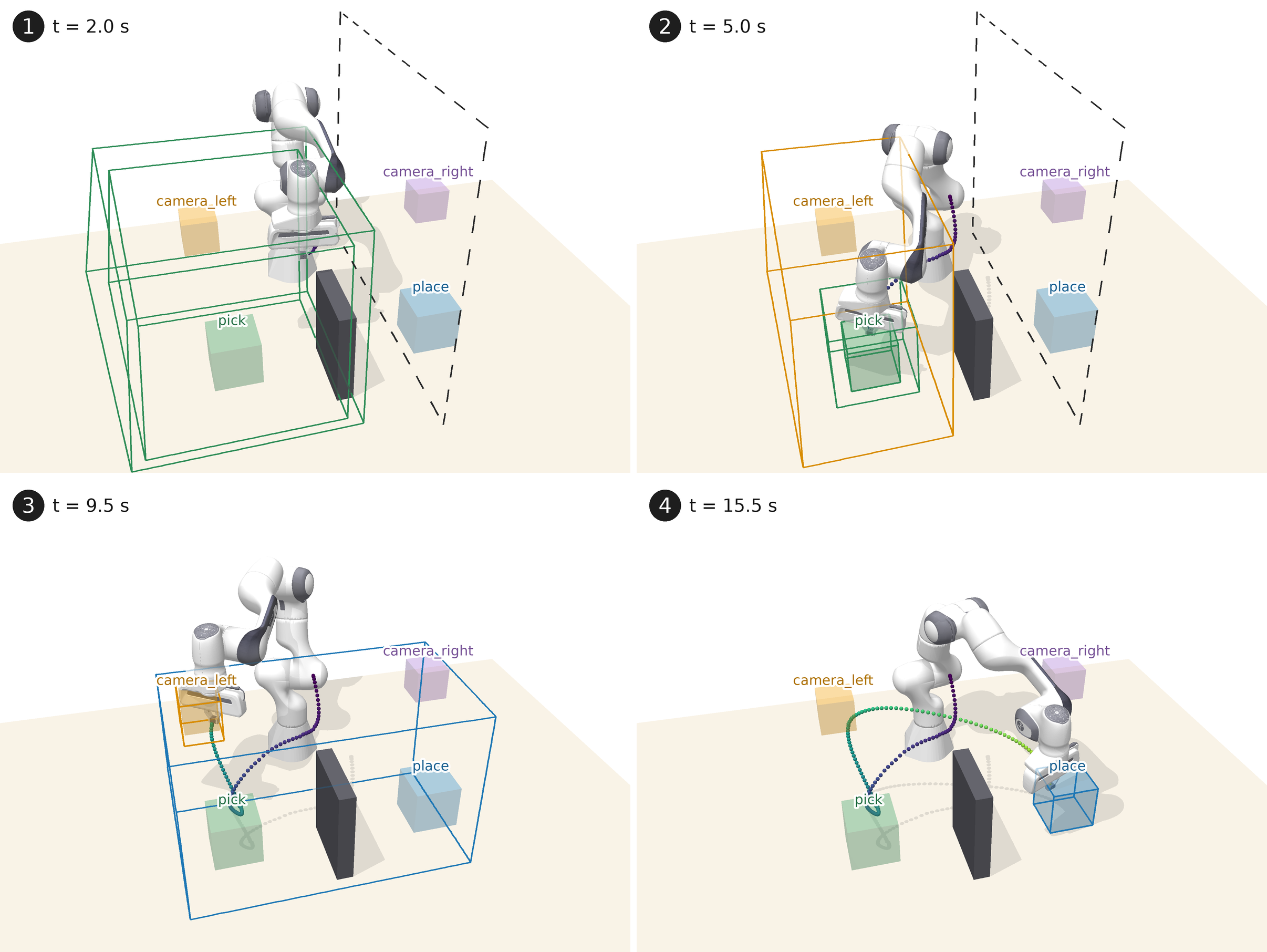}
    \caption{Simulation of 7-DOF Franka Panda arm satisfying the task $\phi =F_{[1,6]}G_{[0,1]} \mathit{pick} \land(\lnot\mathit{place}\,U_{[0,7]}\mathit{pick}) \land F_{[7,15]}G_{[0,1]} \mathit{place} \land
      \big(F_{[2,15]}\mathit{camera\_left}\lor F_{[2,15]}\mathit{camera\_right}\big)$ using STL-KPIECE. Colored boxes represent the time-varying sets guiding the satisfaction of the task. video: \versionswitch
  {(videos attached)}
  {\url{https://youtu.be/puDJAFMPj38}.} 
      }
    \label{fig:placeholder}
\end{figure}

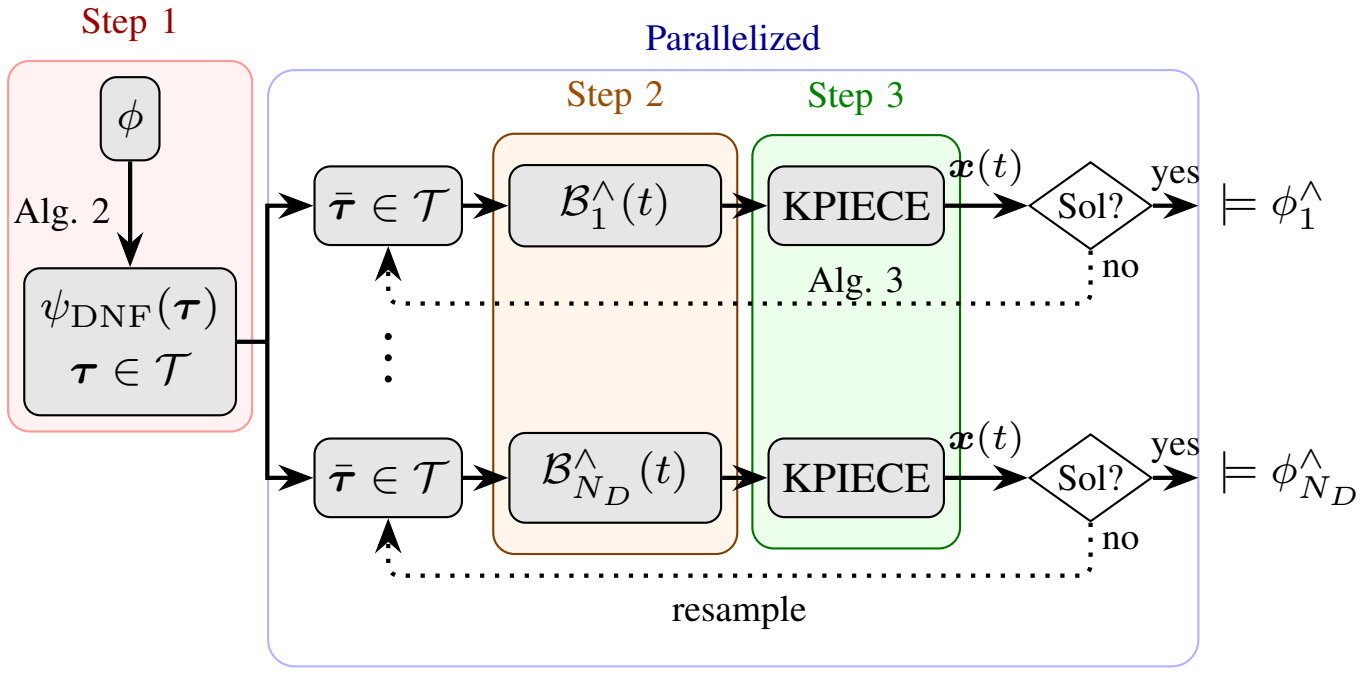
\begin{figure}
    \centering
    \input{images/method_pic.tex}
    \vspace{-7mm}
    
    \caption{Overview of the proposed STL-KPIECE framework. The original STL specification is transformed into a parametric DNF (Alg.\ref{alg:dnf-conversion}), whose terms are processed independently. For each term and sampled timing parameters, a time-varying feasible set is constructed to guide the STL-KPIECE planner (Alg.~\ref{alg:stl-kpiece}). Unsuccessful attempts trigger parameter resampling, while independent planning problems can be executed in parallel.}
\label{fig:parallel-stl-kpiece}
\end{figure}

Consider an initial condition $(\config_0,\dot{\config}_0)$ for system \eqref{eq:single agent dynamics} and an STL formula $\phi$ to be satisfied from the initial time $t_0 = 0$. Let $\mathbb{O}_k\subseteq\mathbb{X}$, $k=1,\ldots,n_o$, with $n_o\geq0$, denote obstacle regions to be avoided by the configuration $\vec{x}$, such that we defined the \textit{free} configuration space $\mathbb{X}_{\mathrm{free}}:= \mathbb{X}\setminus \cup_{k}\mathbb{O}_k$. We address the following planning problem.
\begin{problem}\label{prob:problem 1}
    Define an algorithm that returns a configuration and output trajectories $\config : [0,\tau] \rightarrow \mathbb{X}_{\mathrm{free}}$, $\vec{y}(t)= \vec{y}(\config(t),\dot{\config}(t))\in \OutputWorkspace$ , $\tau \leq \horizon(\phi)$, such that $(\vec{y},0) \models \phi$.
\end{problem}
Note that we have treated the STL specifications and collision avoidance as separate objectives, since the collision avoidance objective is generally a non-convex constraint over the system configuration $\config$, while we will aim at transforming the STL constraints into a set of convex constraints over the system output $\vec{y}$.
With these settings, our methodology to solve Problem \ref{prob:problem 1} follows three steps and is graphically represented in Fig.~\ref{fig:parallel-stl-kpiece}.

\emph{\underline{Step 1: Parametric DNF transformation.}}
We synthesize what we call a \textit{parametric formula} $\psi_{\DNF}(\vec{\tau})$, with $\vec{\tau} \in \mathcal{T}$ being a set of parameters that parameterize the time intervals $[a(\taupar),b(\taupar)]$ of the temporal operators within $\psi_{\DNF}(\vec{\tau})$, such that $a(\taupar),b(\taupar)$ are affine functions of $\taupar$. The formula $\psi_{\DNF}(\vec{\tau})$ will soundly represent $\phi$: if there exists a set of parameters $\bar{\vec{\tau}} \in \mathcal{T}$ such that $(\vec{y},t) \models \psi_{\DNF}(\bar{\vec{\tau}})$, then it also holds that $(\vec{y},t) \models \phi$. In particular, $\psi_{\DNF}(\vec{\tau})$ is in \textit{Disjunctive Normal Form}.
\begin{definition}[Disjunctive Normal Form]
\label{def:dnf}
An STL formula $\psi$ is in \emph{Disjunctive Normal Form} (DNF) if it is expressed as
\begin{equation}\label{eq:dnf-definition}
\psi_{\DNF} = \bigvee_{j=1}^{N_D}\left(\bigwedge_{k=1}^{N_{j}} G_{[a_{jk},b_{jk}]}\ell_{jk}\right) =  \bigvee_{j=1}^{N_D} \phi^{\land}_{j}\\
\end{equation}
$N_D,N_{j} \geq 1$, and $\ell_{jk}\in\{\mu_{jk},\neg\mu_{jk}\}$. We refer to each formula $\phi^{\land}_{j} = \bigwedge_{k=1}^{N_{j}} G_{[a_{jk},b_{jk}]}\ell_{jk}$ as term of $\psi_{\DNF}$.
\end{definition}
Various definitions of DNF for STL appeared in previous literature \cite{de2026stl,liu2026zero,xiao_stl,myrrt}. However, no definition is considered standard since it is not generally possible (for continuous intervals $[a,b]\subseteq \mathbb{R}$) to bring a formula into DNF. A simple example consists of the formula $\phi = G_{[a,b]} \left(\bigvee_i \mu_i \right)$ which can not be brought to the form \eqref{eq:dnf-definition} since the $G$ operator can not be distributed over $\lor$. We will indeed show how suitable parameters can be introduced in such a formula to yield a parametric DNF as per Def. \ref{def:dnf}. Bringing formulas to DNF has several advantages. First, this form is recognized as being \textit{explainable} \cite{ma2020stlnet,li2023learning}: satisfaction of $\psi_{\DNF}$ is equivalent to the satisfaction of one of the alternative terms $\phi^{\land}_{j}$, where each term $\phi^{\land}_{j}$ essentially represents a sequence of predicates to be reached within a given deadline. Moreover, such a form renders planning amenable to coarse-grained parallelization  \cite{thomason2024motions}, since we can attempt to plan a trajectory in parallel for each term $\phi^{\land}_{j}$ and select the first satisfying trajectory first. Nonetheless, such an advantage comes with shortcomings since it is well known that $\psi_{\DNF}$ may contain exponentially many terms $\phi^{\land}_{j}$ \cite[Ch. 2]{biere2009handbook}. For this reason, we propose an efficient formula pruning approach that will be able to discard upfront terms $\phi^{\land}_{j}$ that are logically and dynamically infeasible using the known output rate bounds in \eqref{eq:output rate bound}.

\emph{\underline{Step 2: Time-varying set construction.}}
Given the parametric DNF $\psi_{\DNF}(\vec{\tau})=\bigvee_{j=1}^{N_D}\phi^{\land}_j(\vec{\tau})$ and a fixed parameter vector $\bar{\vec{\tau}}\in\mathcal{T}$, we synthesize a time-varying set $\tvsland_{j}(t) \subseteq \mathbb{Y}$ for each term $\phi^{\land}_{j}(\bar{\vec{\tau}})$, which is represented as a set of time-varying linear inequalities. In particular, each set is designed such that
\begin{equation}\label{eq:sat_implications}
\begin{aligned}
&\vec{y}(t) \in \tvsland_j(t),\; \forall t\in [0,\horizon(\phi^{\land}_{j}(\bar{\vec{\tau}}))] \; \Rightarrow \\
&(\vec{y},0) \models \psi_{\DNF}(\bar{\vec{\tau}}) \; \Rightarrow \; (\vec{y},0) \models \phi,
\end{aligned}
\end{equation}
thus recasting the satisfaction of $\phi$ as a time-varying output constraint for the dynamics in \eqref{eq:single agent dynamics} \cite{lindemann2025formal} (See video in Fig.~\ref{fig:placeholder}).

\emph{\underline{Step 3: STL-guided kinodynamic planning.}}
Finally, we develop a variant of the Kinodynamic Planning by Interior-Exterior Cell Exploration (KPIECE) algorithm~\cite{kpiece} to generate dynamically feasible trajectories satisfying the time-varying constraints and the obstacle constraints in $\mathbb{X}_{\mathrm{free}}$. The sets $\tvsland_j(t)$ guide the randomized sampling and trajectory expansion, while accounting for the system dynamics, input constraints, and obstacle avoidance. By~\eqref{eq:sat_implications}, any trajectory remaining within $\tvsland_j(t)$ over $[0,\horizon(\phi^{\land}_j(\bar{\taupar}))]$ satisfies the original specification $\phi$, thus providing a solution to Problem~\ref{prob:problem 1}. If a planning attempt is unsuccessful for a given parameter vector $\bar{\vec{\tau}}\in\mathcal{T}$, another vector is sampled and the procedure is repeated. Moreover, since each DNF term represents an alternative realization of the specification, the corresponding planning problems can be explored in parallel.

%% file: images/method_pic.tex
\begin{tikzpicture}[
    >=Stealth,
    font=\footnotesize,
    node distance=2mm and 3mm,
    block/.style={
        draw,
        rounded corners=3pt,
        fill=gray!20,
        minimum height=5.5mm,
        inner xsep=3pt,
        align=center
    },
    smallblock/.style={
        draw,
        rounded corners=3pt,
        fill=gray!20,
        minimum height=5.2mm,
        inner xsep=2.5pt,
        align=center
    },
    decision/.style={
        draw,
        diamond,
        aspect=1.4,
        inner sep=0.8pt,
        align=center,
        font=\scriptsize
    },
    line/.style={->, thick},
    fb/.style={->, thick, rounded corners=2pt,dotted},
    lab/.style={font=\scriptsize}
]

\node[block] (dnf)
    {$\begin{gathered}
        \psi_{\mathrm{DNF}}(\taupar)\\
        \vec{\tau}\in\mathcal T
    \end{gathered}$};

\node[block, above=7mm of dnf] (phi) {$\phi$};

\draw[line] (phi) --
    node[midway, left, lab] {Alg.~2}
    (dnf);

\coordinate (split) at ($(dnf.east)+(2mm,0)$);
\draw[thick] (dnf.east) -- (split);

\node[smallblock] (tau1)
    at ($(split)+(8mm,9mm)$)
    {$\bar{\vec{\tau}}\in\mathcal T$};

\node[smallblock, minimum width=14mm, right=3mm of tau1]
    (b1) {$\mathcal B^{\land}_1(t)$};

\node[smallblock, right=3mm of b1] (kp1)
    {KPIECE};

\node[below=0.1mm of kp1, lab] {Alg.~3};

\node[decision, right=5.5mm of kp1] (f1)
    {Sol?};

\draw[line] (split) |- (tau1.west);
\draw[line] (tau1) -- (b1);
\draw[line] (b1) -- (kp1);
\draw[line] (kp1) --
    node[midway, above, lab] {$\boldsymbol{x}(t)$}
    (f1);

\draw[line] (f1.east) -- ++(3mm,0)
    node[right,align=right]
    {$\models \phi_1^{\land}$};

\node[lab] at ($(f1.east)+(1.5mm,1.8mm)$) {yes};
\node[lab] at ($(f1.south)+(2mm,-1.2mm)$) {no};

\coordinate (c1) at ($(f1.south)+(0,-3.5mm)$);
\coordinate (d1) at (c1 -| tau1.south);

\draw[fb]
    (f1.south) -- (c1)
    -- node[midway,below,lab] {} (d1)
    -- (tau1.south);


\node[smallblock] (tauN)
    at ($(split)+(8mm,-9mm)$)
    {$\bar{\vec{\tau}}\in\mathcal T$};

\node[smallblock, minimum width=14mm, right=3mm of tauN]
    (bN) {$\mathcal B^{\land}_{N_D}(t)$};

\node[smallblock, right=3mm of bN] (kpN)
    {KPIECE};

\node[decision, right=5.5mm of kpN] (fN)
    {Sol?};

\draw[line] (split) |- (tauN.west);
\draw[line] (tauN) -- (bN);
\draw[line] (bN) -- (kpN);
\draw[line] (kpN) --
    node[midway, above, lab] {$\boldsymbol{x}(t)$}
    (fN);

\draw[line] (fN.east) -- ++(3mm,0)
    node[right,align=left]
    {$\models \phi^{\land}_{N_D}$};

\node[lab] at ($(fN.east)+(1.5mm,1.8mm)$) {yes};
\node[lab] at ($(fN.south)+(2mm,-1.2mm)$) {no};

\coordinate (cN) at ($(fN.south)+(0,-3.5mm)$);
\coordinate (dN) at (cN -| tauN.south);

\draw[fb]
    (fN.south) -- (cN)
    -- node[midway,below,lab] {resample} (dN)
    -- (tauN.south);

\node[font=\large]
    at ($(tau1.south)!0.5!(tauN.north)$)
    {$\vdots$};

\begin{scope}[on background layer]
\node[
    draw=blue!30,
    rounded corners=5pt,
    fit=(tau1)(f1)(tauN)(fN)(cN),
    inner xsep=3mm,
    inner ysep=6mm
] (parallel) {};
\end{scope}

\node[
    font=\scriptsize,
    text=blue!55!black,
    anchor=south
] at (parallel.north)
    {Parallelized};

\begin{scope}[on background layer]

\node[
    draw=red!40,
    fill=red!5,
    rounded corners=4pt,
    fit=(phi)(dnf),
    inner xsep=1mm,
    inner ysep=1mm
] (stepone) {};

\node[
    draw=orange!50!black,
    fill=orange!8,
    rounded corners=4pt,
    fit=(b1)(bN),
    inner xsep=1mm,
    inner ysep=2mm
] (steptwo) {};

\node[
    draw=green!45!black,
    fill=green!8,
    rounded corners=4pt,
    fit=(kp1)(kpN),
    inner xsep=1mm,
    inner ysep=2mm
] (stepthree) {};

\end{scope}

\node[font=\scriptsize, text=red!60!black, anchor=south]
    at (stepone.north) {Step 1};

\node[font=\scriptsize, text=orange!60!black, anchor=south]
    at (steptwo.north) {Step 2};

\node[font=\scriptsize, text=green!50!black, anchor=south]
    at (stepthree.north) {Step 3};

\end{tikzpicture}

%% file: sections/dnf_conversion.tex
A \textit{normal form} is a representation of a logical formula that makes its structure explicit. Besides DNF, an important representation is the \emph{Positive Normal Form} (PNF).
\begin{definition}[From \cite{sadraddini}]
\label{def:pnf}
An STL formula $\phi$ is in \emph{Positive Normal Form}
if every negation operator $\neg$ precedes a predicate.
\end{definition}

By Def.~\ref{def:dnf}, every DNF formula is also in PNF. To transform STL formulas into a desired normal form, we
introduce \emph{operations}.  Namely, let $\Phi$ be the set of STL formulas in the grammar \eqref{eq:general fragment}. An operation $\mathcal R:\Phi \times \mathcal{V}(\Phi)\rightarrow\Phi$ is a function that takes a formula $\phi$ and a node $v\in \mathcal{V}(\phi)$ in the formula $\phi$, and replaces the subformula $\phi_v$ rooted at $v$ with a new subformula. For example, a typical operation is 
$$
\mathcal{R} (\phi, \neg ): \; \neg(\psi_1\land\psi_2)
\changeto
\neg\psi_1\lor\neg\psi_2
$$
where we use the symbol $\changeto$ to denote that the operation $\mathcal{R}$ replaces the subformula on the left-hand side with the one on the right-hand side. This example operation is the usual De Morgan law to push the negation of a conjunction into the disjunction of negations. Informally, the operation $\mathcal{R}$ is applied to the formula $\phi$ by replacing the subformula $\phi_{\neg} = \neg(\psi_1\land\psi_2)$ rooted at a negation operator $\neg \in \mathcal{V}(\phi)$ (a node in the formula tree of $\phi$), with the subformula $\neg\psi_1\lor\neg\psi_2$. The left-hand side of an operation defines the form of the subformula $\phi_v$ that can be replaced by the operation, with the subformula on the right-hand side of the operation. Hence two operations can be defined over the same node $v \in \mathcal{V}(\phi)$ but have different left-hand sides, as they specify different replacements. 

If a given formula $\phi$ does not contain a subformula that matches the left-hand side of a given operation $\mathcal{R}$, we have reached a fixed point:
\begin{definition}
    Consider an operation $\mathcal{R}$. The formula $\phi$ is a fixed point of $\mathcal{R}$ if $\phi = \mathcal{R}(\phi,v), \; \forall v \in \mathcal{V}(\phi)$, i.e., no subformula $\phi_v$ matches the left-hand side of $\mathcal{R}$.
\end{definition}
Operations can be divided into \textit{exact} and \textit{sound}.
\begin{definition}\label{def:exact-sound}
Let $\phi_2 = \mathcal R (\phi_1,v), v\in \mathcal{V}(\phi_1)$. Then $\mathcal R$ is exact if
$(\Output,t)\models\phi_2 \Leftrightarrow(\Output,t)\models\phi_1$, and sound if $(\Output,t)\models\phi_2
\Rightarrow (\Output,t)\models\phi_1.$
\end{definition}
Exact operations preserve the semantics of the formula, whereas sound operations produce a sufficient condition for its satisfaction. 
The exact operations we consider are \cite{sadraddini}:

\begin{equation}
\tag{E1}\label{eq:neg}
\mathcal{R}(\phi, \neg ):\hspace{-0.3cm}
\begin{array}{c}
\neg G_{[a,b]}\psi \changeto F_{[a,b]}\neg\psi,\; \neg F_{[a,b]}\psi \changeto G_{[a,b]}\neg\psi,\\
\neg\bigwedge_i\psi_i \changeto \bigvee_i\neg\psi_i,\; \neg\bigvee_i\psi_i \changeto \bigwedge_i\neg\psi_i,\;\\ \neg\neg\psi \changeto \psi, \\
\neg(\psi_1U_{[a,b]}\psi_2) 
\changeto \neg\psi_1R_{[a,b]}\neg\psi_2, \\
\neg(\psi_1R_{[a,b]}\psi_2) \changeto \neg\psi_1U_{[a,b]}\neg\psi_2 \\
\end{array}
\end{equation}

\begin{subequations}
\begin{align}
\mathcal{R}(\phi, T ) \defined T_{[a,b]}T_{[c,d]}\psi
\changeto T_{[a+c,b+d]}\psi, \, T \in \{ G,F\}\tag{E2}\label{eq:squeeze}\\
\mathcal{R}(\phi, G ) \defined  G_{[a,b]}\Big(\bigwedge\nolimits_i\psi_i\Big)
\changeto \bigwedge\nolimits_iG_{[a,b]}\psi_i,\tag{E3}\label{eq:always push forward} \\
\mathcal{R}(\phi, F ) \defined F_{[a,b]}\Big(\bigvee\nolimits_i\psi_i\Big)
\changeto \bigvee\nolimits_iF_{[a,b]}\psi_i.\tag{E4}\label{eq:eventually push forward}
\end{align}
\end{subequations}
\begin{equation}\label{eq:extract-or}
\tag{E5}
\mathcal{R}(\phi, \land ) \defined \psi_1\land(\psi_2\lor\psi_3)
\changeto
(\psi_1\land\psi_2)\lor(\psi_1\land\psi_3).
\end{equation}

while a sound operation is given by
\begin{equation}
\mathcal{R}(\phi, R) \defined  \psi_1R_{[a,b]}\psi_2
\changeto
F_{[0,a]}\psi_1
\lor
G_{[a,b]}\psi_2,\label{eq:release-sound}
\tag{S1}
\end{equation}

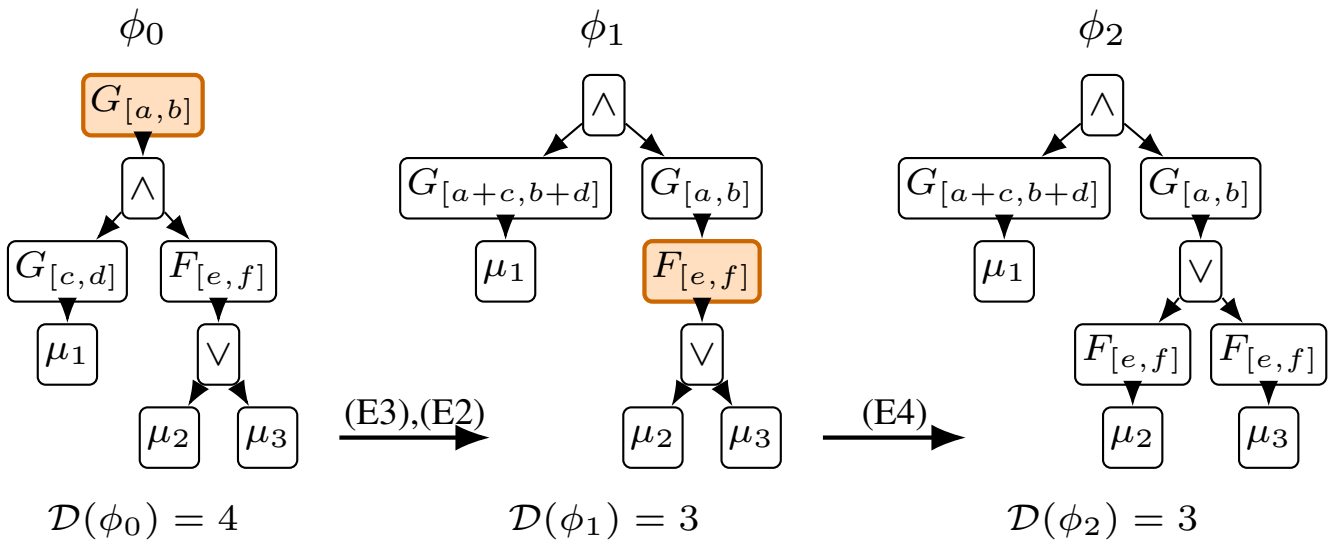
\begin{figure}[t]
\centering
\resizebox{\linewidth}{!}{%
\input{images/wide_example}
}
\caption{
Evolution of an STL formula $\phi = G_{[a,b]}(G_{[c,d]}\mu_1 \land F_{[e,f]}(\mu_2\lor \mu_3))$ under a sequence of  operations in $\mathfrak{R} = \{ \eqref{eq:squeeze},\eqref{eq:always push forward}, \eqref{eq:eventually push forward}\}$,
viewed as a discrete dynamical system. An orange node defines the root of the node to which the operations are applied. Each state $\phi_k$ is represented by its formula tree, and 
$\mathcal D(\phi_k)$ is the rank as per \eqref{eq:lyapunov cost}.
The sequence terminates at a fixed point of the rule set in $\mathfrak{R}$.}
\label{fig:formula-dynamics-fixed-point}
\end{figure}

Contrary to DNF, the reason PNF has a standard definition is that every STL formula can be brought into this form by repeatedly applying exact operations in~\eqref{eq:neg} until a fixed point of ~\eqref{eq:neg} is reached \cite[Prop. 2]{sadraddini}. By this fact,  without loss of generality, we assume every formula $\phi$ is in PNF and that for each negated predicate $\neg \mu_i$ in $\phi$, with predicate function $h_i(\vec{y}) = \vec{d}_i\vec{y} + c_i$, we have an additional predicate $\mu_i^{\neg}$ constructed from the predicate function $h_i^{\neg}(\vec{y}) = - \vec{d}_i\vec{y} -c_i$, which we can use to replace $\neg \mu_i$ with the a single predicate $\mu^{\neg}_i$. Thus, no negation appears in $\phi$ once brought in PNF.

By these considerations, the objective of this section is to define a set of exact and sound operations $\{\mathcal{R}_i\}$ and a sequence of these (Alg. \ref{alg:dnf-conversion}) that can bring any formula $\phi$ to a sound formula $\psi_{\DNF}$, which is a fixed point of our set of operations, thus paralleling the PNF result. Using a control-theoretic analogy, we can think of the initial formula $\phi$ as the initial state of a dynamical system, and an operation $\mathcal{R}$ (when applicable) as input to the system that changes its state from $\phi_k$ to $\phi_{k+1} = \mathcal{R}(\phi_k,v), v\in \mathcal{V}(\phi_k)$. Since the final DNF should only contain the operator $G$ preceding a predicate, we will need to define operations that: 1) rewrite subformulas rooted at the operators $T\in \{F,U,R\}$ as conjunctions/disjunctions of formulas rooted at a $G$ operator, 2) seek operations that can bring the always operator $G$ at a \textit{predicate distance} of 1 as per \eqref{eq:predicate-distance-formula}. Formally, the goal is to find a sequence of operations to decrease the \textit{rank function}
\begin{equation}\label{eq:lyapunov cost}
\mathcal{D}(\phi) = \max_{v_T \in \mathcal{V}_{\text{temp}}(\phi)} d(v_T ,\phi),
\end{equation}
which is the maximum distance of a temporal operator  $v_T \in \{F,U,R,G\}$ contained in the formula $\phi$ (i.e., $v_T\in \mathcal{V}_{\text{temp}}(\phi)$). In our analogy, this is equivalent to stabilizing a system toward an invariant set using a Lyapunov function. Starting from the initial formula $\phi$, we will choose sequences of operations that decrease the rank function until we reach a fixed point $\psi_{\DNF}$ for which none of the defined operations apply anymore (see Fig.~\ref{fig:formula-dynamics-fixed-point} for an example).

\subsection{Parametric formulas and operations}
The exact and sound operations introduced so far do not allow us to reduce the predicate distance for subformulas containing the temporal operator $U$, the nested operators $G_{[a,b]}F_{[c,d]}\phi$, $F_{[a,b]}G_{[c,d]}\phi$, or the patterns $F_{[a,b]} \left(\bigwedge_i\phi_i\right) , G_{[a,b]} \left(\bigvee_i\phi_i\right)$. For instance, the operation
\begin{equation}\label{eq:blocking pattern}
\mathcal{R}(\phi, F) \defined F_{[a,b]} \Big(\bigwedge\nolimits_i\psi_i\Big)
\changeto
\bigwedge\nolimits_iF_{[a,b]}\psi_i
\end{equation}
is neither exact nor sound. However, using the semantics for the $F$ operator and the relation \eqref{eq:singleton trick} we will show that 
$$
\mathcal{R}(\phi, F) \defined F_{[a,b]}\Big(\bigwedge\nolimits_i\psi_i\Big) \changeto \Big(\bigwedge\nolimits_iG_{[\eta,\eta]} \psi_i\Big) 
$$
is an exact operation if we suitably choose a time parameter $\eta \in [a,b]$. This would conveniently eliminate an operator $F$, in favour of a $G$ operator, which is desired to reach the DNF form in Def. \ref{def:dnf}. Since our current definitions of formula and operation do not allow such parameters, we introduce the notion of \textit{parametric formulas} and \textit{parametric operations}.
\begin{definition}[Parametric formula]
\label{def:parametric-formula}
A \emph{parametric formula} (p-formula) is a pair $\langle\phi(\taupar),\mathcal T\rangle$ where $\taupar=[\tau_1,\ldots,\tau_{n_\tau}]^\top\in\mathcal T$, with $n_{\tau}\geq 0$, is a parameter vector contained in a bounded polyhedral set
\begin{equation}\label{eq:linear-parameter-set}
\mathcal T=
\left\{
\taupar\in\mathbb R_{\geq0}^{n_\tau}
\mid
A\taupar\leq \vec{b}
\right\},
\end{equation}
with $A\in \mathbb{R}^{n_a\times n_\tau}$, $b \in \mathbb{R}^{n_a}$ for some $n_a \geq 0$, while the formula $\phi(\taupar)$ is such that all $G$ operators take the form $G_{[a(\taupar),b(\taupar)]}$, with affine interval bounds given as
\begin{equation}\label{eq:affine intervals}
a(\taupar)=\boldsymbol\alpha^\top\taupar+\alpha_0,
\qquad
b(\taupar)=\boldsymbol\beta^\top\taupar+\beta_0,
\end{equation}
where $\vec{\alpha},\vec{\beta} \in \mathbb{R}^{n_\tau}$, $\alpha_0,\beta_0 \in \mathbb{R}$
and $0\leq a(\taupar)\leq b(\taupar),\; 
\forall\taupar\in\mathcal T$. We say that a signal $\vec{y} : \mathbb{R}_{\geq 0} \rightarrow \mathbb{Y}$ satisfies the p-formula $\langle \phi(\taupar),\mathcal T\rangle$ at time $t$ as $(\vec{y},t) \models \langle\phi(\taupar),\mathcal T\rangle$ to mean that
\begin{equation}\label{eq:parameteric satisfaction}
\exists \taupar \in \mathcal{T} : (\vec{y},t) \models \phi(\taupar),
\end{equation}
A standard STL formula is a p-formula with $n_\tau=0$ (i.e., without parameters).
\end{definition}
In summary, a p-formula is a formula where the $G$ operators have interval bounds that are linear functions of a vector of parameters $\vec{\tau}$ in a polyhedral set $\mathcal{T}$. The other temporal operators $F$,$U$, and $R$ have instead normal bounds $[a,b]$ (i.e., they do not depend on any parameter). A p-formula $\langle\phi(\taupar),\mathcal T\rangle$ is satisfied if there exists a parameter $\taupar\in \mathcal{T}$ for which the formula $\phi(\taupar)$ (obtained by replacing the parameter vector $\taupar$ in the interval bounds $[a(\taupar),b(\taupar)]$) is satisfied.

This definition is justified shortly, as the operations we define aim to transform temporal operators in a formula into parametric $G$ operators, or conjunctions thereof, to reach a DNF as per \eqref{eq:dnf-definition}. Namely, given the definition of a p-formula, parametric operations (p-operations) are mappings of the form $\mathcal{R} : \langle \phi_1(\taupar),\mathcal{T}\rangle \times \mathcal{V}(\phi_1(\taupar)) \rightarrow (\phi_2(\taupar^+),\mathcal{T}^+)$, which map a p-formula and a node in $\mathcal{V}(\phi_1(\taupar))$ to which the operation is applied, to a second p-formula $\phi_2(\taupar^+)$ with a new set of parameters $\taupar^+ \in \mathcal{T}^+$. Thus, when defining a parametric operation, we need to define how $\taupar^+$ and $\mathcal{T}^+$ are defined based on $\taupar$ and $\mathcal{T}$. A standard exact or sound operation $\mathcal{\tilde{R}}$ (i.e., \eqref{eq:neg}-\eqref{eq:extract-or}) can be naturally lifted to p-formulas by leaving the parameter set unchanged, i.e., $\mathcal{\tilde{R}}(\langle\phi(\taupar),\mathcal T\rangle,v)=(\mathcal{\tilde{R}}(\phi(\taupar),v),\mathcal T)$. Parametric exactness and soundness for p-operations are defined similarly to standard formulas. 
\begin{definition}
\label{def:parametric-exactness}
Let $\langle \phi_2(\taupar^+), \mathcal{T}^+\rangle = \mathcal R(\langle\phi_1(\taupar),\mathcal{T}\rangle,v)$, $v\in \mathcal{V}(\phi_1(\taupar))$.
Then $\mathcal R$ is \emph{parametrically exact} (p-exact) if 
$$
(\Output,t) \models \langle\phi_2(\taupar^+), \mathcal{T}^+\rangle
\Leftrightarrow (\Output,t)\models \langle\phi_1(\taupar),\mathcal{T}\rangle,
$$
and it is \emph{parametrically sound} (p-sound) if
$$
(\Output,t)\models \langle\phi_2(\taupar^+),\mathcal{T}^+\rangle
\Rightarrow 
(\Output,t)\models \langle\phi_1(\taupar),\mathcal{T}\rangle
$$
\end{definition}

We propose both p-exact and p-sound operations to reach the DNF in Def.~\ref{def:dnf} from any initial STL formula $\phi$. We recall that the goal is to convert every nested operator into $G$ operators and conjunctions/disjunctions thereof. 

The first p-exact rule we consider is the following:
\begin{proposition}\label{eq:exact parametric example} Let a p-formula $\langle\phi(\taupar),\mathcal{T}\rangle$. The operation\footnote{To reduce notation, we define a new parametric operation using the notation $\mathcal{R}(\phi(\taupar),v)$ instead of the more cumbersome notation $\mathcal{R}(\langle \phi(\taupar), \mathcal{T}\rangle,v)$.}  
\begin{equation}
\mathcal{R}(\phi(\taupar),F) : \left\langle F_{[a,b]}
\psi(\taupar), \mathcal{T} \right\rangle
\changeto
\left\langle G_{[\eta,\eta]}\psi(\taupar), \mathcal{T}^+ \right\rangle \tag{PE1}\label{eq:pe1} \\[0.8ex]
\end{equation}
is p-exact, with
\begin{equation}\label{eq:set-plus}
\taupar^+ = [\taupar^\top,\eta]^\top, \mathcal T^+=
\left\{
\taupar^+|
\taupar\in\mathcal T,\,
\eta\in[a,b]
\right\}.
\end{equation}
\end{proposition}

\begin{proof}
For any $\vec{\tau} \in \mathcal{T}$ we have, by \eqref{eq:eventually boolean}, that $(\vec{y},t) \models F_{[a,b]}\psi(\taupar)$ holds if and only if  $(\vec{y},t + \eta) \models \psi(\taupar)$, for some $\eta \in [a,b]$. Note then that $(\vec{y},t + \eta) \models \psi(\taupar)$ if and only if $(\vec{y},t) \models G_{[\eta,\eta]}\psi(\taupar)$ by \eqref{eq:singleton trick}. We conclude that $\exists \vec{\tau} \in \mathcal{T}, \eta\in [a,b] : (\vec{y},t) \models G_{[\eta,\eta]}\psi(\taupar) \Leftrightarrow (\vec{y},t) \models F_{[a,b]}\psi(\taupar)$, proving p-exactness.
\end{proof}
Essentially, the operation \eqref{eq:pe1} suggests that we can convert an $F$ operator of a p-formula into a parametric $G$ operator, which is desired to reach the final DNF. Note that the $F$ operator in \eqref{eq:pe1} does not have parametric bounds, consistent with the definition of a p-formula. Moreover, the set $\mathcal{T}^{+}$ is a bounded polyhedral set as per \eqref{eq:linear-parameter-set}, since $\mathcal{T}$ is polyhedral and the constraint $\eta\in [a,b]$ is a bounded linear constraint on $\eta$.

Using a similar proof approach that combines relation \eqref{eq:singleton trick} and the exact operation \eqref{eq:always push forward}, we can prove that the operation:
\begin{equation}
\begin{aligned}
&\mathcal{R}(\phi(\taupar),F) : \Big\langle F_{[a,b]}
\Big(\bigwedge\nolimits_i \psi_i(\taupar)\Big),\mathcal{T}\Big\rangle
\changeto \\ 
&\hspace{4cm}\Big\langle\bigwedge\nolimits_i G_{[\eta,\eta]}\psi_i(\taupar), \mathcal{T}^+\Big\rangle,
\end{aligned}
\tag{PE2}\label{eq:pe2}
\end{equation}
is p-exact with $\taupar^+$ and $\mathcal{T}^{+}$ as per \eqref{eq:set-plus}. Again, operation \eqref{eq:pe2} allows us to replace an $F$ operator by a parametric $G$ operator as desired. An example illustrates the use of these operations to reach a DNF:

\begin{example}\label{ex:dnf definition}
    Consider $\phi = F_{[a,b]}(\bigwedge_i G_{[c,d]} \mu_i)$, with $\mathcal{T} = \emptyset$, i.e., there is initially no parameter. If we apply \eqref{eq:pe2} to $F_{[a,b]}$:
    $$ 
    \langle \phi,\cdot\rangle \underset{\eqref{eq:pe2}}{\changeto} \left\langle \bigwedge_i G_{[\eta,\eta]}G_{[c,d]} \mu_i, \mathcal{T}^{+} = \{\eta\mid \eta \in [a,b]\}\right\rangle,
    $$
    where the formula $\bigwedge_i G_{[\eta,\eta]}G_{[c,d]} \mu_i$ is parametric with $\mathcal{T}^{+}$ containing the parameter $\eta$. Applying \eqref{eq:squeeze} to $G_{[\eta,\eta]}$ we get:
    $$
    \left\langle\bigwedge_i G_{[\eta,\eta]}G_{[c,d]} \mu_i, \mathcal{T}^+\right\rangle \underset{\eqref{eq:squeeze}}{\changeto} \left\langle \bigwedge_i G_{[\eta + c,\eta + d]} \mu_i, \mathcal{T}^+\right\rangle.
    $$
    The set $\mathcal{T}^{+}$ does not change during this last transformation, because we applied a standard exact operation that does not introduce any parameter. Note that $\psi_{\DNF}(\eta) = \bigwedge_i G_{[\eta + c,\eta + d]} \mu_i$ is a p-formula in DNF as $\langle \psi_{\DNF}(\eta),\mathcal{T}^{+}\rangle $ with a unique conjunction. Moreover, $G_{[\eta + c,\eta + d]} = G_{[a(\eta), b(\eta)]}$ where $a(\eta)$ and $b(\eta)$ are affine functions of the  parameter $\eta$ as our definition suggest in \eqref{eq:affine intervals}.
\end{example}
Using the same proof approach we adopted for the previous operations, the following operations are all p-exact
\begin{subequations}
\begin{align}
&
\begin{aligned}
& \mathcal{R}(\phi(\taupar),U) \defined  \Big\langle \psi_1(\taupar)
U_{[a,b]}
\psi_2(\taupar), \mathcal{T}\Big\rangle 
\changeto \\
&\hspace{2cm} \Big\langle G_{[0,\eta]}\psi_1(\taupar)
\land
G_{[\eta,\eta]}\psi_2(\taupar), \mathcal{T}^+\Big\rangle
\end{aligned}
\tag{PE3}\label{eq:pe3}\\[0.8ex]
&
\begin{aligned}
&\mathcal{R}(\phi(\taupar),F) \defined \Big\langle F_{[a,b]}
G_{[c(\taupar),d(\taupar)]}
\psi(\taupar), \mathcal{T}\Big\rangle
\changeto \\
&\hspace{2cm} \Big\langle G_{[\eta+c(\taupar),\,\eta+d(\taupar)]}
\psi(\taupar), \mathcal{T}^+\Big\rangle
\end{aligned}
\tag{PE4}\label{eq:pe4}
\end{align}
\end{subequations}
with $\taupar^+$ and $\mathcal{T}^{+}$ as per \eqref{eq:set-plus}, and 
\begin{equation}
 \tag{PE5}\label{eq:pe5}
\begin{aligned}
&\mathcal{R}(\phi(\taupar),F) \defined  \Big\langle F_{[a,b]}
\left(
\psi_1(\taupar)
U_{[c,d]}
\psi_2(\taupar)
\right), \mathcal{T} \Big\rangle
\changeto\\
&\Big\langle G_{[\eta,\eta+\xi]}\psi_1(\taupar) \land G_{[\eta+\xi,\eta+\xi]}\psi_2(\taupar), \mathcal{T}^{+}\Big\rangle,
\end{aligned}
\end{equation}
with parameter $\taupar^+= [\taupar^\top,\eta,\xi]^\top$, and 
\begin{equation}\label{eq:parametric-double-set}
\begin{aligned}
\mathcal T^+=
\left\{
\taupar^+| 
\taupar\in\mathcal T,\; \eta\in[a,b], \; \xi\in[c,d]
\right\},
\end{aligned}
\end{equation}
Respectively, \eqref{eq:pe3} eliminates one $U$ operator in favor of a conjunction of parametric $G$ operators, while \eqref{eq:pe4} and \eqref{eq:pe5} remove nested $FG$ and $FU$ operators.

We have now defined all p-exact operations and turn to the
remaining p-sound operations needed to obtain the final DNF.
The first resolves the blocking pattern
$G_{[a,b]}(\bigvee_{i=1}^{N}\psi_i)$.
Omitting parameters momentarily, a simple sound operation to resolve this is
\begin{equation}\label{eq:bad g}
\mathcal{R}(\phi,G): G_{[a,b]}\Big(\bigvee\nolimits_{i=1}^{N}\psi_i\Big)
 \changeto
 \bigvee\nolimits_{i=1}^{N} G_{[a,b]}\psi_i,
\end{equation}
which requires the same disjunct to hold
throughout $[a,b]$, but excludes trajectories that switch between
disjuncts.

\begin{example}\label{ex:g-example}
Consider a system with the output $\vec{y} = [y_1,y_2]$ being the 2D position of the system and let the predicates $\mu_1 :={y_1\leq-\tfrac12}, 
\mu_2 :={y_2\leq1},
\mu_3 :={y_1\geq\tfrac12}, 
\mu_4 :={y_2\geq2}.$
The formula $\phi =
G_{[0,10]}(\mu_1\lor\mu_2\lor\mu_3)
\land F_{[5,10]}\mu_4$
requires remaining in the union of the orange half-planes in Fig.~\ref{fig:g-example-fig} 
throughout $[0,10]$ and reaching the green half-plane
at some time in $[5,10]$.
Starting from $\vec{y}(0)$, a continuous trajectory
can satisfy $\phi$ by passing through either $\mu_1$ or
$\mu_3$ before reaching $\mu_4$. However, the sound operation in \eqref{eq:bad g} gives
$\phi \changeto
(\bigvee_{i=1}^{3}G_{[0,10]}\mu_i)
\land F_{[5,10]}\mu_4$. Since the initial position satisfies only $\mu_2$,
the new formula requires remaining in $\mu_2$ throughout
$[0,10]$. As $\mu_2$ and $\mu_4$ are disjoint, the new formula is unsatisfiable from $\vec{y}_0$.
\end{example}
To reduce the conservativeness, we consider partitioning the interval $[a,b]$ of an always operator into $n\geq1$ consecutive intervals. Over these intervals, we allow the satisfied formula to switch at most $n-1$ times. Namely, let the set of permutations (with repetition) of length $n$ from $N$ elements as
$$
\Pi(N,n) := \{(i_1,i_2, \ldots i_{n}) \in \mathbb{N}^{n} \mid i_{w}\in \{ 1, \ldots, N\}, \forall w \}.
$$
and let $\pi \in \Pi(N,n)$ be one such sequence, where $\pi(w), w=1, \ldots, n$ indicates the $w$-th index in the sequence.  
\begin{proposition}
The operation
\begin{equation}\label{eq:g-disjunction-sound}\tag{PS1}
\begin{aligned}
\mathcal{R}(\phi(\taupar), G) \defined \Big\langle G_{[a(\taupar),b(\taupar)]}\Big(\bigvee\nolimits_{i=1}^{N}\psi_i(\taupar)\Big), \mathcal{T}\Big\rangle
\changeto \\
\Big\langle \bigvee\nolimits_{\pi \in \Pi(N,n)} \bigwedge\nolimits_{w =1}^{n} G_{[\underline{\eta}_{w},\bar{\eta}_{w}]}\psi_{\pi(w)}(\taupar), \mathcal{T}^{+}\Big\rangle
\end{aligned}
\end{equation}
is p-sound, where $\taupar^+ = [\taupar^{\top},\underline{\eta}_{1},\bar{\eta}_{1}, \ldots,\underline{\eta}_{n},\bar{\eta}_{n}]^{\top}$ and

\begin{equation}\label{eq:tau set g or}
\mathcal T^+=
\left\{
\taupar^+\;\middle|\;
\begin{aligned}
&\taupar\in\mathcal T, \underline{\eta}_1=a(\taupar),\; \bar{\eta}_n=b(\taupar),\\
&\underline{\eta}_w\leq\bar{\eta}_w,w=1,\ldots,n,\\
&\underline{\eta}_{w+1}=\bar{\eta}_w, w=1,\ldots,n-1
\end{aligned}
\right\}.
\end{equation}
\end{proposition}
\begin{proof}
Suppose that the transformed p-formula on the right hand side of \eqref{eq:g-disjunction-sound} is satisfied.
By \eqref{eq:parameteric satisfaction}, there exist
$\taupar^+\in\mathcal T^+$ and a sequence
$\pi\in\Pi(N,n)$ such that $(\vec{y},t)\models
\bigwedge_{w=1}^{n}
G_{[\underline{\eta}_w,\bar{\eta}_w]}
\psi_{\pi(w)}(\taupar)$. Thus, on each interval
$[\underline{\eta}_w,\bar{\eta}_w]$, at least one of the
disjuncts $\psi_i(\taupar)$ holds.
Moreover, the constraints in \eqref{eq:tau set g or} ensure that $
\bigcup_{w=1}^{n}
[\underline{\eta}_w,\bar{\eta}_w]
=[a(\taupar),b(\taupar)]
$. Consequently, for every time
$s\in[a(\taupar),b(\taupar)]$, there is an interval containing
$s$ on which a formula $\psi_{\pi(w)}(\taupar)$ holds, and thus $(\vec{y},t+s)\models
\bigvee_{i=1}^{N}\psi_i(\taupar)$
and therefore $(\vec{y},t)\models
G_{[a(\taupar),b(\taupar)]}
(\bigvee_{i=1}^{N}\psi_i(\taupar))$, proving p-soundness.
\end{proof}
The number of switches $n\geq 1$ allowed is a tuning parameter to be decided upfront. It can be shown that, as $n$ tends to $\infty$, the operation \eqref{eq:g-disjunction-sound} approaches p-exactness. This comes with the shortcoming of introducing $N^n$ new branches, thus exponential in $n$. A similar result holds for the p-sound operation we consider for the nested $GF$ operators, previously proved in \cite[Prop.~2]{myrrt}:

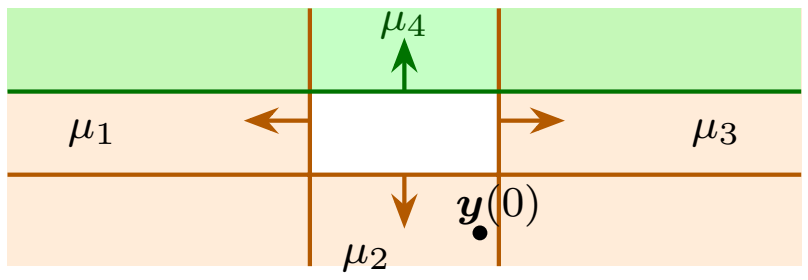
\begin{figure}
\begin{center}
\input{images/example_sound_g}
\end{center}
\vspace{-0.3cm}
\caption{Graphical representation Example~\eqref{ex:g-example}.} \label{fig:g-example-fig}
\end{figure}

\begin{proposition}(from \cite[Prop.~2]{myrrt})\label{prop:uniform-gf}
The operation
\begin{equation}
\label{eq:ps1}
\tag{PS2}
\begin{aligned}
\mathcal{R}(\phi(\taupar),G) \defined & \Big\langle G_{[a(\taupar),b(\taupar)]}
F_{[c,d]}
\psi(\taupar), \mathcal{T} \Big\rangle
\changeto \\
& \Big\langle \bigwedge_{w=1}^{n}
G_{[\eta_w,\eta_w]}\psi(\taupar), \mathcal{T}^{+} \Big\rangle
\end{aligned}
\end{equation}
is p-sound, where $\taupar^+ =[\taupar^\top,\eta_1,\ldots,\eta_{n}]^\top, \; \eta_0:= a(\taupar)+c$, and
\begin{equation}\label{eq:repetitions}
n \geq \bar{n} := \left\lceil
\max_{\taupar\in\mathcal T}
\left(\frac{b(\taupar) - a(\taupar)}{d - c}\right)
\right\rceil \in \mathbb{N},
\end{equation} 
\begin{equation}
\label{eq:gf-domain}
\begin{aligned}
\mathcal T^+
:=
\bigg\{
&\taupar^+
\ \bigg| \begin{aligned}
&\taupar\in\mathcal T, \; \forall w=1,\ldots,n \\
&\frac{b(\taupar) - a(\taupar)}{n}
\leq
\eta_w-\eta_{w-1}
\leq
d - c
\end{aligned}\; 
 \bigg\}.
\end{aligned}
\end{equation}
\end{proposition}
Informally, Prop.~\ref{prop:uniform-gf} states that a nested
operator $G_{[a,b]}F_{[c,d]}\psi$ requires $\psi$ to be satisfied a
sufficient number of $\bar{n}$ times, computed by the rounded ratio $\lceil (b-a)/(d-c) \rceil$. Since formulas are parametric, $\bar{n}$ is also a function of the parameters $\taupar \in \mathcal{T}$. To find a lower bound that is valid for all parameters in the set $\mathcal{T}$, we take the maximum \eqref{eq:repetitions}, which can be computed by a simple linear program since the difference $b(\taupar) - a(\taupar)$ is linear in $\vec{\tau}$ and $\mathcal{T}$ is polyhedral. If the $F$ operator is such that $d=c$ (i.e., $d-c=0$), then we do not apply \eqref{eq:ps1}. Indeed, in this case $F_{[c,c]} \equiv G_{[c,c]}$ by \eqref{eq:singleton trick}, and thus we can apply the exact operation \eqref{eq:squeeze}, instead.

Fixed a number of repetitions $n\geq\bar n$, all constraints introduced
in $\mathcal{T}^{+}$, as per ~\eqref{eq:gf-domain}, are affine. The number $n$ of repetitions is again a tuning parameter with the same interpretation we gave for the operation \eqref{eq:g-disjunction-sound}.

The last p-sound operation we consider eliminates the nested $GU$ operators, in a similar manner to $GF$:
\begin{equation}
\label{eq:ps2}
\tag{PS2}
\begin{aligned}
&\mathcal{R}(\phi(\taupar),G) : \Big( G_{[a(\taupar),b(\taupar)]}
\Big(
\psi_1(\taupar)
U_{[c,d]}
\psi_2(\taupar)
\Big) , \mathcal{T} \Big) 
\changeto \\
&\Big(\bigwedge_{w=1}^{n}
\Big(
G_{[\eta_{w-1}-c,\eta_w]}
\psi_1(\taupar)
\land
G_{[\eta_w,\eta_w]}\psi_2(\taupar)
\Big),\mathcal{T}^{+}\Big)
\end{aligned}
\end{equation}
where the number of repetitions $n$, the parameter $\taupar^+$ and the set $\mathcal{T}^+$ are the same as per Prop. \ref{prop:uniform-gf}. 

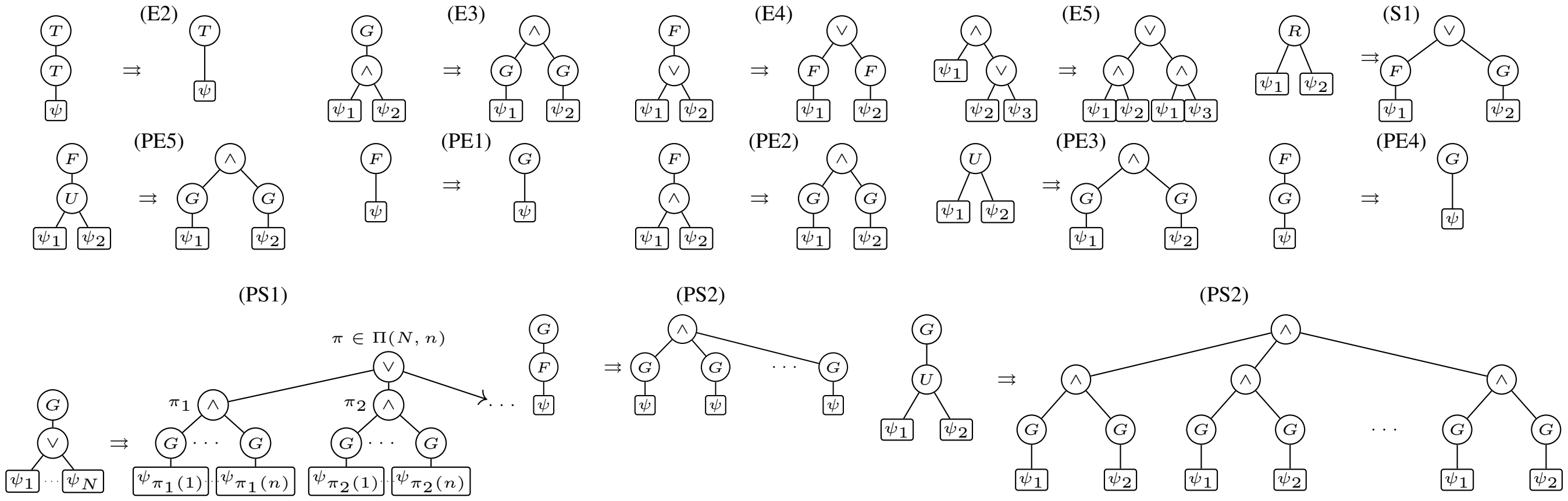
\begin{figure*}
    \centering
    \input{images/trees_table}
    \caption{Schematic tree representation of all the operations used in the DNF construction, excluding the negation-pushing rules in \eqref{eq:neg}. Each operation shows the input formula tree, the transformation, and the output tree.}
\label{fig:stl-rule-trees}
\end{figure*}

To conclude this subsection, we highlight two important facts. First, p-formulas are \textit{closed} with respect to p-operations in the sense that for a given parametric p-formula $\langle \phi(\taupar),\mathcal{T}\rangle$ and p-operation $\mathcal{R}$, if we apply $\mathcal{R}$ to $\langle \phi(\taupar),\mathcal{T}\rangle $, this yields a new parametric p-formula $\langle \phi^{+}(\taupar),\mathcal{T}^{+}\rangle$ that respects Definition \ref{def:parametric-formula}. This can be verified by inspection: 1) all sets $\mathcal{T}^{+}$ introduced by the parametric operations are bounded polyhedra, given that the original set $\mathcal{T}$ is a bounded polyhedron; 2) no operators other than $G$ operators are introduced with parameters within their time intervals. Second, from the graphical outlook of the operations introduced in this section, as per Fig.~\ref{fig:stl-rule-trees}, we notice that all operations \textit{reduce} the rank of a formula they are applied to by at most a value of $1$, with the rank defined as as per \eqref{eq:lyapunov cost}. Indeed, all operations replace one root temporal operator (i.e., $U,G,F,R$) with predicate distance $d$, with $G$ operator(s) at predicate distance at most. This fact will be the main point that proves a parametric DNF can be reached in a finite number of steps as per Prop. \ref{prop:dnf-conversion}. 

\subsection{The Algorithm}
\label{sec:dnf-algorithm}

The transformation of an STL formula $\phi$ into a parametric DNF $\langle \psi_{\DNF}(\taupar),\mathcal T\rangle$ is summarized in Algorithm~\ref{alg:dnf-conversion}. The procedure consists of three main stages. First, all release operators are eliminated using the sound operation~\eqref{eq:release-sound} (lines \ref{lst:line:release-start}-\ref{lst:line:release-end}). Next, the remaining temporal operators $\{U,F,G\}$ are progressively transformed by applying the operations listed in Table~\ref{tab:dnf-operations}, which we collectively denote by $\mathfrak R_T$. At each iteration, we consider the temporal vertices $\mathcal{V}_{\mathrm{temp}}(\phi(\taupar))$ of the current parametric formula (i.e.,$\{U,F,G\}$) and we select one vertex among the ones with maximum predicate distance as
\begin{equation}\label{eq:maximal-temporal-node}
v_T^\star\in
\operatorname*{arg\,max}_{v_T\in \mathcal{V}_{\mathrm{temp}}(\phi(\taupar))}
d(v_T,\phi(\taupar)).
\end{equation}
Once this vertex is selected, the operation applied to the rooted subtree $\phi_{v_T^\star}(\taupar)$ is selected using the lookup table Table~\ref{tab:dnf-operations}, by selecting the row corresponding to $v_T^\star$ and the column corresponding to the child(s) of $v_T^\star$ in $\phi_{v_T^\star}(\taupar)$ (lines \ref{st:line:operator-descent-start}-\ref{st:line:operator-descent-end}).

After sufficiently many iterations, all temporal operators $F$ and $U$ are eliminated from the formula by application of the operations in Table~\ref{tab:dnf-operations} and only conjunctions and disjunctions of subformulas of the form
$G_{[a(\taupar),b(\taupar)]}\mu$, remain.
All these are then rearranged to the final DNF form using the exact operation~\eqref{eq:extract-or} that distributes $\land$ over $\lor$ (lines \ref{st:line:dnf-start}-\ref{st:line:dnf-end}).

\begin{table}[h]
\centering
\caption{Operation selection table. Operations in the table are collectively gathered in the set of operations $\mathfrak{R}_T$.}
\label{tab:dnf-operations}
\setlength{\tabcolsep}{3pt}
\renewcommand{\arraystretch}{1.2}
\begin{tabular}{c|cccccc}
\toprule
\toprule
$v_T^\star \backslash \text{child}$
& $\mu$ & $\land$ & $\lor$
& $G$ & $F$ & $U$ \\
$G$
& --
& \eqref{eq:always push forward}
& \eqref{eq:g-disjunction-sound}
& \eqref{eq:squeeze}
& \eqref{eq:ps1}
&\eqref{eq:ps2} \\
$F$ 
& \eqref{eq:pe1}
& \eqref{eq:pe2}
& \eqref{eq:eventually push forward}
& \eqref{eq:pe4}
& \eqref{eq:squeeze}
& \eqref{eq:pe5}\\
$U$ 
& \eqref{eq:pe3}
& \eqref{eq:pe3}
& \eqref{eq:pe3} 
& \eqref{eq:pe3}
& \eqref{eq:pe3}
& \eqref{eq:pe3}\\
\bottomrule
\end{tabular}
\end{table}

\begin{algorithm}[t]
\caption{STL to parametric DNF}
\label{alg:dnf-conversion}
\begin{algorithmic}[1]
\Require STL formula $\phi$ in PNF
\Ensure Parametric DNF
$(\psi_{\DNF}(\taupar),\mathcal T)$

\State \textbf{Init} $\langle \phi(\vec{\tau}\rangle,\mathcal T)\gets
(\phi,\cdot)$
\While{\textbf{not} a fixed point of \eqref{eq:release-sound}}\Comment{Release Elimination} \label{lst:line:release-start}
\State Select a release operator $R\in \mathcal{V}_{\text{temp}}(\phi(\taupar))$
\State Apply $\langle \phi(\taupar),\mathcal T\rangle \gets \mathcal R_{\eqref{eq:release-sound}}(\langle \phi(\taupar),\mathcal{T}\rangle,R) $
\EndWhile\label{lst:line:release-end}

\While{\textbf{not} a fixed point of $\mathfrak{R}_T$} \Comment{Operators descent}\label{st:line:operator-descent-start}

    \State Select $v_T^\star$ according to
    \eqref{eq:maximal-temporal-node}

    \State Select operation $\mathcal R \in \mathfrak{R}_T$ for $v_T^\star$ as per Table~\ref{tab:dnf-operations}
    \State Apply $\langle \phi(\taupar),\mathcal{T}\rangle\gets \mathcal R(\langle \phi(\taupar),\mathcal{T}\rangle,v_T^\star)$

\EndWhile\label{st:line:operator-descent-end}

\While{\textbf{not} a fixed point of
$\mathcal R_{\eqref{eq:extract-or}}$} \Comment{Bring DNF}\label{st:line:dnf-start}

    \State Select an applicable $\land$ vertex
    $v\in\mathcal V_{\mathrm{bool}}(\phi(\taupar))$

    \State
    $\langle \phi(\taupar),\mathcal{T}\rangle\gets
    \mathcal R_{\eqref{eq:extract-or}}
    (\langle \phi(\taupar),\mathcal{T}\rangle,v)$

\EndWhile\label{st:line:dnf-end}

 \State \Return
$\langle \psi_{\DNF}(\taupar), \mathcal{T}\rangle  \gets \langle \phi(\taupar),\mathcal T\rangle $ \Comment{Finalize}

\end{algorithmic}
\end{algorithm}

The following proposition establishes the termination and
soundness of the transformation undertaken by Algorithm~\ref{alg:dnf-conversion}.

\begin{proposition}\label{prop:dnf-conversion}
Algorithm~\ref{alg:dnf-conversion} terminates after finitely
many operations and produces a p-formula $\langle \psi_{\DNF}(\taupar), \mathcal{T}\rangle$
\begin{equation}
\label{eq:parametric-dnf}
\psi_{\DNF}(\taupar)
=
\bigvee_{j=1}^{N_D}
\left(
\bigwedge_{k=1}^{N_j}
G_{[a_{jk}(\taupar),b_{jk}(\taupar)]}
\mu_{jk}
\right),
\end{equation}
Moreover $\langle \psi_{\DNF}(\taupar), \mathcal{T} \rangle$ is p-sound:
\begin{equation}
\label{eq:dnf-soundness}
\exists\taupar\in\mathcal T:
(\Output,t)\models
\psi_{\DNF}(\taupar)
\Rightarrow
(\Output,t)\models\phi,
\end{equation}
and it is p-exact ($\Leftrightarrow$) if solely p-exact operations
are applied through Algorithm~\ref{alg:dnf-conversion}.
\end{proposition}

\begin{proof}(sketch)
Given that $\phi$ is in PNF, the soundness of the resulting DNF as per \eqref{eq:dnf-soundness} derives from p-soundness and p-exactness of the operations applied. When only p-exact operations are applied during the transformation, then \eqref{eq:dnf-soundness} holds exactly (i.e., with $\Leftrightarrow$).

We prove termination recursively. Namely, after removing all the release operators adopting the sound operation \eqref{eq:release-sound}, consider the remaining set of nodes $\mathcal{V}^{\star} = \operatorname{argmax}_{v_T\in\mathcal V_{\text{temp}}(\phi(\taupar))}\,d(v_T,\phi(\taupar))$ such that every temporal node in $v^{\star}_T \in \mathcal{V}^{\star}$ has predicate distance equal to the current formula rank $d(\phi, v^{\star}_T ) = \mathcal D(\phi(\taupar)) = \bar{d}$. Since the number of nodes in the formula is finite, then $\mathcal{V}^{\star}$ is finite. Pick then any node $v_T^\star \in \mathcal{V}^{\star}$. By maximality, $v_T^\star$ has no temporal ancestor in the formula tree, since such an ancestor would have
predicate distance strictly greater than $\bar{d}$. Then, for $\bar{d}>1$, every operation in
Table~\ref{tab:dnf-operations}, except
\eqref{eq:pe3}, replaces the selected temporal operator
with $G$ operators having predicate
distance at most $\bar{d}-1$ (see Fig.~\ref{fig:stl-rule-trees}).
Operation \eqref{eq:pe3} is the exception, since it eliminates one
$U$ operator and introduce two $G$ operators at the same distance $\bar{d}$. Nonetheless, since there is only a finite number of $U$ operators at distance $\mathcal D(\phi(\taupar))$, say $\tilde{n}$, after addressing all these by the operations in \eqref{eq:pe3}, we have that $2\tilde{n}$ new operators $G$ have been introduced at distance $\bar{d}$, while no further $U$  operator is present at this distance. Once all the $U$ operators in $\mathcal{V}^{\star}$ are exhausted, the set $\mathcal{V}^{\star}$ now only contains $F$ and $G$ operators for which every applicable rule in Table~\ref{tab:dnf-operations} reduces the predicate distance to $\bar{d}-1$, until the set $\mathcal{V}^{\star}$ is empty, i.e., there is no more temporal operator at distance $\bar{d}$ and the new formula rank is $\bar{d}-1$. This argument can be repeated recursively until $\mathcal D(\phi(\taupar))=1$. At this point $\langle \phi(\taupar),\mathcal{T}\rangle$ only contains disjunctions and conjunctions of subformulas of the form
$G_{[a(\taupar),b(\taupar)]}\mu$, $\taupar \in \mathcal{T}$. We then apply  \eqref{eq:extract-or} to redistribute $\land$ over $\lor$ to produce the resulting DNF as per \eqref{eq:parametric-dnf}.
\end{proof}

\subsection{Formula Pruning: Logic and Dynamic Infeasibility}
\label{sec:formula-pruning}
\input{sections/pruning}

%% file: images/wide_example.tex
\begin{tikzpicture}[
    >=Latex,
    grow=down,
    level distance=5.5mm,
    level 1/.style={->,sibling distance=13mm},
    level 2/.style={->,sibling distance=10mm},
    level 3/.style={->,sibling distance=8mm},
    level 4/.style={->,sibling distance=6.5mm},
    hl/.style={fill=orange!25, draw=orange!80!black, thick},
    every node/.style={font=\scriptsize},
    opnode/.style={draw, rounded corners=1.5pt, inner sep=1.2pt, minimum height=4mm},
    statelabel/.style={font=\footnotesize\bfseries},
    txt/.style={align=center, inner sep=1pt, font=\scriptsize\linespread{0.85}\selectfont},
    arr/.style={->, thick}
]
\node[opnode,hl] (p0) at (0,0) {$G_{[a,b]}$}
  child { node[opnode] {$\land$}
    child { node[opnode] {$G_{[c,d]}$}
      child { node[opnode] {$\mu_1$} } }
    child { node[opnode] {$F_{[e,f]}$}
      child { node[opnode] {$\lor$}
        child { node[opnode] {$\mu_2$} }
        child { node[opnode] {$\mu_3$} } } } };
\node[statelabel, above=0.5mm] at (p0.north) {$\phi_0$};
\node[txt] at (0,-2.75) {$\mathcal D(\phi_0)=4$};

\node[opnode] (p1) at (3.05,0) {$\land$}
  child { node[opnode] {$G_{[a+c,b+d]}$}
    child { node[opnode] {$\mu_1$} } }
  child { node[opnode] {$G_{[a,b]}$}
    child { node[opnode,hl] {$F_{[e,f]}$}
      child { node[opnode] {$\lor$}
        child { node[opnode] {$\mu_2$} }
        child { node[opnode] {$\mu_3$} } } } };
\node[statelabel, above=0.5mm] at (p1.north) {$\phi_1$};
\node[txt] at (3.05,-2.75) {$\mathcal D(\phi_1)=3$};

\node[opnode] (p2) at (6.35,0) {$\land$}
  child { node[opnode] {$G_{[a+c,b+d]}$}
    child { node[opnode] {$\mu_1$} } }
  child { node[opnode] {$G_{[a,b]}$}
    child { node[opnode] {$\lor$}
      child[sibling distance=9mm] { node[opnode] {$F_{[e,f]}$}
        child { node[opnode] {$\mu_2$} } }
      child[sibling distance=9mm] { node[opnode] {$F_{[e,f]}$}
        child { node[opnode] {$\mu_3$} } } } };
\node[statelabel, above=0.5mm] at (p2.north) {$\phi_2$};
\node[txt] at (6.35,-2.75) {$\mathcal D(\phi_2)=3$};

\draw[arr] (1.30,-2.2) -- (2.30,-2.2)
  node[midway, above, txt] {(E3),(E2)}
  node[midway, below, txt] {};
\draw[arr] (4.50,-2.2) -- (5.45,-2.2)
  node[midway, above, txt] {(E4)}
  node[midway, below, txt] {};
\end{tikzpicture}%

%% file: images/example_sound_g.tex
\begin{tikzpicture}[
    x=1.25cm, y=0.55cm,
    >=Stealth,
    font=\footnotesize,
    trajectory/.style={
        ->, dashed, thick, blue!70!black,
        rounded corners=3pt
    }
]
\begin{scope}
    \clip (-2.1,-0.1) rectangle (2.1,3);

    \fill[orange!15] (-2.1,-0.1) rectangle (-0.5,3);
    \fill[orange!15] (-2.1,-0.1) rectangle (2.1,1);
    \fill[orange!15] (0.5,-0.1) rectangle (2.1,3);
    \fill[green!35, fill opacity=0.65]
        (-2.1,2) rectangle (2.1,3);

    \draw[orange!70!black, thick]
        (-0.5,-0.1) -- (-0.5,3)
        (0.5,-0.1) -- (0.5,3)
        (-2.1,1) -- (2.1,1);
    \draw[green!45!black, thick]
        (-2.1,2) -- (2.1,2);
\end{scope}

\node at (-1.65,1.5) {$\mu_1$};
\node at (-0.2,0) {$\mu_2$};
\node at (1.65,1.5) {$\mu_3$};
\node[green!30!black] at (0,2.8) {$\mu_4$};


\fill (0.4,0.3) circle (1.4pt);
\node[above, inner sep=1pt] at (0.5,0.3) {$\vec{y}(0)$};

\draw[->, thick, orange!70!black]
    (-0.5,1.65) -- ++(-0.35,0);

\draw[->, thick, orange!70!black]
    (0,1) -- ++(0,-0.65);

\draw[->, thick, orange!70!black]
    (0.5,1.65) -- ++(0.35,0);

\draw[->, thick, green!45!black]
    (0,2) -- ++(0,0.65);

\end{tikzpicture}

%% file: images/trees_table.tex
\begingroup
\setlength{\tabcolsep}{2pt}
\renewcommand{\arraystretch}{1.0}
\def\TreeVerticalSpacing{1.4}
\tikzset{every picture/.append style={y=\TreeVerticalSpacing cm}}

\newcommand{\RuleCell}[2]{%
  \begin{minipage}[t]{0.185\textwidth}
  \centering
  {\scriptsize\bfseries #1}\\[-1mm]
  #2
  \end{minipage}%
}
\newcommand{\RuleCellFlex}[3]{%
  \begin{minipage}[t]{#1\linewidth}
  \centering
  {\scriptsize\bfseries #2}\\[1mm]
  #3
  \end{minipage}%
}

\begin{tabular}{ccccc}

\RuleCell{\eqref{eq:squeeze}}{
\begin{tikzpicture}[
    baseline=(current bounding box.center),
    scale=0.72,
    every node/.style={font=\tiny},
    op/.style={circle,draw,inner sep=0.8pt,minimum size=3.4mm},
    leaf/.style={draw,rounded corners=0.8pt,inner sep=1pt},
]
\begin{scope}[shift={(0,0)}]
\node[op] (a) {$T$};
\node[op] (b) at (0,-0.45) {$T$};
\node[leaf] (c) at (0,-0.90) {$\psi$};
\draw (a)--(b); \draw (b)--(c);
\node at (0.40,0.02) {};
\node at (0.40,-0.45) {};
\end{scope}
\node at (1.20,-0.45) {$\changeto$};
\begin{scope}[shift={(2.35,0)}]
\node[op] (a) {$T$};
\node[leaf] (b) at (0,-0.68) {$\psi$};
\draw (a)--(b);
\node at (0.82,0.02) {};
\end{scope}
\end{tikzpicture}
}
&
\RuleCell{\eqref{eq:always push forward}}{
\begin{tikzpicture}[
    baseline=(current bounding box.center),
    scale=0.72,
    every node/.style={font=\tiny},
    op/.style={circle,draw,inner sep=0.8pt,minimum size=3.4mm},
    leaf/.style={draw,rounded corners=0.8pt,inner sep=1pt},
]
\begin{scope}
\node[op] (a) {$G$};
\node[op] (b) at (0,-0.45) {$\land$};
\node[leaf] (c1) at (-0.35,-0.90) {$\psi_1$};
\node[leaf] (c2) at (0.35,-0.90) {$\psi_2$};
\draw (a)--(b); \draw (b)--(c1); \draw (b)--(c2);
\node at (0.38,0.02) {};
\end{scope}
\node at (1.35,-0.45) {$\changeto$};
\begin{scope}[shift={(2.65,0)}]
\node[op] (a) {$\land$};
\node[op] (b1) at (-0.45,-0.45) {$G$};
\node[op] (b2) at (0.45,-0.45) {$G$};
\node[leaf] (c1) at (-0.45,-0.90) {$\psi_1$};
\node[leaf] (c2) at (0.45,-0.90) {$\psi_2$};
\draw (a)--(b1); \draw (a)--(b2);
\draw (b1)--(c1); \draw (b2)--(c2);
\node at (-0.12,-0.48) {};
\node at (0.78,-0.48) {};
\end{scope}
\end{tikzpicture}
}
&
\RuleCell{\eqref{eq:eventually push forward}}{
\begin{tikzpicture}[
    baseline=(current bounding box.center),
    scale=0.72,
    every node/.style={font=\tiny},
    op/.style={circle,draw,inner sep=0.8pt,minimum size=3.4mm},
    leaf/.style={draw,rounded corners=0.8pt,inner sep=1pt},
]
\begin{scope}
\node[op] (a) {$F$};
\node[op] (b) at (0,-0.45) {$\lor$};
\node[leaf] (c1) at (-0.35,-0.90) {$\psi_1$};
\node[leaf] (c2) at (0.35,-0.90) {$\psi_2$};
\draw (a)--(b); \draw (b)--(c1); \draw (b)--(c2);
\node at (0.38,0.02) {};
\end{scope}
\node at (1.35,-0.45) {$\changeto$};
\begin{scope}[shift={(2.65,0)}]
\node[op] (a) {$\lor$};
\node[op] (b1) at (-0.45,-0.45) {$F$};
\node[op] (b2) at (0.45,-0.45) {$F$};
\node[leaf] (c1) at (-0.45,-0.90) {$\psi_1$};
\node[leaf] (c2) at (0.45,-0.90) {$\psi_2$};
\draw (a)--(b1); \draw (a)--(b2);
\draw (b1)--(c1); \draw (b2)--(c2);
\node at (-0.12,-0.48) {};
\node at (0.78,-0.48) {};
\end{scope}
\end{tikzpicture}
}
&
\RuleCell{\eqref{eq:extract-or}}{
\begin{tikzpicture}[
    baseline=(current bounding box.center),
    scale=0.72,
    every node/.style={font=\tiny},
    op/.style={circle,draw,inner sep=0.8pt,minimum size=3.4mm},
    leaf/.style={draw,rounded corners=0.8pt,inner sep=1pt},
]
\begin{scope}
\node[op] (a) {$\land$};
\node[leaf] (b1) at (-0.40,-0.45) {$\psi_1$};
\node[op]   (b2) at (0.40,-0.45) {$\lor$};
\node[leaf] (c1) at (0.10,-0.90) {$\psi_2$};
\node[leaf] (c2) at (0.70,-0.90) {$\psi_3$};
\draw (a)--(b1); \draw (a)--(b2); \draw (b2)--(c1); \draw (b2)--(c2);
\end{scope}
\node at (1.45,-0.45) {$\changeto$};
\begin{scope}[shift={(2.75,0)}]
\node[op] (a) {$\lor$};
\node[op] (b1) at (-0.50,-0.45) {$\land$};
\node[op] (b2) at (0.50,-0.45) {$\land$};
\node[leaf] (c11) at (-0.80,-0.90) {$\psi_1$};
\node[leaf] (c12) at (-0.28,-0.90) {$\psi_2$};
\node[leaf] (c21) at (0.28,-0.90) {$\psi_1$};
\node[leaf] (c22) at (0.80,-0.90) {$\psi_3$};
\draw (a)--(b1); \draw (a)--(b2);
\draw (b1)--(c11); \draw (b1)--(c12);
\draw (b2)--(c21); \draw (b2)--(c22);
\end{scope}
\end{tikzpicture}
}
&
\RuleCell{\eqref{eq:release-sound}}{
\begin{tikzpicture}[
    baseline=(current bounding box.center),
    scale=0.72,
    every node/.style={font=\tiny},
    op/.style={circle,draw,inner sep=0.8pt,minimum size=3.4mm},
    leaf/.style={draw,rounded corners=0.8pt,inner sep=1pt},
]
\begin{scope}
\node[op] (a) {$R$};
\node[leaf] (b1) at (-0.35,-0.60) {$\psi_1$};
\node[leaf] (b2) at (0.35,-0.60) {$\psi_2$};
\draw (a)--(b1); \draw (a)--(b2);
\node at (0.40,0.02) {};
\end{scope}
\node at (1.20,-0.30) {$\changeto$};
\begin{scope}[shift={(2.45,0)}]
\node[op] (a) {$\lor$};
\node[op] (b1) at (-0.85,-0.45) {$F$};
\node[op] (b2) at (0.85,-0.45) {$G$};
\node[leaf] (c1) at (-0.85,-0.90) {$\psi_1$};
\node[leaf] (c2) at (0.85,-0.90) {$\psi_2$};
\draw (a)--(b1); \draw (a)--(b2);
\draw (b1)--(c1); \draw (b2)--(c2);
\node at (-0.12,-0.48) {};
\node at (1.22,-0.48) {};
\end{scope}
\end{tikzpicture}
}
\\[2mm]

\RuleCell{\eqref{eq:pe5}}{%
\begin{tikzpicture}[
    baseline=(current bounding box.center),scale=0.72,
    every node/.style={font=\tiny},
    op/.style={circle,draw,inner sep=0.8pt,minimum size=3.4mm},
    leaf/.style={draw,rounded corners=0.8pt,inner sep=1pt}]
\begin{scope}
\node[op] (a) {$F$};
\node[op] (b) at (0,-0.45) {$U$};
\node[leaf] (c1) at (-0.35,-0.90) {$\psi_1$};
\node[leaf] (c2) at (0.35,-0.90) {$\psi_2$};
\draw (a)--(b); \draw (b)--(c1); \draw (b)--(c2);
\node at (0.52,0.02) {};
\node at (0.52,-0.45) {};
\end{scope}
\node at (1.20,-0.45) {$\changeto$};
\begin{scope}[shift={(2.50,0)}]
\node[op] (a) {$\land$};
\node[op] (b1) at (-0.60,-0.45) {$G$};
\node[op] (b2) at (0.60,-0.45) {$G$};
\node[leaf] (c1) at (-0.60,-0.90) {$\psi_1$};
\node[leaf] (c2) at (0.60,-0.90) {$\psi_2$};
\draw (a)--(b1); \draw (a)--(b2);
\draw (b1)--(c1); \draw (b2)--(c2);
\node[anchor=west,xshift=1pt] at (b1.east) {};
\node[anchor=north,yshift=-1.5pt] at (c2.south) {};
\end{scope}
\end{tikzpicture}%
}%
&
\RuleCell{\eqref{eq:pe1}}{
\begin{tikzpicture}[
    baseline=(current bounding box.center),
    scale=0.72,
    every node/.style={font=\tiny},
    op/.style={circle,draw,inner sep=0.8pt,minimum size=3.4mm},
    leaf/.style={draw,rounded corners=0.8pt,inner sep=1pt},
]
\begin{scope}
\node[op] (a) {$F$};
\node[leaf] (b) at (0,-0.60) {$\psi$};
\draw (a)--(b);
\node at (0.55,0.02) {};
\end{scope}
\node at (1.20,-0.30) {$\changeto$};
\begin{scope}[shift={(2.35,0)}]
\node[op] (a) {$G$};
\node[leaf] (b) at (0,-0.60) {$\psi$};
\draw (a)--(b);
\node at (0.42,0.02) {};
\end{scope}
\end{tikzpicture}
}
&
\RuleCell{\eqref{eq:pe2}}{
\begin{tikzpicture}[
    baseline=(current bounding box.center),
    scale=0.72,
    every node/.style={font=\tiny},
    op/.style={circle,draw,inner sep=0.8pt,minimum size=3.4mm},
    leaf/.style={draw,rounded corners=0.8pt,inner sep=1pt},
]
\begin{scope}
\node[op] (a) {$F$};
\node[op] (b) at (0,-0.45) {$\land$};
\node[leaf] (c1) at (-0.35,-0.90) {$\psi_1$};
\node[leaf] (c2) at (0.35,-0.90) {$\psi_2$};
\draw (a)--(b); \draw (b)--(c1); \draw (b)--(c2);
\node at (0.60,0.02) {};
\end{scope}
\node at (1.35,-0.45) {$\changeto$};
\begin{scope}[shift={(2.65,0)}]
\node[op] (a) {$\land$};
\node[op] (b1) at (-0.45,-0.45) {$G$};
\node[op] (b2) at (0.45,-0.45) {$G$};
\node[leaf] (c1) at (-0.45,-0.90) {$\psi_1$};
\node[leaf] (c2) at (0.45,-0.90) {$\psi_2$};
\draw (a)--(b1); \draw (a)--(b2);
\draw (b1)--(c1); \draw (b2)--(c2);
\node at (-0.12,-0.48) {};
\node at (0.78,-0.48) {};
\end{scope}
\end{tikzpicture}
}
&
\RuleCell{\eqref{eq:pe3}}{
\begin{tikzpicture}[
    baseline=(current bounding box.center),
    scale=0.72,
    every node/.style={font=\tiny},
    op/.style={circle,draw,inner sep=0.8pt,minimum size=3.4mm},
    leaf/.style={draw,rounded corners=0.8pt,inner sep=1pt},
]
\begin{scope}
\node[op] (a) {$U$};
\node[leaf] (b1) at (-0.35,-0.60) {$\psi_1$};
\node[leaf] (b2) at (0.35,-0.60) {$\psi_2$};
\draw (a)--(b1); \draw (a)--(b2);
\node at (0.60,0.02) {};
\end{scope}
\node at (1.20,-0.30) {$\changeto$};
\begin{scope}[shift={(2.50,0)}]
\node[op] (a) {$\land$};
\node[op] (b1) at (-0.75,-0.45) {$G$};
\node[op] (b2) at (0.75,-0.45) {$G$};
\node[leaf] (c1) at (-0.75,-0.90) {$\psi_1$};
\node[leaf] (c2) at (0.75,-0.90) {$\psi_2$};
\draw (a)--(b1); \draw (a)--(b2);
\draw (b1)--(c1); \draw (b2)--(c2);
\node at (-0.15,-0.48) {};
\node at (1.12,-0.48) {};
\end{scope}
\end{tikzpicture}
}
&
\RuleCell{\eqref{eq:pe4}}{
\begin{tikzpicture}[
    baseline=(current bounding box.center),
    scale=0.72,
    every node/.style={font=\tiny},
    op/.style={circle,draw,inner sep=0.8pt,minimum size=3.4mm},
    leaf/.style={draw,rounded corners=0.8pt,inner sep=1pt},
]
\begin{scope}
\node[op] (a) {$F$};
\node[op] (b) at (0,-0.45) {$G$};
\node[leaf] (c) at (0,-0.90) {$\psi$};
\draw (a)--(b); \draw (b)--(c);
\node at (0.52,0.02) {};
\node at (0.52,-0.45) {};
\end{scope}
\node at (1.35,-0.45) {$\changeto$};
\begin{scope}[shift={(2.65,0)}]
\node[op] (a) {$G$};
\node[leaf] (b) at (0,-0.68) {$\psi$};
\draw (a)--(b);
\node at (0.95,0.02) {};
\end{scope}
\end{tikzpicture}
}

\\[1.5mm]
\multicolumn{5}{@{}c@{}}{%
\begin{minipage}[t]{0.98\textwidth}
\noindent
\RuleCellFlex{0.33}{\eqref{eq:g-disjunction-sound}}{%
\resizebox{\linewidth}{!}{%
\begin{tikzpicture}[
    baseline=(current bounding box.center),
    scale=0.68,
    every node/.style={font=\tiny},
    op/.style={circle,draw,inner sep=0.8pt,minimum size=3.4mm},
    leaf/.style={draw,rounded corners=0.8pt,inner sep=1pt},
    ann/.style={inner sep=0.3pt}
]
\path (5.55,0.62); 

\node[op] (L0) at (0,-0.45) {$G$};
\node[op] (L1) at (0,-0.90) {$\lor$};
\node[leaf] (P1) at (-0.50,-1.35) {$\psi_1$};
\node[leaf] (PN) at ( 0.50,-1.35) {$\psi_N$};
\node[ann] at (0,-1.35) {\scalebox{0.55}{$\cdots$}};
\draw (L0)--(L1);
\draw (L1)--(P1);
\draw (L1)--(PN);
\node at (1.10,-0.90) {$\changeto$};

\node[op] (R0) at (5.55,0) {$\lor$};
\node[ann,anchor=south,yshift=1pt] at (R0.north)
    {$\pi\in\Pi(N,n)$};

\node[op] (R1) at (2.65,-0.45) {$\land$};
\node[op] (R2) at (5.55,-0.45) {$\land$};
\node[ann] (D) at (7.45,-0.45) {$\cdots$};

\node[ann,anchor=east,xshift=-1pt] at (R1.west)
    {$\pi_1$};
\node[ann,anchor=east,xshift=-1pt] at (R2.west)
    {$\pi_2$};

\draw (R0)--(R1);
\draw (R0)--(R2);
\draw[->] (R0)--(D);

\node[op] (G11) at (1.95,-0.90) {$G$};
\node[op] (G1n) at (3.35,-0.90) {$G$};

\node[ann,anchor=west,xshift=1pt] at (G11.east) {$\cdots$};
\node[ann,anchor=west,xshift=1pt] at (G1n.east) {};

\node[leaf] (Q11) at (1.95,-1.35) {$\psi_{\pi_1(1)}$};
\node[leaf] (Q1n) at (3.35,-1.35) {$\psi_{\pi_1(n)}$};
\node[ann] at (2.65,-1.35) {\scalebox{0.55}{$\cdots$}};

\draw (R1)--(G11);
\draw (R1)--(G1n);
\draw (G11)--(Q11);
\draw (G1n)--(Q1n);

\node[op] (G21) at (4.85,-0.90) {$G$};
\node[op] (G2n) at (6.25,-0.90) {$G$};

\node[ann,anchor=west,xshift=1pt] at (G21.east) {$\cdots$};
\node[ann,anchor=west,xshift=1pt] at (G2n.east) {};

\node[leaf] (Q21) at (4.85,-1.35) {$\psi_{\pi_2(1)}$};
\node[leaf] (Q2n) at (6.25,-1.35) {$\psi_{\pi_2(n)}$};
\node[ann] at (5.55,-1.35) {\scalebox{0.55}{$\cdots$}};

\draw (R2)--(G21);
\draw (R2)--(G2n);
\draw (G21)--(Q21);
\draw (G2n)--(Q2n);

\node[ann] at (4.10,-1.70)
    {};
\end{tikzpicture}%
}%
}%
\hfill
\RuleCellFlex{0.22}{\eqref{eq:ps1}}{%
\resizebox{\linewidth}{!}{%
\begin{tikzpicture}[
    baseline=(current bounding box.center),scale=0.72,
    every node/.style={font=\tiny},
    op/.style={circle,draw,inner sep=0.8pt,minimum size=3.4mm},
    leaf/.style={draw,rounded corners=0.8pt,inner sep=1pt}]
\begin{scope}
\node[op] (a) {$G$};
\node[op] (b) at (0,-0.45) {$F$};
\node[leaf] (c) at (0,-0.90) {$\psi$};
\draw (a)--(b); \draw (b)--(c);
\node at (0.45,0.02) {};
\node at (0.45,-0.45) {};
\end{scope}
\node at (1.15,-0.45) {$\changeto$};
\begin{scope}[shift={(2.30,0)}]
\node[op] (a) {$\land$};
\node[op] (b1) at (-0.62,-0.45) {$G$};
\node[op] (b3) at (0.55,-0.45) {$G$};
\node[op] (b2) at (2.50,-0.45) {$G$};
\node[leaf] (c1) at (-0.62,-0.90) {$\psi$};
\node[leaf] (c3) at (0.55,-0.90) {$\psi$};
\node[leaf] (c2) at (2.50,-0.90) {$\psi$};
\draw (a)--(b1); \draw (a)--(b3); \draw (a)--(b2);
\draw (b1)--(c1); \draw (b3)--(c3); \draw (b2)--(c2);
\node[anchor=west,xshift=1.5pt] at (b1.east) {};
\node[anchor=west,xshift=1.5pt] at (b3.east) {};
\node[anchor=west,xshift=1.5pt] at (b2.east) {};
\node at (1.72,-0.45) {$\cdots$};
\end{scope}
\end{tikzpicture}%
}%
}%
\hfill
\RuleCellFlex{0.44}{\eqref{eq:ps2}}{%
\resizebox{\linewidth}{!}{%
\begin{tikzpicture}[
    baseline=(current bounding box.center),scale=0.70,
    every node/.style={font=\tiny},
    op/.style={circle,draw,inner sep=0.7pt,minimum size=3.3mm},
    leaf/.style={draw,rounded corners=0.8pt,inner sep=0.9pt},
    ann/.style={font=\tiny,inner sep=0.5pt}]
\begin{scope}
\node[op] (a) {$G$};
\node[op] (b) at (0,-0.58) {$U$};
\node[leaf] (c1) at (-0.48,-1.16) {$\psi_1$};
\node[leaf] (c2) at (0.48,-1.16) {$\psi_2$};
\draw (a)--(b); \draw (b)--(c1); \draw (b)--(c2);
\node[ann,anchor=west,xshift=2pt] at (a.east) {};
\node[ann,anchor=west,xshift=2pt] at (b.east) {};
\end{scope}
\node at (1.30,-0.58) {$\changeto$};
\begin{scope}[shift={(2.42,0)}]
\node[op] (A) at (3.40,0) {$\land$};
\node[op] (B1) at (0.00,-0.58) {$\land$};
\node[op] (G11) at (-0.72,-1.16) {$G$};
\node[op] (G12) at (0.72,-1.16) {$G$};
\node[leaf] (P11) at (-0.72,-1.74) {$\psi_1$};
\node[leaf] (P12) at (0.72,-1.74) {$\psi_2$};
\node[op] (B2) at (2.75,-0.58) {$\land$};
\node[op] (G21) at (2.03,-1.16) {$G$};
\node[op] (G22) at (3.47,-1.16) {$G$};
\node[leaf] (P21) at (2.03,-1.74) {$\psi_1$};
\node[leaf] (P22) at (3.47,-1.74) {$\psi_2$};
\node[op] (B3) at (6.90,-0.58) {$\land$};
\node[op] (G31) at (6.18,-1.16) {$G$};
\node[op] (G32) at (7.62,-1.16) {$G$};
\node[leaf] (P31) at (6.18,-1.74) {$\psi_1$};
\node[leaf] (P32) at (7.62,-1.74) {$\psi_2$};
\draw (A)--(B1); \draw (A)--(B2); \draw (A)--(B3);
\foreach \w in {1,2,3} {
  \draw (B\w)--(G\w1); \draw (B\w)--(G\w2);
  \draw (G\w1)--(P\w1); \draw (G\w2)--(P\w2);
}
\node[ann,anchor=west,xshift=1pt] at (G11.east) {};
\node[ann,anchor=west,xshift=1pt] at (G12.east) {};
\node[ann,anchor=west,xshift=1pt] at (G21.east) {};
\node[ann,anchor=west,xshift=1pt] at (G22.east) {};
\node[ann,anchor=west,xshift=1pt] at (G31.east) {};
\node[ann,anchor=west,xshift=1pt] at (G32.east) {};
\node[ann] at (5.03,-1.16) {$\cdots$};
\end{scope}
\end{tikzpicture}%
}%
}%
\end{minipage}%
}
\\
\end{tabular}
\endgroup

%% file: sections/pruning.tex
After obtaining a parametric DNF formula $\psi_{\mathrm{DNF}}(\taupar)$, with
$\taupar\in\mathcal T$, the original specification is represented as
$N_D$ alternative terms, each consisting of a conjunction of temporally
constrained predicates. In particular, consider a term
\begin{equation}
\label{eq:pruning-term}
\term_j(\taupar)
=
\bigwedge_{k=1}^{N_j}
G_{[a_{jk}(\taupar),b_{jk}(\taupar)]}
\mu_{jk}.
\end{equation}
The temporal intervals specify when each predicate must hold and determine the possible ordering and overlap of the corresponding requirements. Before trajectory generation, some terms can be discarded if they are infeasible for every $\taupar\in\mathcal T$. We consider two sufficient certificates of term
infeasibility: \emph{logical infeasibility} and
\emph{dynamic infeasibility}.

\begin{proposition}[Logical infeasibility]
\label{prop:logical-infeasibility}
Consider the term $\term(\taupar)
=
\bigwedge_k
G_{[a_k(\taupar),b_k(\taupar)]}
\mu_k,\;\taupar\in\mathcal T,$ with predicate sets
$\mathcal H_k$ as per \eqref{eq:general predicate set}.  If there exists a pair $(k_1,k_2)$ such that
\begin{subequations}
\label{eq:logical infeasibility}
\begin{gather}
a_{k_1}(\taupar)
\leq
b_{k_2}(\taupar)\; \text{and} \;  a_{k_2}(\taupar)
\leq
b_{k_1}(\taupar), \; \forall\taupar\in\mathcal T,\label{eq:time condition}
\\
\mathcal H_{k_1}
\cap
\mathcal H_{k_2}
\cap
\OutputWorkspace
=
\emptyset,\label{eq:intersection condition}
\end{gather}
\end{subequations}
then $\phi(\taupar)$ is infeasible, i.e., $\forall\taupar\in\mathcal T,\,
\nexists\,\vec y(t) : 
(\vec y,0)\models\phi(\taupar).$
\end{proposition}
\begin{proof}
    A logical infeasibility arises when $[a_{k_1}(\taupar),b_{k_1}(\taupar)]\cap [a_{k_2}(\taupar),b_{k_2}(\taupar)] \neq \emptyset,\; \forall \taupar \in \mathcal{T}$ (certified by \eqref{eq:time condition}), but the sets  $\mathcal H_{k_1}$ and $\mathcal H_{k_2}$ do not intersect in $\OutputWorkspace$ (by \eqref{eq:intersection condition}). By the semantics of the conjunction and $G$ operator, this would require a continuous signal $\vec{y}(t)\in \OutputWorkspace$ such that $\vec{y}(t)\in \mathcal H_{k_1} \cap \mathcal H_{k_2}$ for all $t\in [a_{k_1}(\taupar),b_{k_1}(\taupar)]\cap [a_{k_2}(\taupar),b_{k_2}(\taupar)]$, which is not possible since $\mathcal H_{k_1}$ and $\mathcal H_{k_2}$ are disjoint in $\OutputWorkspace$. 
\end{proof}

A second infeasibility condition accounts for the time
required to transition between predicate regions.
Consider two predicates $\mu_{k_1}$ and $\mu_{k_2}$
whose satisfaction intervals do not overlap.
If $\mu_{k_1}$ must be satisfied before $\mu_{k_2}$,
the output must transition from $\mathcal H_{k_1}$
to $\mathcal H_{k_2}$ within the available time
$a_{k_2}(\taupar)-b_{k_1}(\taupar)$.
The output-rate bounds introduced
in~\eqref{eq:output rate bound}  yields
a lower bound on the time required for this transition. Since the predicate functions are affine, their rates satisfy
\[
|\dot h_k(\vec y)|
=
|\vec d_k^\top\dot{\vec y}|
\leq
\dot{\bar h}_{\max,k},
\qquad
\dot{\bar h}_{\max,k}
:=
\max_{\dot{\vec y}\in\dot{\mathbb Y}_{\mathrm{ws}}}
|\vec d_k^\top\dot{\vec y}|.
\]
Therefore, for any admissible output trajectory connecting
$\vec y_1\in\mathcal H_{k_1}$ to
$\vec y_2\in\mathcal H_{k_2}$ over an interval $\delta t>0$, we have
\[
\begin{aligned}
|h_{k_2}(\vec y_2)-h_{k_2}(\vec y_1)|
&=
\left|
\int_t^{t+\delta t}
\dot h_{k_2}(\vec y(s))\,ds
\right|
\leq
\dot{\bar h}_{\max,k_2}\,\delta t.
\end{aligned}
\]
Assuming $\dot{\bar h}_{\max,k_2}>0$, a lower bound
on the transition time is thus given by
\begin{equation}
\delta t_{k_1\rightarrow k_2}
:=
\inf_{
\vec y_1\in\mathcal H_{k_1}\cap\OutputWorkspace, \vec y_2\in\mathcal H_{k_2}\cap\OutputWorkspace
}
\frac{
|h_{k_2}(\vec y_2)-h_{k_2}(\vec y_1)|
}{
\dot{\bar h}_{\max,k_2}
}.
\end{equation}
Due to the linearity of the output set $\dot{\mathbb{Y}}$, the bound $\dot{\bar h}_{\max,k}$ can be obtained via linear programming, as well as $\delta t_{k_1\rightarrow k_2}$, for any pair $k_1$, $k_2$. The following is a sufficient condition for dynamic infeasibility resulting from these given arguments.

\begin{proposition}[Dynamic infeasibility]
\label{prop:dynamic-infeasibility}
Consider the term
$\term(\taupar)=
\bigwedge_k G_{[a_k(\taupar),b_k(\taupar)]}\mu_k$,
with $\taupar\in\mathcal T$.
Suppose there exists a pair $(k_1,k_2)$ whose predicate
regions are disjoint over the admissible output workspace,
i.e.,
\[
\mathcal H_{k_1}\cap\mathcal H_{k_2}
\cap\OutputWorkspace=\emptyset.
\]
If it holds that
\begin{subequations}
\label{eq:dynamics infeasibility}
\begin{align}
a_{k_2}(\taupar)-b_{k_1}(\taupar)
&<\delta t_{k_1\rightarrow k_2}, \;\forall \taupar\in\mathcal T\\
a_{k_1}(\taupar)-b_{k_2}(\taupar)
&<\delta t_{k_2\rightarrow k_1},\; \forall \taupar\in\mathcal T,
\end{align}
\end{subequations}
then the term is infeasible for every
$\taupar\in\mathcal T$.
\end{proposition}

The conditions in
Propositions~\ref{prop:logical-infeasibility}
and~\ref{prop:dynamic-infeasibility}
can be evaluated efficiently through linear programming since all considered functions are affine, and the sets $\mathcal{T}$, $\OutputWorkspace$, and $\dot{\mathbb{Y}}_{\mathrm{ws}}$ are polyhedral.
The effectiveness of dynamic pruning depends on the
tightness of the output-rate bounds, with more conservative
bounds yielding smaller estimated transition times make pruning less effective.

%% file: sections/tvs.tex
After obtaining the parametric DNF formula as per the previous section, we have a set of $N_D$ terms of the form
\begin{equation}\label{eq:mid-term}
\term(\vec{\tau}) = \bigwedge_{k=1}^{N}G_{[a_{k}(\vec{\tau}),b_{k}(\vec{\tau})]} \mu_{k}, 
\end{equation}
whose timing depends parametrically from a vector of times $\vec{\tau} \in \mathcal{T}$.
In this section, we consider a fixed parameter vector  $\bar{\taupar}\in\mathcal T$ that is selected, and we construct a time-varying output set for each term $\term_j(\bar{\taupar})$ (we omit the index $j$ in this section, since the procedure is identical for every index $j$ and every selected parameter $\bar{\taupar}\in\mathcal T$). Since the DNF is a disjunction of terms, satisfying any one of them is sufficient to satisfy $\psi_{\DNF}(\bar{\taupar})$ and, by \eqref{eq:dnf-soundness}, the original specification $\phi$. 

The advantage of DNF forms stems from the fact that, in previous works \cite{lindemann2025formal,maria}, it has been proved that for a given term $\term$ we can construct a time-varying set $\mathcal{B}^{\land}(t)$ such that
\begin{equation}\label{eq:term satisfaction}
\vec{y}(t) \in \mathcal{B}^{\land}(t), \quad \forall t\in [0,\max_{k}\{b_k\}] \; \Rightarrow \; (\vec{y},0) \models\term,
\end{equation}
where we highlight that by \eqref{eq:horizon times}, it holds $\max_{k}\{b_k\} = \horizon(\term)$. This process of obtaining a set-valued representation of the term $\term$ starts from the following proposition. 
\begin{proposition}[From \cite{lindemann2025formal,maria}]\label{prop:tvb}
Let $\varphi = G_{[a,b]}\mu$, with predicate function $h(\vec{y})$ and predicate set $\mathcal{H}$. Consider the function  
\begin{equation}
\bb(\vec{y},t):= \gamma(t) + h(\vec{y}),
\end{equation} where $\gamma : [0,b] \rightarrow \mathbb{R}$ is a continuous function of time. Given the time-varying set 
\begin{equation}
\mathcal{B}(t) := \{\vec{y}\in \OutputSet \mid \bb(\vec{y},t) \geq 0 \}
\end{equation}
and the initial conditions $(\config_0, \dot{\config}_0) \in \mathbb{X} \times \dot{\mathbb{X}}$, if it holds 
\begin{subequations}\label{eq:invariance constraint}
\begin{align}
\vec{y}(\config_0, \dot{\config}_0) \in \mathcal{B}(0) \label{eq:initial conditon primitive}\\
\mathcal{B}(t) \subseteq \mathcal{H},\; \forall t\in [a,b]\label{eq:satisfaction conditon primitive}\\
\mathcal{B}(t)\cap \OutputWorkspace \neq \emptyset, \;  \forall t \in [0,b] \label{eq:viable conditon primitive}
\end{align}
\end{subequations}
then $\vec{y}(t) \in \mathcal{B}(t),\; \forall t\in [0,b] \Rightarrow (\vec{y},0) \models \varphi$.  
\end{proposition}

Thus, to satisfy a simple formula of the form $\varphi = G_{[a,b]}\mu$, we can construct a function $\bb(\vec{y},t)$ that satisfies the conditions in \eqref{eq:invariance constraint}. In particular, condition~\eqref{eq:initial conditon primitive} requires the initial output to belong to $\mathcal B(0)$, while~\eqref{eq:satisfaction conditon primitive} ensures that membership in $\mathcal B(t)$ implies satisfaction of $\mu$ throughout $[a,b]$. Finally, condition~\eqref{eq:viable conditon primitive} guarantees that the time-varying set remains nonempty. We construct
$\mathcal B(t)$, following \cite{myrrt}, by parameterizing $\gamma(t)$ as a
continuous piecewise-linear function. Namely, 
for $b>0$, consider a sequence of time knots
\(
0=t_1<t_2<\cdots<t_n=b,
\)
including $t_{n_a}=a$ for some
$n_a\in\{1,\ldots,n\}$.
The function $\gamma(t)$ is defined as
\begin{equation}
\label{eq:gamma}
\gamma(t)=
\gamma_r+
\frac{\gamma_{r+1}-\gamma_r}{t_{r+1}-t_r}
(t-t_r),
\quad
t\in[t_r,t_{r+1}],
\end{equation}
for $r=1,\ldots,n-1$, where
$\vec\gamma=[\gamma_1,\ldots,\gamma_n]^\top$
contains the values of $\gamma(t)$ at the knots.
The time knots are selected beforehand, whereas
$\vec\gamma$ constitutes the vector of design variables. We then enforce the conditions in~\eqref{eq:invariance constraint}
through the following sufficient constraints on
$\vec\gamma$:
\begin{subequations}
\label{eq:gamma conditions}
\begin{align}
\gamma_1+
h(\vec y(\config_0,\dot{\config}_0))
&\geq0,\label{eq:initially feasible}\\
\gamma_{r+1}-\gamma_r&\leq0,
\quad r=1,\ldots,n-1,\label{eq:monotonicity}\\
\gamma_{n_a}&\leq-\varepsilon,
\qquad \varepsilon>0,
\label{eq:satsfaction}\\
\hat{\vec\xi}\in\OutputWorkspace, \; h(\hat{\vec\xi})+\gamma_n&\geq0,\label{eq:nonemptyness}
\end{align}
\end{subequations}
Condition~\eqref{eq:initially feasible} guarantees
initial membership in $\mathcal B(0)$.
The monotonicity constraints in~\eqref{eq:monotonicity}
ensure that $\gamma(t)$ is nonincreasing.
Consequently,~\eqref{eq:satsfaction} implies
$\gamma(t)\leq-\varepsilon$ for every $t\in[a,b]$.
Hence, $\vec y(t)\in\mathcal B(t)$ implies
$h(\vec y(t))\geq\varepsilon>0$ for all $t\in [a,b]$,
establishing~\eqref{eq:satisfaction conditon primitive}. Moreover, since $\gamma(t)\geq\gamma(b)$ for
all $t\in[0,b]$, the sets $\mathcal B(t)$
are monotonically shrinking, i.e.,
\[
\mathcal B(t_1)\supseteq\mathcal B(t_2),
\qquad 0\leq t_1\leq t_2\leq b.
\]
Finally, \eqref{eq:nonemptyness} ensures the existence of a witness $\hat{\vec\xi} \in \OutputWorkspace$ such that
$\hat{\vec\xi}\in\mathcal B(b)$ since ($\gamma(b) = \gamma_n$). Together with the monotonicity property, this implies that $\hat{\vec\xi}\in\mathcal B(t)$ for all $t\in[0,b]$, proving
\eqref{eq:viable conditon primitive}.

When we now consider a term $\term=
\bigwedge_{k=1}^{N} G_{[a_k,b_k]}\mu_k$, we construct a time-varying set $\mathcal B_k(t)$ for each conjunct, following
Proposition~\ref{prop:tvb}, while we add additional constraints to enforce that such sets have non-empty intersection. Namely, let $T=\max_k \{b_k\}$ and define
\begin{equation}
\label{eq:conjunction-tvs}
\begin{aligned}
\mathcal B^\land(t)
&:=
\bigcap_{k\in\mathcal A(t)}
\mathcal B_k(t),\\
\mathcal A(t)
&:=
\left\{
k\in\{1,\ldots,N\}
\mid t\leq b_k
\right\},
\end{aligned}
\end{equation}
for $t\in[0,T]$.
The set $\mathcal A(t)$ contains the conjuncts whose
deadlines have not yet passed. In particular,
each constraint is retained until its deadline $b_k$,
after which it can be removed. By Proposition~\ref{prop:tvb} and the Boolean semantics
of conjunction, it follows that any output trajectory satisfying
$\vec y(t)\in\mathcal B^\land(t),\; \forall t\in[0,T]$ also satisfies $(\vec y,0)\models\term$ as per \eqref{eq:term satisfaction}. Although to ensure that $\mathcal B^\land(t)$ remains nonempty, it is necessary to account for the intersections of the individual time-varying sets. Namely, we introduce an auxiliary
witness $\vec\xi_k\in\OutputSet$ for each $k=1, \ldots, N$ and impose
\begin{equation}
\label{eq:intersection-nonempty}
h_l(\vec\xi_k)+\gamma_l(b_{k})\geq0,
\qquad
\forall l\in\mathcal A(b_k).
\end{equation}
which guarantees $\vec\xi_k\in\mathcal B^\land(b_k)$. Since each $\mathcal B_k(t)$ is monotonically shrinking
until its deadline $b_k$, condition~\eqref{eq:intersection-nonempty} also guarantees non-emptiness between consecutive deadlines. Indeed, for any $t\in[0,T]$, consider the earliest deadline $b_k$ such that $b_k\geq t$. Then $\mathcal A(t)=\mathcal A(b_k)$ and
\[
\mathcal B_l(t)\supseteq\mathcal B_l(b_k),
\qquad \forall l\in\mathcal A(t).
\]
Therefore,
\(
\vec\xi_k\in\mathcal B^\land(b_k)
\subseteq\mathcal B^\land(t),
\)
which proves that
$\mathcal B^\land(t)\neq\emptyset$
for all $t\in[0,T]$. We refer to \cite[Sec. IV]{myrrt} for details.

In summary, for a fixed parameter vector
$\bar{\taupar}\in\mathcal T$, the functions
$\gamma_k(t), k=1,\ldots,N$ defining the set
$\mathcal B^\land(t)$ can be obtained by solving
the following optimization problem:
\begin{subequations}
\label{eq:linear-design}
\begin{align}
\operatorname{TVS}(\term(\bar{\taupar})):&
\;\min_{\{\vec\gamma_k\}_{k=1}^N,\{\vec\xi_k\}_{k=1}^N}
\;
\sum_{k=1}^{N}\sum_{r=1}^{n_k-1}\|\vec\gamma_{k,r+1} - \vec\gamma_{k,r}\|^2
\\
\text{subject to}\quad
&
h_k(\vec y_0)+\gamma_{k,1}\geq0,
\; \forall k = 1, \ldots, N,
\\
&
\gamma_{k,n_{a,k}}\leq-\varepsilon,
\;\forall k = 1, \ldots, N,
\\
&
\hspace{-0.5cm}\gamma_{k,r+1}-\gamma_{k,r}\leq0,
\begin{array}{l}
     \forall k = 1, \ldots, N  \\
     \forall r=1,\ldots,n_k-1, 
\end{array}
\\
&
\vec\xi_k\in\OutputWorkspace,
\;\forall k = 1, \ldots, N
\\
&
\hspace{-0.5cm} h_l(\vec\xi_k)+\gamma_l(b_k)\geq0,
\; \begin{array}{l}
    \forall  l\in\mathcal A(b_k)\\
\forall k=1, \ldots, N
\end{array}
\end{align}
\end{subequations}
where $\vec y_0=\vec y(\config_0,\dot{\config}_0)$,
$n_k$ denotes the number of time knots associated
with the $k$-th conjunct, and $n_{a,k}$ identifies
the knot corresponding to $a_k$. Since the predicate functions are affine,
\eqref{eq:linear-design} is a convex quadratic program. The quadratic objective penalizes the
magnitude of the slopes $\gamma_k(t)$, while the
constraints enforce the required satisfaction and
non-emptiness conditions. For each term $\term_j(\bar{\taupar})$,
a feasible solution of~\eqref{eq:linear-design}
defines a time-varying set
$\mathcal B_j^\land(t)$ satisfying
\begin{equation}
\label{eq:sat_implications}
\begin{aligned}
&\vec y(t)\in\mathcal B_j^\land(t),
\quad
\forall t\in[0,\horizon(\term_j(\bar{\taupar}))] \Rightarrow
(\vec y,0)\models\term_j(\bar{\taupar})
\\
&\qquad\Rightarrow
(\vec y,0)\models\psi_{\DNF}(\bar{\taupar}) \Rightarrow
(\vec y,0)\models\phi,
\end{aligned}
\end{equation}
such that the original STL satisfaction requirement is
reduced to a sufficient time-varying output constraint,
which we use to guide KPIECE toward task satisfaction.

%% file: sections/kpiece_planner_sa.tex
Kinodynamic Motion Planning by Interior-Exterior Cell Exploration (KPIECE)~\cite{kpiece}
is a randomized motion-planning algorithm for finding dynamically feasible trajectories
for nonlinear systems, such as~\eqref{eq:single agent dynamics}. Randomized planning algorithms have shown great potential for trajectory planning for high-dimensional nonlinear systems in cluttered workspaces, especially when an initial guess of a satisfying trajectory is not available. In its standard form, KPIECE searches for a trajectory in $\StateSet_{\mathrm{free}}$ connecting an initial state to a
goal region. We use it here instead to find an output trajectory $\vec{y}(t) \in \OutputWorkspace$ that satisfies $\phi$. Namely, we leverage the set-based representation of the STL task $\psi_{\DNF}(\vec{\tau}), \vec{\tau} \in \mathcal{T}$, as per Sec. \ref{sec:tvs}, to extend KPIECE to the satisfaction of complex STL formulas in the following manner: assuming a parameter $\bar{\vec{\tau}} \in \mathcal{T}$ is fixed and a DNF term $\term_{j}(\bar{\taupar})$ is selected for satisfying $\psi_{\DNF}(\vec{\tau})$, then the planner operates on the time-varying feasible set
$\mathcal{B}^{\land}_{j}(t)$, obtained by solving $\text{TVS}(\term_{j}(\bar{\taupar}))$ in \eqref{eq:linear-design}, by searching for trajectory whose output remains inside $\mathcal{B}^{\land}_{j}(t)$ throughout the formula horizon. In KPIECE, this is done by partitioning the joint time-output workspace $[0,\horizon(\term_{j}(\bar{\taupar}))]\times \OutputWorkspace$ via a \textit{cell decomposition} (Sec. \ref{sec:cell-decomposition}) and by incrementally growing a tree of trajectories, termed \textit{motions}, that explores the workspace toward the frontier of unexplored cells under a user-defined feedback law (Sec. \ref{sec:motion}). If no trajectory is found whose output evolves in $\mathcal{B}^{\land}_j(t)$, another parameter vector $\bar{\taupar}$ is attempted. In the next subsections, we outline STL-KPIECE in Alg.~\ref{alg:stl-kpiece}, by formally defining the concept of \emph{cell decomposition} and a \emph{tree of motions}.


\subsection{Cell Decomposition}
\label{sec:cell-decomposition}
Consider a term $\term_{j}(\bar{\taupar})$ is selected, with fixed parameter $\bar{\taupar} \in \mathcal{T}$ (for simplicity we refer to $\term_{j}$ here after, omitting the selected parameter). We partition the joint time-output space $[0,\horizon(\term_{j})]\times\OutputWorkspace \subset\mathbb{R}^{n_y+1}$ into a regular grid of cells as per Fig. \ref{fig:kpiece}-(a) and Fig. \ref{fig:kpiece}-(b). A cell is identified as a region on the joint time-output state identified by an integer \textit{coordinate vector} $\vec{z}\in\mathbb{Z}^{n_y+1}$. Formally, let $\vec{o}=[\vec{o}_1,\ldots,\vec{o}_{n_y}]^\top\in\OutputWorkspace$ be a user-defined origin for $\OutputWorkspace$. Moreover, let $d_t>0$ denote a desired temporal resolution, and $d_k>0$, $k=1,\ldots,n_y$, denote the output-space resolutions along each output coordinate $\vec{y}_k$. We define the coordinate of a point $(t,\vec{y})$ as $\operatorname{coord}: (t,\vec{y}) \rightarrow \mathbb{Z}^{n_y+1}$
\begin{equation}
\label{eq:cell-coordinate-map}
\hspace{-0.2cm}\operatorname{coord}(t,\vec{y})
:=
\left[
    \left\lfloor\frac{t}{d_t}\right\rfloor,
    \left\lfloor\frac{\vec{y}_1-\vec{o}_1}{d_1}\right\rfloor,
    \ldots,
    \left\lfloor\frac{\vec{y}_{n_y}-\vec{o}_{n_y}}{d_{n_y}}\right\rfloor
\right]
\end{equation}
where the largest temporal coordinate is
\begin{equation}
\label{eq:max-time-cell-coordinate}
    z_{1,\max}
    =
    \left\lfloor
        \frac{\horizon(\term_{j})}{d_t}
    \right\rfloor .
\end{equation}

A \emph{cell} is the subset of time-output space with coordinate $\vec{z}$:
\begin{equation}
\label{eq:cell-definition}
\hspace{-0.3cm}\text{cell}(\vec{z})
    :=
    \left\{
        (t,\vec{y})
        \in
        [0,\horizon(\term_{j})]\times\OutputWorkspace
        |
        \text{coord}(t,\vec{y})=\vec{z}
    \right\}.
\end{equation}

\subsection{Motions}\label{sec:motion}
\begin{figure}[t]
    \centering
    \includegraphics[width=0.9\linewidth]{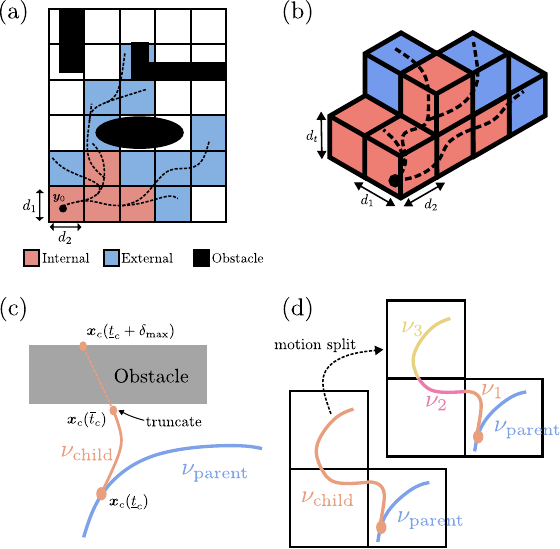}
    \caption{KPIECE planner: (a) Cell decomposition of the output space. White cells are unexplored; red cells are interior cells; blue cells are exterior cells (have at least one white neighbouring cell) (b) A visualization of the cells in the joint time-output space; (c) An example of motion truncation after hitting an obstacle; (d) An example of motion splitting. }
    \label{fig:kpiece}
\end{figure}

Based on the cell decomposition, KPIECE incrementally constructs a tree of dynamically feasible trajectory segments, referred to as \emph{motions} Fig.~\ref{fig:kpiece}-(a). Informally, a motion is a state trajectory satisfying \eqref{eq:single agent dynamics} and with a maximum duration $\delta_{\max}>0$. Motions are generated by propagating the system toward a given reference suitably sampled in the workspace $\OutputWorkspace$ using a user-defined feedback steering law. By concatenating motions, a child-parent relation tree of motion is incrementally constructed that yields the final desired satisfying trajectory. 

Formally, a motion is defined as the tuple
\begin{equation}
\label{eq:motion-definition}
    \nu =
    \bigl(
        p,\tlower,\tupper,\config,
        \kappa
    \bigr),
\end{equation}
where the index $p\in\mathbb{N}\cup\{-1\}$ identifies the parent motion from which $\nu$ originates, with $p=-1$ reserved for the root motion. The time $\tlower\in\mathbb{R}_{\geq 0}$ denotes the \emph{branching time} at which the motion departs from its parent, while $\tupper>\tlower$ denotes its terminal time. The function $\config:[\tlower,\tupper]\rightarrow\StateSet$ is the corresponding state trajectory, generated by the feedback law $\kappa:(\config,\dot{\config},\hat{\vec{y}})\mapsto\vec{u} \in \InputSet$, where $\hat{\vec{y}}\in\OutputWorkspace$ denotes a target point in the output space toward which the motion is steered by $\kappa$. For example, $\hat{\vec{y}}$ might represent the end-effector position of a manipulator, and $\kappa(\config,\dot{\config},\hat{\vec{y}})$ represents a state feedback on the manipulator's joints to drive the end-effector toward $\hat{\vec{y}}$. We do not require that the output $\hat{\vec{y}}$ is reached or that it enforces any particular constraint on the system, as trajectories that don't satisfy the constraints are removed from the tree, as we show shortly. 

Letting a starting root motion be an empty motion that only contains the initial state without any feedback law
\[
    \nu_0=(-1,0,0,\config_0, \cdot),
    \qquad
    \config_0(0)=\vec{x}_0,
\]
a tree of motions is defined by a set $\mathcal{M}$ of motions and a set of $\mathcal{E}_{\mathcal{M}} \subset \mathcal{M}\times \mathcal{M}$ motion pairs $(\nu_{\parent},\nu_{\child}) \in \mathcal{E}_{\mathcal{M}}$, where $\nu_{\parent}$ is the parent motion and $\nu_{\child}$ is the child motion.  Namely, from a \textit{parent motion} $\nu_{\parent}=(p_p,\tlower_p,\tupper_p,\config_p,\kappa_p)$, a \textit{child motion} $\nu_{\child}=(p_c,\tlower_c,\tupper_c,\config_c,\kappa_c)$ is obtained as follows. First the child branching time $\tlower_c\in[\tlower_p,\tupper_p]$
is sampled from the interval spanned by the parent. Then, given a maximum
expansion duration $\delta_{\max}>0$, and a reference $\hat{\vec{y}}_c$, the state feedback law
$\kappa_c(\config,\dot \config,\hat{\vec{y}}_c)$ is used to steer the system toward the output $\hat{\vec{y}}_c$, such that the child trajectory is derived by integration of the dynamics
\begin{equation}
\label{eq:motion-integration}
    \ddot{\config}_c(t)
    =f\!\left(\config_c(t),\dot{\config}_c(t),\kappa_c(\config_c(t),\dot{\config}_c(t),\hat{\vec{y}}_c)\right),
\end{equation}
for $t\in[\tlower_c,\tlower_c+\delta_{max}]$, starting from the parent initial condition $(\vec{x}_p(\tlower_c),\dot{\vec{x}}_p(\tlower_c))$. The particular choice of the feedback law $\kappa_c$ is a design choice, and its role is to bias the
planning tree expansion toward the satisfaction of the given formula $\term_j$ while moving toward a selected target $\hat{\vec{y}}_c$ to favour exploration of the workspace. We specify how $\hat{\vec{y}}_c$ is selected in Sec. \ref{sec:stl-kpiece-algorithm} and we provide examples of feedback controllers suitable for planning in the numerical examples in Sec. \ref{sec:numerical experiments}.

Since the objective is to obtain collision-free trajectories satisfying the
time-varying set associated with the STL formula, the attempted expansion is truncated at the largest time for which both requirements remain satisfied:
\begin{equation}
\label{eq:motion expansion}
\begin{aligned}
\tupper_c
:=
&\underset{t\in[\tlower_c,\tlower_c+\delta_{max}]}{\text{argmax}}
\quad t
\\
&\hspace{-1.1cm}\text{subject to:}\;
\config_c(\tau)\in\StateSetFree,
&&
\forall\tau\in[\tlower_c,t],
\\
&\hspace{-1.1cm}\phantom{\text{such that:}\;} \dot{\config}_c(\tau)\in \dot{\StateSet},
&&
\forall\tau\in[\tlower_c,t],\\
&\hspace{-1.1cm}\phantom{\text{such that:}\;}
\vec{y}(\config_c(\tau),\dot \config_c(\tau))\in\mathcal{B}^{\land}_j(\tau)\cap \OutputWorkspace,
&&
\forall\tau\in[\tlower_c,t].
\end{aligned}
\end{equation}
We define the \emph{progress} of the new child motion as
\begin{equation}
\label{eq:progress}
    r_c
    =
    \frac{\tupper_c-\tlower_c}{\delta_{\text{max}}}
    \in(0,1].
\end{equation}
which measures the fraction of the attempted expansion that can be executed before violating either obstacle avoidance or the 
time-varying constraint $\mathcal{B}^{\land}_j(t)$ to enforce the satisfaction of the STL formula (see Fig.~\ref{fig:kpiece}-(c)). 
\begin{remark}
In practice, problem \eqref{eq:motion expansion} is a non-convex infinite-dimensional problem defined over a single time variable $t$. We solve it approximately by discretizing the time interval $[\tlower_c,\tlower_c+\delta_{\text{max}}]$ using the integration time step $dt>0$ that we use to integrate the dynamics in \eqref{eq:motion-integration} and finding the first time $\tupper_c$ that respects all the constraints. Thus, constraint satisfaction can only be guaranteed up to the resolution defined by $dt$.
\end{remark}

Based on the cell decomposition of the space, we can assign motions to cells and distinguish between explored cells and unexplored cells. Namely, we say that a motion $\nu=(p,\tlower,\tupper,\config,\kappa)$ belongs to $\text{cell}(\vec{z})$ ($\nu\in \text{cell}(\vec{z})$) if its output trajectory
\(
    t \mapsto \bigl(t,\vec{y}(\config(t),\dot{\config}(t))\bigr),
\)
\(
t\in[\tlower,\tupper],
\)
remains inside that $\text{cell}(\vec{z})$, i.e., 
\begin{equation}
\label{eq:motion-in-cell}
    \bigl(t,\vec{y}(\config(t),\dot{\config}(t))\bigr)
    \in\text{cell}(\vec{z}),
    \qquad
    \forall t\in[\tlower,\tupper].
\end{equation}
With an abuse of notation, the set of motions assigned to the $\cell(\vec{z})$ is then $\mathcal{M}(\vec{z})
    :=
    \left\{
        \nu \in \mathcal{M}
        \;\middle|\;
        \nu\in\text{cell}(\vec{z})
    \right\}.$

Since a single expansion, as per \eqref{eq:motion expansion}, may cross several cells  (See Fig.~\ref{fig:kpiece}-(d)), we might need to split a successful expansion among different cells. Namely, consider an expansion generating the child trajectory $\config_c:[\tlower_c,\tupper_c]\rightarrow\StateSet$, and let
\[
    \tlower_c=t_0<t_1<\cdots<t_q=\tupper_c
\]
denote the times at which the time-output trace $t\mapsto(t,\vec{y}(\config_c(t),\dot{\config}_c(t)))$ crosses a cell boundary. These times partition the expansion into intervals over which
\(
    \operatorname{coord}\bigl(t,\vec{y}(\config_c(t), \dot{\config}_c(t))\bigr)
\)
is constant. We denote these intervals by
$
    \mathcal{I}_i=[t_{i-1},t_i),
$
$
i=1,\ldots,q-1,
$
and
$
    \mathcal{I}_q=[t_{q-1},t_q].
$
The original child motion $\nu_{\child}$ is then represented by the sequence of motions
\begin{equation}
\label{eq:split-motion}
    \nu_c^i
    =
    \left(
        p_i,
        t_{i-1},
        t_i,
        \left.\config_c\right|_{\mathcal{I}_i},
        \kappa_c
    \right),
    \qquad
    i=1,\ldots,q,
\end{equation}
where
$\left.\config_c\right|_{\mathcal{I}_i}$
denotes the restriction of $\config_c$ to the interval $\mathcal{I}_i$.
The first segment $\nu_c^1$ has $\nu_{\parent}$ as its parent, while each subsequent segment $\nu_c^i$, $i\geq2$, has $\nu_c^{i-1}$ as its parent (See Fig.~\ref{fig:kpiece}-(d)).
Hence, the original expansion is converted into a chain of motions in the planning tree and assigned to the cell at coordinate
$$
\vec{z}_i= \operatorname{coord}\bigl(t,y(\config_c(t),\dot{\config}_c(t))\bigr), \qquad t\in\mathcal{I}_i,
$$
which is the unique cell coordinate associated with the $i$-th segment, and we assign each motion $\nu_c^i$ to $\mathcal{M}(\vec{z}_i)$. 
\subsection{Interior and Exterior Cells}
To navigate the cell decomposition of the joint time-output space, cells are divided into exterior and interior cells. A cell is said to be \emph{explored} if it contains at least one motion, i.e., if $\mathcal{M}(\vec{z})\neq\emptyset$. Let $\mathcal{Z}\subset\mathbb{Z}^{n_y+1}$ denote the set
of cell coordinates induced by $[0,\horizon(\term_j)]\times\OutputWorkspace$.
For any cell at coordinate $\vec{z}\in\mathcal{Z}$, we define its set of \emph{axial neighbours}
\begin{equation}
\label{eq:cell-neighbours}
    \text{Neigh}(\vec{z})
    :=
    \left\{
        \vec{z}'\in\mathcal{Z}
        \;\middle|\;
        \|\vec{z}'-\vec{z}\|_1=1
    \right\}.
\end{equation}
Informally, two cells are neighbours if their coordinates differ by one in exactly
one component and coincide in all the others. An
\emph{interior} cell has all neighbour cells already explored:
\begin{equation}
\label{eq:interior-cells}
    I
    :=
    \left\{
        \vec{z}
        \;\middle|\;
        \mathcal{M}(\vec{z})\neq\emptyset,
        \;\forall
        \vec{z}'\in\text{Neigh}(\vec{z}) : \mathcal{M}(\vec{z}')\neq\emptyset
    \right\},
\end{equation}
while \emph{exterior} cells have at least one unexplored neighbour:
\begin{equation}
\label{eq:exterior-cells}
    E
    :=
    \left\{
        \vec{z}
        \;\middle|\;
        \mathcal{M}(\vec{z})\neq\emptyset,
        \;
        \exists
        \vec{z}'\in\text{Neigh}(\vec{z})
        :
        \mathcal{M}(\vec{z}')=\emptyset
    \right\}.
\end{equation}

Exterior cells therefore form the frontier of the region currently explored by
the planner, which serve to efficiently guide the planner toward unexplored regions of the workspace. 

\subsection{The Algorithm}
\label{sec:stl-kpiece-algorithm}
At this point, we have all the elements to define our planner with an initialization, main loop, and termination section.

\textbf{Initialization}: At initialization, we consider a single parametric task $\term_j(\taupar)$ and a parameter guess  $\bar{\taupar} \in \mathcal{T}$, from which we derive the time-varying set $\mathcal{B}^\land_j(t)$ by solving $\text{TVS}(\term_j(\bar{\taupar}))$ in \eqref{eq:linear-design}. We then initialize a tree of motions with $\mathcal{M} = \{\nu_0\}$ starting from coordinate 
\begin{equation}
\label{eq:initial-cell}
    \vec{z}_0
    =
    \text{coord}(0,\vec{y}(\vec{x}_0,\dot{\config}_0)),
\end{equation}
and an empty edge set $\mathcal{E}_{\mathcal{M}}= \emptyset$. Moreover, at initialization we set $E=\{\vec{z}_0\},I=\emptyset$ (lines \ref{st:line:init-start}-\ref{st:line:init-end}). 

\textbf{Main loop}: In the main loop of the algorithm, we repeat the following procedure for a number $\maxiter \in \mathbb{N}$ of iterations: first, the planner chooses whether to expand from the exterior
or the interior set with probability $p_{\mathrm{ext}}\in[0,1]$ and $1-p_{\mathrm{ext}}$, respectively (line \ref{kpiece:line:sample cell}). A high $p_{\mathrm{ext}}$ biases the sampling to aggressively choose exterior cells and progress the space exploration. Within the selected set, the cell with the largest score is chosen:
\begin{equation}
\label{eq:sample-cell}
\begin{aligned}
\tilde{\vec{z}}
&=
\text{arg\,max}_{\vec{z}\in E}
\text{score}(\vec{z}),
&&
\text{with probability }p_{\mathrm{ext}},
\\
\tilde{\vec{z}}
&=
\text{arg\,max}_{\vec{z}\in I}
\text{score}(\vec{z}),
&&
\text{with probability }1-p_{\mathrm{ext}}.
\end{aligned}
\end{equation}
where the scoring function defines a metric that helps the planner select cells that have previously resulted in expansions with good progress and that have been recently explored. 

We define the cell score as follows. Let
$\iter_{\cell}(\vec{z})\in[1,\maxiter]$ denote the first planning iteration at
which the $\cell(\vec{z})$ is reached by a motion, and let
$n_{\mathrm{sel}}(\vec{z})$ denote the number of times that cell has been
selected for expansion. We initialize $n_{\mathrm{sel}}(\vec{z})=1$ when a cell
is first discovered, which acts as a pseudocount and avoids division by zero.
Furthermore, define
\begin{equation}
\label{eq:cell-progress-score}
    \theta(\vec{z})
    =
    \frac{
        1+
        \sum_{\nu_j\in\mathcal{M}(\vec{z})} r_j
    }{
        1+|\mathcal{M}(\vec{z})|
    }
    \in(0,1],
\end{equation}
where $r_j$ is the progress (as per \eqref{eq:progress}) associated with the expansion that generated
motion $\nu_j$. The quantity $\theta(\vec{z})$ therefore summarizes how
successfully previous expansions associated with the cell have progressed.
Cells with small $\theta(\vec{z})$ are those from which attempted expansions tend to be truncated early, for instance because they encounter obstacles or leave the time-varying feasible set as per \eqref{eq:motion expansion}. Finally, define
\begin{equation}
\label{eq:temporal-progress-score}
    \beta(\vec{z})
    =
    \frac{z_1}{z_{1,\max}}
    \in[0,1],
\end{equation}
which measures the temporal progress of the cell along the task horizon. With these new functions, the cell score is then
\begin{equation}
\label{eq:score}
    \text{score}(\vec{z})
    =
    \frac{
        \ln\!\bigl(\iter_{\cell}(\vec{z})+1\bigr)
    }{
        \ln(\maxiter+1)
    }
    \cdot
    \frac{
        e^{\,1-1/\theta(\vec{z})}
    }{
        n_{\mathrm{sel}}(\vec{z})
    }
    \cdot
    \beta(\vec{z}).
\end{equation}
The three factors in~\eqref{eq:score} serve complementary purposes. The first
favours cells discovered later in the search, thereby giving newly reached
regions an opportunity to be explored. The second favours cells whose previous
expansions achieved substantial progress, while the denominator
$n_{\mathrm{sel}}(\vec{z})$ penalizes cells that have already been selected
repeatedly. The last factor biases the search toward cells lying further along
the temporal horizon. Consequently, high-scoring cells are, in general, cells
that are relatively new, have produced successful expansions, have not been
over-selected, and represent progress toward completion of the STL task.

Once a coordinate $\tilde{\vec{z}}$ with maximum score is selected as per \eqref{eq:sample-cell}, a parent motion $\nu_{\parent}\in\mathcal{M}(\tilde{\vec{z}})$ is sampled from the set of motions in $\cell(\tilde{\vec{z}})$ (line \ref{kpiece:line:sample parent motion}) and a new child motion is expanded from this as per Section~\ref{sec:motion} (line \ref{kpiece:line:expand child}). During expansion, we select a reference output $\hat{\vec{y}}$ that is either sampled at random from the constraint set $\mathcal{B}_{j}(\tlower_c + \delta_{max})$, evaluated at time $\tlower_c + \delta_{max}$ in the future with probability $p_{\text{bias}}\in [0,1]$ or sampled at random in $\OutputWorkspace$ with probability $1-p_{\text{bias}}$. So at each iteration we have  
$$
\begin{aligned}
&\hat{\vec{y}} \in \mathcal{B}_{j}(\tlower_c + \delta_{max}) \; &&\text{with probability}, \;  p_{\text{bias}}\\
&\hat{\vec{y}} \in \OutputWorkspace \; &&\text{with probability} \; 1-p_{\text{bias}}.
\end{aligned}
$$
In essence, $p_{\text{bias}}$ represents the tradeoff between full exploration of random directions $(p_{\text{bias}}=0)$ and exploitation of the directions given by the time-varying constraint set $ \mathcal{B}_{j}(\tlower_c + \delta_{max})$ $(p_{\text{bias}}=1)$. After a child motion has been expanded, the valid part of its trajectory is split according to~\eqref{eq:split-motion} (line \ref{kpiece:line:split motions}) and the resulting parent-child motion pairs are added to the tree $\mathcal{E}_{\mathcal{M}}$ (line \ref{kpiece:line:update tree}). The interior and exterior sets are then updated
according to~\eqref{eq:interior-cells}--\eqref{eq:exterior-cells} (line \ref{kpiece:line:update cells}). In particular, newly reached cells typically enter $E$ because they lie on the
current exploration frontier. As neighbouring cells become explored, they may subsequently move from $E$ (exterior) to $I$ (interior). 
\begin{algorithm}[t]
\caption{STL-KPIECE}
\label{alg:stl-kpiece}
\begin{algorithmic}[1]
\State \textbf{Require} Time-varying set $\mathcal{B}_j(t)$ associated with $\term_j(\bar{\taupar})$
    \label{kpiece:line:define set}
\State \textbf{Init} $\nu_0\gets(-1,0,0,\config_0,\cdot)$, \label{st:line:init-start}
\State \textbf{Init} $\vec{z}_0\gets\text{coord}(0,y(\vec{x}_0,\dot{\vec{x}}_0))$
\State \textbf{Init} $\mathcal{M}(\vec{z}_0)\gets\{\nu_0\}$,
       $E\gets\{\vec{z}_0\}$,
       $I\gets\emptyset$, $\mathcal{E}_{\mathcal{M}} \gets \emptyset$ \label{st:line:init-end}
\For{$\iter=1,\ldots,\maxiter$}
    \State $\tilde{\vec{z}}
        \gets
        \text{SampleCell}(E,I,p_{\mathrm{ext}},
        \text{score})$
        \label{kpiece:line:sample cell}
    \State $\nu_{\parent}
        \gets
        \text{SampleMotion}(\mathcal{M}(\tilde{\vec{z}}))$
        \label{kpiece:line:sample parent motion}
    \State $\nu_{\child}
        \gets
        \text{ExpandMotion}
        (\nu_{\parent},\mathcal{B}_j(t),\delta_{\max},p_\text{bias})$
        \label{kpiece:line:expand child} 
    \If{$\nu_{\child}$ is valid}
        \State $\{\nu_i\} \gets \text{SplitMotionIntoCells}(\nu_{\child})$\label{kpiece:line:split motions}
        \State $\mathcal{E}_{\mathcal{M}}\gets \mathcal{E}_{\mathcal{M}} \cup \{(\nu_i,\nu_{i+1})\}$
            \label{kpiece:line:update tree}
        \State $(E,I)\gets\text{UpdateInteriorExteriorCells}()$ \label{kpiece:line:update cells}
        \If{solution found}
            \State \Return
            trajectory $\vec{x}^{\star}: [0, \horizon(\term_j(\bar{\taupar}))] \rightarrow \mathbb{X}_{\mathrm{free}}$
            \label{kpiece:line:return trajectory}
        \EndIf
    \EndIf
\EndFor
\State \Return \textbf{failure}
\end{algorithmic}
\end{algorithm}

\textbf{Termination}: A solution is found once there is a motion $\tilde{\nu}$ whose trajectory $\tilde{\vec{x}}: [\tlower,\tupper] \rightarrow \mathbb{X}$ extends to the maximum horizon time $\horizon(\term_j(\bar{\taupar}))$. By construction, there exists then a sequence of $n_{m}\geq 1$ motion pairs in $\mathcal{E}_{\mathcal{M}}$ such that
$$
(\nu_0,\nu_1),\;(\nu_1,\nu_2), \ldots, (\nu_{n_{m}-1},\nu_{n_m})
$$
with $\nu_{n_m} = \tilde{\nu}$, and $\nu_i=\bigl(p_i,\tlower_i,\tupper_i,\config_i,\kappa_i\bigr),\; \forall i= 1,\ldots,n_m$. A satisfying trajectory $\vec{x}^{\star} : [0, \horizon(\term_j(\bar{\taupar}))]\rightarrow \mathbb{X}_{\mathrm{free}}$ for $\term_j(\bar{\taupar})$ is found by the concatenation of trajectories
\begin{equation}
   \vec{x}^{\star}(t)= \begin{cases}
   \vec{x}_{i}(t), &\forall t\in [\tlower_i, \tlower_{i+1}], \; \forall i = 0, \ldots n_{m-1} \\
   \vec{x}_{n_{m}}(t), &\forall t\in [\tlower_{n_m}, \horizon(\term_j)].
\end{cases}
\end{equation}
By the enforcement of the constraint \eqref{eq:motion expansion} each motion $\nu$ contains trajectories that are collision-free (live in $\mathbb{X}_{\mathrm{free}}$) and satisfy the time-varying constraint $\mathcal{B}^{\land}_j(t)$ such that
\begin{equation}
\label{eq:kpiece-solution-feasibility}
    \vec{y}(\config^{\star}(t), \dot{\config}^{\star}(t))
    \in
    \mathcal{B}^{\land}_j(t),
    \qquad
    \forall t\in[0,\horizon(\term_j(\bar{\taupar}))],
\end{equation}
and thus $\config^{\star}(t)$  satisfies $\term_j(\bar{\taupar})$ by the result of Prop. \ref{prop:tvb}. In turn, this implies the disjunctive form $\psi_{\DNF}(\bar{\taupar})$ is satisfied. Since $\psi_{\DNF}(\bar{\taupar})$ soundly represents the original task $\phi$ as per \eqref{prop:dnf-conversion}, we have that also $\phi$ is satisfied, as desired. As shown in Fig. \ref{fig:parallel-stl-kpiece}, if planning for a given $\bar{\taupar}$ is not successful, we sample a new parameter $\bar{\taupar}$ and repeat the process. Adopting our DNF representation, we can use up to the available number of processors to implement Alg. \ref{alg:stl-kpiece} in parallel.

%% file: sections/simulation.tex
\input{sections/example}
\input{sections/benchmarks}

%% file: sections/example.tex
We apply our planner to three typical nonlinear systems under a complex spatio-temporal specification: a drone, a differential-drive robot, and a 7-dof robotic arm. We implemented Alg. \ref{alg:stl-kpiece} in C++17 and compiled the code with GCC 11.4 with the -O2 optimization flag, using Eigen 3.4 and OpenMP for parallelization. All experiments were run on an Ubuntu 22.04 machine with 12 Intel Core i7-1265U (12 threads at 4.8 GHz) and 32 GB of RAM. Every plan reported here is verified against the original formula by the Real-Time Analog Monitoring Tool (RTAMT) \cite{nivckovic2020rtamt}. Table~\ref{tab:planner-results} reports the mean $\pm$ sample standard deviation over 50 seeds, with 3 parallel planner attempts on 3 cores. Planning time includes the DNF transformation, pruning, every time-varying set synthesis, and every planner attempt, failed and parallel ones included. Then, for comparison with other methods in the literature, we apply our planner to the set of problems introduced in \cite{kurtz2022mixed} using double-integrator dynamics.

\begin{figure*}[t]
    \centering

    \begin{minipage}[t]{0.32\textwidth}
        \centering
        \subfloat{
            \includegraphics[width=\linewidth]{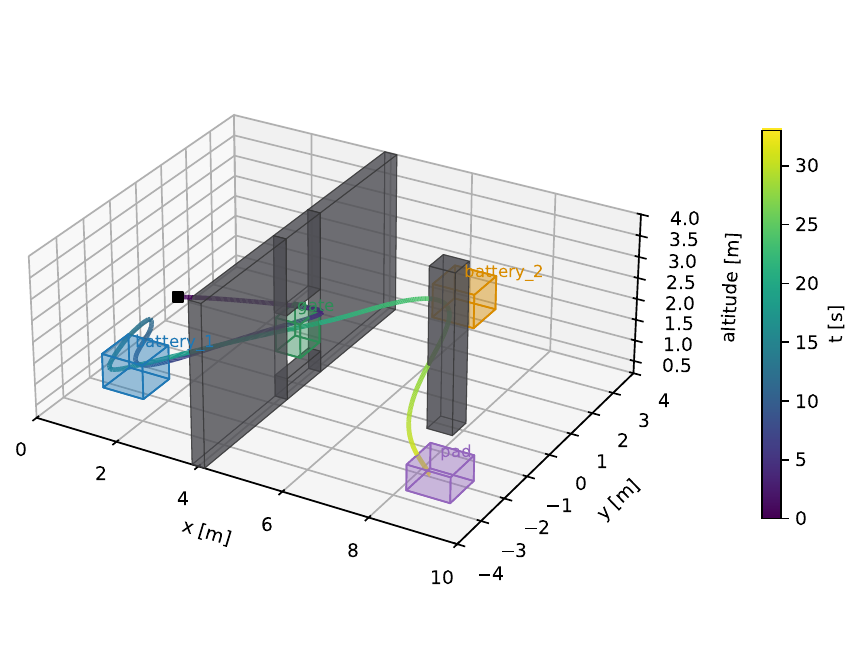}
            \label{fig:drone}
        }
    \end{minipage}
    \hfill
    \begin{minipage}[t]{0.32\textwidth}
        \centering
        \subfloat{
            \includegraphics[width=\linewidth]{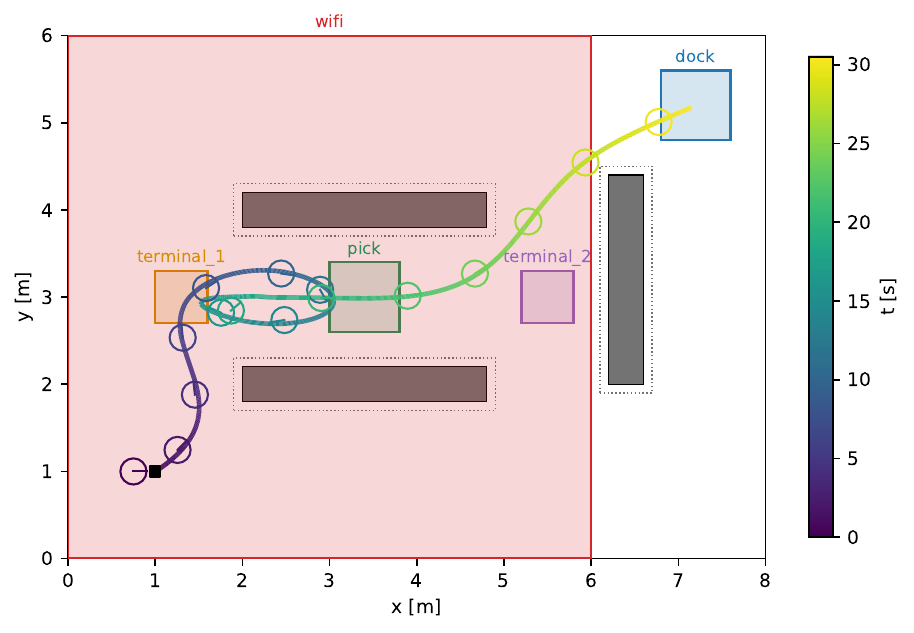}
            \label{fig:diff_drive}
        }
    \end{minipage}
    \hfill
    \begin{minipage}[t]{0.32\textwidth}
        \centering
        \subfloat{
            \includegraphics[width=\linewidth]{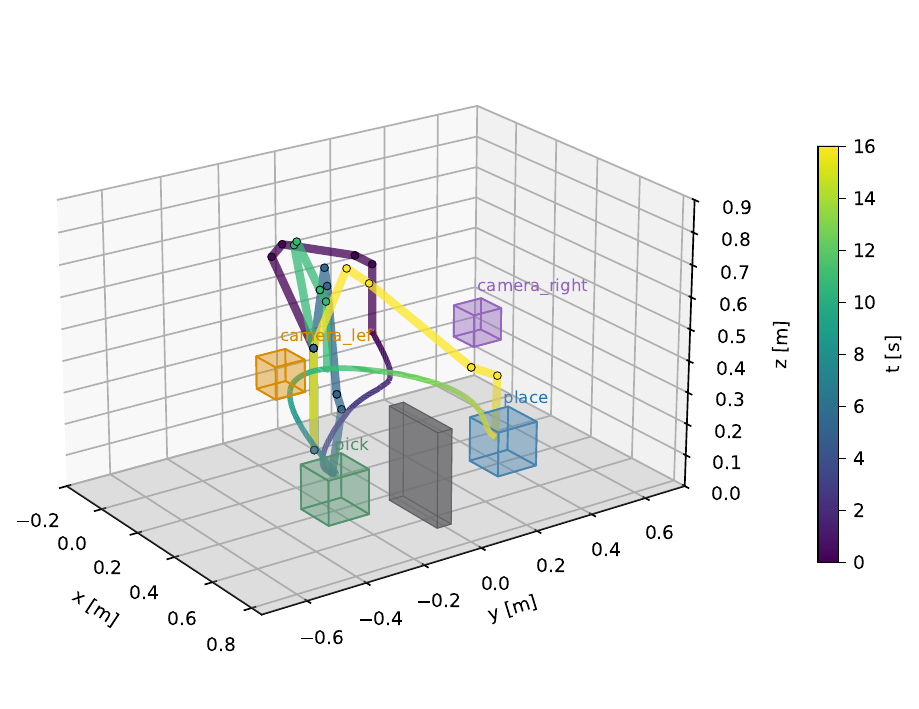}
            \label{fig:arm}
        }
    \end{minipage}

    \caption{(a) Quadrotor: the black square marks the initial
    position. (b) Differential-drive: the line denotes the output
    point 25\,cm ahead of the axle and the circles show the robot footprint
    and heading every 2\,s; the large region denotes Wi-Fi coverage.
    (c) Franka Panda: the thin line denotes the end-effector trajectory and
    the kinematic chain is shown at four instants. Task regions are shown
    together with obstacles in grey. Video: 
    \versionswitch
  {(videos attached)}
  {\url{https://youtu.be/cV4_9xQlh00}}.}
    \label{fig:plans}
\end{figure*}

\begin{table}[t]
\centering
\scriptsize
\caption{50 seeds statistics reported as mean
$\pm$ sample standard deviation.}
\label{tab:planner-results}

\begin{minipage}{\columnwidth}
\centering
\setlength{\tabcolsep}{2.2pt}
\renewcommand{\arraystretch}{1.05}

\begin{tabularx}{\columnwidth}{
    @{}
    >{\raggedright\arraybackslash}X
    ccc
    @{}
}
\toprule
& \textbf{Drone}
& \textbf{Drive}
& \textbf{Arm} \\
\midrule

\multicolumn{4}{@{}l}{\textbf{Planner settings}}\\

Integration step [s]
& 0.04
& 0.05
& 0.02 \\

$\delta_{\text{max}}$ [s]
& 1
& 2
& 0.8 \\

$p_{\text{bias}}$ / $p_{\text{ext}}$
& 0.5 / 0.75
& 0.5 / 0.75
& 0.5 / 0.75 \\

Cell (pos) $d_x,d_y,d_z$[m]
& 0.5, 0.5, 0.5
& 0.25, 0.25, --
& 0.08, 0.08, 0.08 \\

Cell (vel) $d_{vx}, d_{vy}, d_{vz}$ [m/s]
& 2, 2, 2
& -
& - \\

Cell (time) $d_t$ [s]
& 1 & 1 & 1 \\

Parallel Planners
& 3 & 3 & 3 \\

\midrule
\multicolumn{4}{@{}l}{\textbf{Search statistics (50 seeds)}}\\

Solved
& 50/50
& 50/50
& 50/50 \\

Workspace cells
& 84{,}480
& 47{,}616
& 53{,}760 \\

Explored cells
& $869\pm465$
& $489\pm153$
& $238\pm76$ \\

KPIECE iterations
& $1{,}303\pm1{,}004$
& $12{,}678\pm8{,}051$
& $11{,}051\pm9{,}310$ \\

DNF Branches (total/pruned)
&8 /0 	&4 / 2	&12 / 6\\

Planning time [s]
& $0.40\pm0.06$
& $0.35\pm0.07$
& $3.58\pm1.28$ \\

RTAMT pass?
& 50/50
& 50/50
& 50/50 \\

\bottomrule
\end{tabularx}
\end{minipage}
\end{table}

\textbf{Drone}:
In this example, we consider the full quadrotor nonlinear dynamics as per \cite[Eq. 2-5]{geometric_control}. The state is defined by $\vec{x} = [p_x,p_y,p_z,v_x,v_y,v_z,\psi,\theta,r , \omega_x,\omega_y,\omega_z ]$ where $p_x,p_y,p_z \in \mathbb{R}$ and $v_x,v_y,v_z \in \mathbb{R}$ represent the position and velocity, respectively, of the drone. The angles $\psi$, $\theta$ and $r$ represent yaw, pitch and roll. Finally, $\omega_x,\omega_y,\omega_z \in \mathbb{R}$ represent the angular velocity. The output for the drone is given by position and velocity $\vec{y} = [p_x,p_y,p_z,v_x,v_y,v_z]$. We assign the drone the task
$$
\phi = F_{[3,9]} \mathit{gate} \land G_{[0,24]}F_{[0,9]}(\mathit{b\_1}\lor\mathit{b\_2}) \\
    \land F_{[24,32]} G_{[0,1]} \mathit{pad}.
$$
With reference to Fig.~\ref{fig:plans}-(a), the task requires flying through the window between 3 and 9\,s; for 24\,s, recharge at either battery station at least
every 9\,s (the stations may alternate); then hover 1\,s over the landing pad between 24 and 33\,s.
The nested $GF$ resolves in 8 possible combinations of battery recharging sequences in our case such that the final DNF has 8 branches over 5 timing parameters (3 from the $GF$ operator conversion and 2 from the other two $FG$ and $F$ operators). As the controller, we use the geometric control of \cite{geometric_control} (omitted due to space limitations), with each motor thrust saturated at 3\,N for a 0.503\,kg vehicle with pitch and roll limited to 1\,rad.

\textbf{Differential:} We consider a differential drive robot
$$
\begin{gathered}
\dot{p}_x = v \cos(\theta), \; \dot{p}_y = v \sin(\theta), \; \dot{\theta} = \omega,\; \dot{v} = a,\; \dot{\omega} = \alpha
\end{gathered}
$$
where $p_x$ and $p_y$ denote the position coordinates of the robot. $\theta$ and $\omega$ are orientation and angular velocity. $v$ is the velocity, while $a$ and $\alpha$ are the longitudinal and angular acceleration, respectively. We set the input saturation at $|a|\le 0.8$\,m/s$^2$, $|\alpha|\le 2.5$\,rad/s$^2$,
and state constraint $|v|\le 0.8$\,m/s and $|\omega|\le 1.5$\,rad/s. The output is the point
$\vec{y}=(p_x,p_y)+d(\cos\theta,\sin\theta)$ at $d=0.25$\,m ahead of the axle. For a given target output $\hat{\vec{y}}$, we steer the system using the feedback controller
$$
  \vec{u} = [a, \alpha]^\top
    = M(\theta)^{-1}(k_p(\hat{\vec{y}}-\vec{y})
       -k_v\dot{\vec{y}} -\vec{b}),
$$
with
$
  M(\theta)
    =
    \begin{bmatrix}
      \cos\theta & -d\sin\theta\\
      \sin\theta &  d\cos\theta
    \end{bmatrix}
$, $\vec{b} = v\omega[-\sin\theta,\cos\theta]^\top - d\omega^2[\cos\theta,\sin\theta]^\top$, and $k_p=4$, $k_v=2.8$. With reference to Fig.~\ref{fig:plans}-(b), the task we consider is
$$
\begin{aligned}
\phi =
      G_{[0,15]}
      \big(
      \mathit{wifi}\,
      U_{[0,8]}
      (\mathit{t\_1}\lor\mathit{t\_2})
      \big) \land F_{[4,14]}
      G_{[0,1]} \mathit{pick} \land \\
      F_{[20,30]} G_{[0,1]} \mathit{dock}.
\end{aligned}
$$
The task requires, for 15\,s, to stay inside Wi-Fi coverage until an upload terminal (either one of $t\_1$ or $t\_2$) is reached within
8\,s, i.e.\ upload at least every 8\,s without losing the link; dwell 1\,s at the pick station in
the aisle between 4 and 15\,s; then leave coverage and dwell 1\,s at the dock between 20 and 31\,s. The parametric DNF
has 4 branches over 4 timing parameters, with 2 branches pruned before planning.

\textbf{7-dof arm}:  We consider a 7-dof Franka Panda manipulator, where 
$\vec{x} \in \mathbb{R}^{7}$ represents the 7 joint angles, while the input $\vec{u}\in\mathbb{R}^7$ is the vector of joint torques, clipped at
the effort limits $\vec{\tau}_{\max} = (87, 87, 87, 87, 12, 12, 12)$\,N\,m, with joint rate limits of $2.175$\,rad/s for the first four joints and $2.61$\,rad/s for the last three.
The output is the end-effector position $\vec{y}=g(\vec{x})\in\mathbb{R}^3$,
where $g:\mathbb{R}^7\to\mathbb{R}^3$ is the forward kinematics of the manipulator. With
$J(\vec{x})=\partial f/\partial\vec{x}\in\mathbb{R}^{3\times 7}$ we have
$\dot{\vec{y}}=J(\vec{x})\dot{\vec{x}}$ and $\ddot{\vec{y}}=J(\vec{x})\ddot{\vec{x}}+\dot J(\vec{x})\dot{\vec{x}}$.
Given a constant reference position $\hat{\vec{y}}\in\mathbb{R}^3$ we track it using the feedback controller \cite{siciliano2008springer}
\begin{align*}
  \vec{a}_d
    &= \big(k_p(\hat{\vec{y}}-\vec{y})-k_v\dot{\vec{y}}\big), \bar{\vec{a}}_{d} = \vec{a}_d \,\min\!\Big\{1,\tfrac{a_{\max}}{\|\vec{a}_d\|}\Big\},\\
  \ddot{\vec{x}}^\star
    &= J_\lambda^{\dagger}(\vec{x})\big(\bar{\vec{a}}_{d}-\dot J\dot{\vec{x}}\big)
       + N_\lambda\big(k_n(\vec{x}_{\mathrm{home}}-\vec{x})-d_n\dot{\vec{x}}\big),\\
  J_\lambda^{\dagger}(\vec{x})
    &= J(\vec{x})^\top\big(J(\vec{x})J(\vec{x})^\top +\lambda^2 I_3\big)^{-1},
  \\
  N_\lambda &= I_7-J_\lambda^{\dagger}(\vec{x})J(\vec{x}),\\
  \vec{u}
    &= \mathrm{clip}_{[-\vec{\tau}_{\max},\,\vec{\tau}_{\max}]}\Big(M(\vec{x})\,\ddot{\vec{x}}^\star+C(\vec{x},\dot{\vec{x}})\dot{\vec{x}}+\vec{g}(\vec{x})\Big),
\end{align*}
where $M(\vec{x})$ is the joint-space inertia matrix, $C(\vec{x},\dot{\vec{x}})\dot{\vec{x}}$
the Coriolis and centrifugal torques and $\vec{g}(\vec{x})$ the gravity torques. The matrix $J_\lambda^{\dagger}(\vec{x})$ is a damped pseudo-inverse, while the term $N_\lambda = I_7-J_\lambda^{\dagger}(\vec{x})J(\vec{x})$ is a null-space projection term that pushes the redundant manipulator joints toward the rest configuration $\vec{x}_{\text{home}} \in \mathbb{R}^7$. The gains are $k_p=9$, $k_v=6$, $a_{\max}=3\,\mathrm{m/s^2}$, $\lambda=0.05\,\mathrm{m}$,
$k_n=d_n=4$, and $\vec{x}_{\mathrm{home}}$ is chosen as the initial configuration. With reference to Fig.~\ref{fig:plans}-(c), the manipulator is assigned the task
$$
  \begin{aligned}
    \phi =
      F_{[1,6]}
      G_{[0,1]} \mathit{pick}
    \land
      (\lnot\mathit{place}\,
      U_{[0,7]}
      \mathit{pick})\\
    \land
      F_{[7,15]}
      G_{[0,1]} \mathit{place} \land
      \big(
      F_{[2,15]}\mathit{c\_left}
      \lor
      F_{[2,15]}\mathit{c\_right}
      \big).
  \end{aligned}
$$
which declares: dwell 1\,s at the pick pose between 1 and 7\,s, staying out of the place zone until picked;
dwell 1\,s at the place pose beyond the wall between 7 and 16\,s; and show the part to either camera ($c\_left$ or $c\_right$). Every link must clear the wall and the table. The parametric DNF has 12 branches over 5 timing
parameters; 6 branches are pruned before planning.

%% file: sections/benchmarks.tex
\textbf{Comparative experiments:} We compare our planner against \texttt{stlpy} \cite{kurtz2022mixed}, STLCCP\footnote{For this comparison, we modified the current release of STLCCP by \cite{takayama2025stlccp}, which is  available at \versionswitch
  {(code will be made available upon acceptance)}
  {\url{https://github.com/gregoriomarchesini/STLCCP}} . This version is four to six times faster on our tests with identical robustness. All STLCCP results use this version.}\cite{takayama2025stlccp}, STLPlanning \cite{sun2022multi}, and TrajOpt \cite{uzun2026successive} on the double-integrator problem set of \cite{kurtz2022mixed}.
This is a set of planar motion-planning problems for a double integrator $\ddot{\vec{p}} = \vec{u}$, $\vec{p} \in \mathbb{R}^2$, with per-axis bounds $|\vec{u}_i| \le 0.5\,$m/s$^2$ and $|\dot{\vec{p}}_i| \le 1\,$m/s. The workspace is a rectangle of $10 \times 10\,$m, and all targets, obstacles, and predicates form axis-aligned boxes. Each scenario considers a different STL formula, which we graphically show in the following video\footnote{\versionswitch
  {(video attached)}
  {video available at \url{https://youtu.be/2ps9_cdbVr0}.}}. Namely, \emph{Reach--avoid} asks the robot to reach a goal
box while avoiding one obstacle. \emph{Narrow Passage} asks it to reach one of two goals through a narrow corridor between four obstacles. \emph{Either--or}
asks it to stay for 5\,s in one of two target regions and then reach a goal. \emph{Multitarget} draws five groups of two random targets and one random obstacle, and asks the robot to visit at least one target of every group. This is a conjunction of disjunctions with $2^5 = 32$ DNF branches. \emph{Door puzzle} uses until formulas $\neg\mathit{door}_i\, U_{[0,T]}\, \mathit{key}_i$, to ask the robot to collect two keys in the corners of a walled room before it may cross the matching doors in the corridor to the goal. Finally, \emph{STLCG1} requires the system to hold at each of two regions for 5\,s within the first 10\,s and then reach a goal in $[10, 15]\,$s. Each problem is evaluated on different horizons  $T\in \{10,15,20, 25,50,100\}$, where a longer horizon means more decision variables for the discrete-time solvers using MILP encodings. 

We highlight that all but our solver can not handle the nonlinear dynamics of the previous examples. Moreover, STLPlanning considers only single-integrator models. All planners solve identical problems. To have a fair comparison, we run every planner on a single core of an Intel i7-1265U without exploiting parallelism. Since our planner returns the first plan it finds, we likewise stop every other solver at its first feasible solution (instead of solving to optimality). Each planner runs 30 seeds per scenario. We report wall time until the planner returns, including model construction and solution search, with a 50\,s budget. In all tests, our planner uses a single set of parameters, with no
per-scenario tuning. The dynamics are integrated with a step of
$0.04$\,s, and every
expansion lasts $\delta_{\max} = 1$\,s. The goal bias is $p_{\text{bias}} = 0.3$ and the probability of expanding a frontier cell is $p_{\text{ext}} = 0.75$. The KPIECE
grid projects onto position, time, and velocity, with cells of size
$d_x = d_y = 0.5$\,m, $d_t = 1$\,s and
$d_{v_x} = d_{v_y} = 0.5$ \,m/s. Our planner solves all 300 runs and passes every check exactly, with mean times between 0.05\,s and 0.71\,s (Table~\ref{tab:deterministic-phases}). On average, it is the fastest planner on 6 of the 10 scenarios. STLPlanning is faster only on the four reach-avoid and passage scenarios. However, we highlight that STLPlanning only considers single-integrator dynamics, which is a considerable advantage compared to the other solvers.

\begin{table}[t]
\centering
\caption{Average phase times of STL-KPIECE over 30 seeds. $N_D$: terms of the parametric DNF. DNF: transformation to parametric DNF (Alg. \ref{alg:dnf-conversion}); pruning: logical and dynamic pruning (Sec. \ref{sec:formula-pruning}); plan: funnel synthesis + every planner attempt (Alg. \ref{alg:stl-kpiece}); total: end-to-end wall time.}
\label{tab:deterministic-phases}
\footnotesize
\setlength{\tabcolsep}{4pt}
\begin{tabular}{@{}l r r r r r r@{}}
\toprule
& & & \multicolumn{4}{c@{}}{[ms]} \\
\cmidrule(l){4-7}
Scenario & $T$ & $N_D$ & DNF & pruning & plan & total \\
\midrule
Reach--avoid & 10 & 1 & 0.8 & 19.3 & 31.9 & 52.6 \\
Reach--avoid & 50 & 1 & 0.8 & 19.7 & 43.5 & 64.3 \\
Passage & 25 & 2 & 1.0 & 23.7 & 39.0 & 64.2 \\
Passage & 50 & 2 & 1.0 & 23.4 & 46.7 & 71.6 \\
Either--or & 20 & 2 & 1.2 & 32.4 & 54.4 & 88.5 \\
Either--or & 50 & 2 & 1.2 & 33.6 & 65.5 & 100.8 \\
Multitarget & 25 & 32 & 1.9 & 167.5 & 539.4 & 714.2 \\
Multitarget & 100 & 32 & 1.8 & 147.3 & 152.6 & 302.6 \\
Door puzzle & 25 & 16 & 1.6 & 70.4 & 651.0 & 729.0 \\
STLCG1 & 15 & 1 & 1.2 & 33.9 & 55.3 & 90.8 \\
\bottomrule
\end{tabular}
\end{table}

\begin{figure}[t]
    \centering
    \includegraphics[width=0.8\linewidth]
        {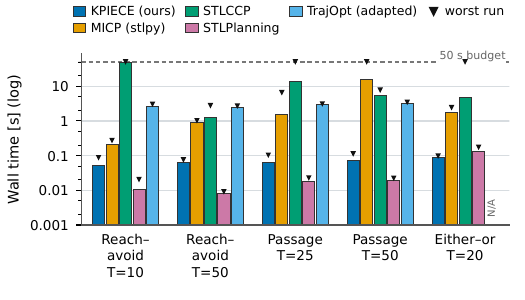}

    \includegraphics[width=0.8\linewidth]
        {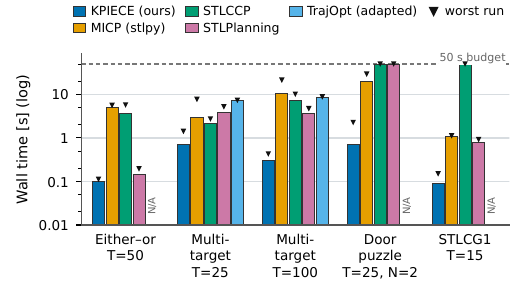}

    \caption{Wall-time comparisons for the different solvers over the problem set proposed in \cite{kurtz2022mixed}. The plot shows the mean wall time until the planner returns (bars) and the worst run (triangle).}
    \label{fig:wall_time_comparison}
\end{figure}

%% file: sections/conclusion.tex
In this work, we proposed a sampling-based planner to synthesize trajectories respecting complex spatio-temporal specifications under nonlinear second-order dynamics. Our planner exploits a disjunctive normal form to realize one of the possible plans that achieve satisfaction of the given specifications. 

As of now, we have not provided any completeness or asymptotic optimality properties of the planner, which remain open research questions for future work. Nonetheless, we demonstrated the potential application of this planning framework to several challenging problems involving high-dimensional nonlinear systems, which is the main use case for our planner. Moreover, we achieve comparable performance (in terms of mean planning time) to other solvers in the literature over complex STL specifications. 

\section{Acknowledgments}
The authors used Claude (Anthropic) and ChatGPT (OpenAI) to develop the code proposed in the numerical experiments in Section \ref{sec:numerical experiments} and improve the language and readability of the manuscript. All technical content,
results, and conclusions are the authors' own. The authors reviewed and edited all suggested text and take full responsibility for the content of the article.

%% file: biblio.bib
@book{siciliano2008springer,
  editor       = {Siciliano, Bruno and Khatib, Oussama},
  title        = {Springer Handbook of Robotics},
  publisher    = {Springer},
  address      = {Berlin, Germany},
  year         = {2008},
  doi          = {10.1007/978-3-540-30301-5},
}

@inproceedings{linard2023real,
  author       = {Linard, Alexis and Torre, Ilaria and Bartoli, Ermanno and Sleat, Alex and Leite, Iolanda and Tumova, Jana},
  title        = {Real-time {RRT*} with signal temporal logic preferences},
  booktitle    = {Proceedings of the IEEE/RSJ International Conference on Intelligent Robots and Systems (IROS)},
  pages        = {8621--8627},
  year         = {2023},
}

@inproceedings{geometric_control,
  author       = {Lee, Taeyoung and Leok, Melvin and McClamroch, N. Harris},
  title        = {Geometric tracking control of a quadrotor {UAV} on {SE(3)}},
  booktitle    = {Proceedings of the IEEE Conference on Decision and Control (CDC)},
  pages        = {5420--5425},
  year         = {2010},
  doi          = {10.1109/CDC.2010.5717652},
}

@inproceedings{nivckovic2020rtamt,
  author       = {Ni{\v{c}}kovi{\'c}, Dejan and Yamaguchi, Tomoya},
  title        = {{RTAMT}: Online robustness monitors from {STL}},
  booktitle    = {Proceedings of the International Symposium on Automated Technology for Verification and Analysis (ATVA)},
  pages        = {564--571},
  year         = {2020},
}

@book{biere2009handbook,
  editor       = {Biere, Armin and Heule, Marijn and van Maaren, Hans and Walsh, Toby},
  title        = {Handbook of Satisfiability},
  series       = {Frontiers in Artificial Intelligence and Applications},
  volume       = {185},
  publisher    = {IOS Press},
  address      = {Amsterdam, The Netherlands},
  year         = {2009},
}

@misc{tumova2026temporal,
  author       = {Tumova, Jana and Verhagen, Joris and Vahs, Matti},
  title        = {Temporal logics and formal synthesis for robot planning and control},
  year         = {2026},
  howpublished = {arXiv:2606.21438},
  url          = {https://arxiv.org/abs/2606.21438},
}

@inproceedings{first_mpc_stl,
  author       = {Raman, Vasumathi and Donz{\'e}, Alexandre and Maasoumy, Mehdi and Murray, Richard M. and Sangiovanni-Vincentelli, Alberto and Seshia, Sanjit A.},
  title        = {Model predictive control with signal temporal logic specifications},
  booktitle    = {Proceedings of the IEEE Conference on Decision and Control (CDC)},
  pages        = {81--87},
  year         = {2014},
  doi          = {10.1109/CDC.2014.7039363},
}

@inproceedings{maler2004monitoring,
  author       = {Maler, Oded and Nickovic, Dejan},
  title        = {Monitoring temporal properties of continuous signals},
  booktitle    = {Proceedings of the International Symposium on Formal Techniques in Real-Time and Fault-Tolerant Systems (FTRTFT)},
  pages        = {152--166},
  year         = {2004},
}

@article{fainekos2009robustness,
  author       = {Fainekos, Georgios E. and Pappas, George J.},
  title        = {Robustness of temporal logic specifications for continuous-time signals},
  journal      = {Theoretical Computer Science},
  volume       = {410},
  number       = {42},
  pages        = {4262--4291},
  year         = {2009},
}

@article{kpiece,
  author       = {Sucan, Ioan A. and Kavraki, Lydia E.},
  title        = {A sampling-based tree planner for systems with complex dynamics},
  journal      = {IEEE Transactions on Robotics},
  volume       = {28},
  number       = {1},
  pages        = {116--131},
  year         = {2012},
  doi          = {10.1109/TRO.2011.2160466},
}

@inproceedings{thomason2024motions,
  author       = {Thomason, Wil and Kingston, Zachary and Kavraki, Lydia E.},
  title        = {Motions in microseconds via vectorized sampling-based planning},
  booktitle    = {Proceedings of the IEEE International Conference on Robotics and Automation (ICRA)},
  pages        = {8749--8756},
  year         = {2024},
}

@inproceedings{sadraddini,
  author       = {Sadraddini, Sadra and Belta, Calin},
  title        = {Robust temporal logic model predictive control},
  booktitle    = {Proceedings of the Annual Allerton Conference on Communication, Control, and Computing (Allerton)},
  pages        = {772--779},
  year         = {2015},
  doi          = {10.1109/ALLERTON.2015.7447084},
}

@inproceedings{li2023learning,
  author       = {Li, Danyang and Cai, Mingyu and Vasile, Cristian-Ioan and Tron, Roberto},
  title        = {Learning signal temporal logic through neural network for interpretable classification},
  booktitle    = {Proceedings of the American Control Conference (ACC)},
  pages        = {1907--1914},
  year         = {2023},
}

@inproceedings{ma2020stlnet,
  author       = {Ma, Meiyi and Gao, Ji and Feng, Lu and Stankovic, John},
  title        = {{STLnet}: Signal temporal logic enforced multivariate recurrent neural networks},
  booktitle    = {Advances in Neural Information Processing Systems},
  volume       = {33},
  pages        = {14604--14614},
  year         = {2020},
}

@inproceedings{joris_temporally_robust,
  author       = {Verhagen, Joris and Lindemann, Lars and Tumova, Jana},
  title        = {Temporally robust multi-agent {STL} motion planning in continuous time},
  booktitle    = {Proceedings of the American Control Conference (ACC)},
  pages        = {251--258},
  year         = {2024},
  doi          = {10.23919/ACC60939.2024.10644216},
}

@article{marcucci2023motion,
  author       = {Marcucci, Tobia and Petersen, Mark and Von Wrangel, David and Tedrake, Russ},
  title        = {Motion planning around obstacles with convex optimization},
  journal      = {Science Robotics},
  volume       = {8},
  number       = {84},
  note         = {Art. no. eadf7843},
  year         = {2023},
}

@inproceedings{valise_sampling,
  author       = {Vasile, Cristian-Ioan and Raman, Vasumathi and Karaman, Sertac},
  title        = {Sampling-based synthesis of maximally-satisfying controllers for temporal logic specifications},
  booktitle    = {Proceedings of the IEEE/RSJ International Conference on Intelligent Robots and Systems (IROS)},
  pages        = {3840--3847},
  year         = {2017},
  doi          = {10.1109/IROS.2017.8206235},
}

@article{vasile2020reactive,
  author       = {Vasile, Cristian Ioan and Li, Xiao and Belta, Calin},
  title        = {Reactive sampling-based path planning with temporal logic specifications},
  journal      = {The International Journal of Robotics Research},
  volume       = {39},
  number       = {8},
  pages        = {1002--1028},
  year         = {2020},
}

@article{karlsson2020sampling,
  author       = {Karlsson, Jesper and Barbosa, Fernando S. and Tumova, Jana},
  title        = {Sampling-based motion planning with temporal logic missions and spatial preferences},
  journal      = {IFAC-PapersOnLine},
  volume       = {53},
  number       = {2},
  pages        = {15537--15543},
  year         = {2020},
}

@article{sun2022multi,
  author       = {Sun, Dawei and Chen, Jingkai and Mitra, Sayan and Fan, Chuchu},
  title        = {Multi-agent motion planning from signal temporal logic specifications},
  journal      = {IEEE Robotics and Automation Letters},
  volume       = {7},
  number       = {2},
  pages        = {3451--3458},
  year         = {2022},
}

@inproceedings{ilyes2023stochastic,
  author       = {Ilyes, Roland B. and Ho, Qi Heng and Lahijanian, Morteza},
  title        = {Stochastic robustness interval for motion planning with signal temporal logic},
  booktitle    = {Proceedings of the IEEE International Conference on Robotics and Automation (ICRA)},
  pages        = {5716--5722},
  year         = {2023},
}

@inproceedings{sewlia2023cooperative,
  author       = {Sewlia, Mayank and Verginis, Christos K. and Dimarogonas, Dimos V.},
  title        = {Cooperative sampling-based motion planning under signal temporal logic specifications},
  booktitle    = {Proceedings of the American Control Conference (ACC)},
  pages        = {2697--2702},
  year         = {2023},
}

@misc{ahmad2026rrt,
  author       = {Ahmad, Ahmad and Liu, Shuo and Tron, Roberto and Belta, Calin},
  title        = {{$RRT^{\eta}$}: Sampling-based motion planning and control from {STL} specifications using arithmetic-geometric mean robustness},
  year         = {2026},
  howpublished = {arXiv:2602.16825},
  url          = {https://arxiv.org/abs/2602.16825},
}

@article{myrrt,
  author       = {Marchesini, Gregorio and Liu, Siyuan and Lindemann, Lars and Dimarogonas, Dimos V.},
  title        = {Sampling-based planning under {STL} specifications: A forward invariance approach},
  journal      = {IEEE Transactions on Automatic Control},
  pages        = {1--16},
  year         = {2026},
  doi          = {10.1109/TAC.2026.3690342},
}

@inproceedings{chatrola2025multi,
  author       = {Chatrola, Jeel and Ajith, Abhiroop and Leahy, Kevin and Chamzas, Constantinos},
  title        = {Multi-layer motion planning with kinodynamic and spatio-temporal constraints},
  booktitle    = {Proceedings of the ACM International Conference on Hybrid Systems: Computation and Control (HSCC)},
  pages        = {1--7},
  year         = {2025},
}

@article{kurtz2022mixed,
  author       = {Kurtz, Vincent and Lin, Hai},
  title        = {Mixed-integer programming for signal temporal logic with fewer binary variables},
  journal      = {IEEE Control Systems Letters},
  volume       = {6},
  pages        = {2635--2640},
  year         = {2022},
}

@misc{you2026motion,
  author       = {You, Shilin and Lindemann, Lars and Summers, Tyler H.},
  title        = {Motion planning with temporal logic precedence specifications in dynamic environments via spacetime augmented graphs of convex sets},
  year         = {2026},
  howpublished = {arXiv:2610.26712},
  url          = {https://arxiv.org/abs/2610.26712},
}

@misc{de2026stl,
  author       = {De Carli, Nicola and Marchesini, Gregorio and Dimarogonas, Dimos V.},
  title        = {{STL-GCS}: A planner-controller framework for signal temporal logic via graphs of time-varying convex sets},
  year         = {2026},
  howpublished = {arXiv:2607.19196},
  url          = {https://arxiv.org/abs/2607.19196},
}

@misc{chen2026signal,
  author       = {Chen, Yu and Hou, Ancheng and Feng, Mingyang and Yu, Xiao and Yin, Xiang},
  title        = {Signal temporal logic motion planning via graphs of convex sets},
  year         = {2026},
  howpublished = {arXiv:2605.23240},
  url          = {https://arxiv.org/abs/2605.23240},
}

@inproceedings{planningcbf_milp,
  author       = {Yang, Guang and Belta, Calin and Tron, Roberto},
  title        = {Continuous-time signal temporal logic planning with control barrier functions},
  booktitle    = {Proceedings of the American Control Conference (ACC)},
  pages        = {4612--4618},
  year         = {2020},
  doi          = {10.23919/ACC45564.2020.9147387},
}

@ARTICLE{takayama2025stlccp,
  author={Takayama, Yoshinari and Hashimoto, Kazumune and Ohtsuka, Toshiyuki},
  journal={IEEE Transactions on Automatic Control}, 
  title={STLCCP: Efficient Convex Optimization-Based Framework for Signal Temporal Logic Specifications}, 
  year={2025},
  volume={70},
  number={9},
  pages={6064-6079},
  doi={10.1109/TAC.2025.3555949}}

@inproceedings{exact_smooth_reformulation_stl,
  author       = {Han, Shaohang and Verhagen, Joris and Tumova, Jana},
  title        = {Exact smooth reformulations for trajectory optimization under signal temporal logic specifications},
  booktitle    = {Proceedings of the European Control Conference (ECC)},
  pages        = {3561--3566},
  year         = {2026},
}

@misc{uzun2026successive,
  author       = {Uzun, Samet and A{\c{c}}{\i}kme{\c{s}}e, Beh{\c{c}}et},
  title        = {Successive convexification for trajectory optimization with continuous-time satisfaction of signal temporal logic specifications},
  year         = {2026},
  howpublished = {arXiv:2606.06896},
  url          = {https://arxiv.org/abs/2606.06896},
}

@article{gilpin2020smooth,
  author       = {Gilpin, Yann and Kurtz, Vince and Lin, Hai},
  title        = {A smooth robustness measure of signal temporal logic for symbolic control},
  journal      = {IEEE Control Systems Letters},
  volume       = {5},
  number       = {1},
  pages        = {241--246},
  year         = {2021},
}

@article{kurtz2020trajectory,
  author       = {Kurtz, Vince and Lin, Hai},
  title        = {Trajectory optimization for high-dimensional nonlinear systems under {STL} specifications},
  journal      = {IEEE Control Systems Letters},
  volume       = {5},
  number       = {4},
  pages        = {1429--1434},
  year         = {2021},
}

@article{yuan2024signal,
  author       = {Yuan, Yating and Quartz, Thanin and Liu, Jun},
  title        = {Signal temporal logic planning with time-varying robustness},
  journal      = {IEEE Control Systems Letters},
  volume       = {8},
  pages        = {3015--3020},
  year         = {2024},
}

@ARTICLE{vlahakis2026multi,
  author={Vlahakis, Eleftherios E. and Bahari Kordabad, Arash and Lindemann, Lars and Sopasakis, Pantelis and Soudjani, Sadegh and Dimarogonas, Dimos V.},
  journal={IEEE Control Systems Letters}, 
  title={Multi-Agent Temporal Logic Planning via Penalty Functions and Block-Coordinate Optimization}, 
  year={2026},
  volume={10},
  number={},
  pages={505-510},
  doi={10.1109/LCSYS.2026.3699405}}

@misc{pries2026fast,
  author       = {Pries, Lukas and Verhagen, Joris and Arrizabalaga, Jon and Tumova, Jana and Ryll, Markus and Manchester, Zachary},
  title        = {Fast and robust temporal logic planning via {ADMM}-based trajectory optimization},
  year         = {2026},
  howpublished = {arXiv:2609.23037},
  url          = {https://arxiv.org/abs/2609.23037},
}

@misc{rousseas2026operator,
  author       = {Rousseas, Panagiotis and Dimarogonas, Dimos V.},
  title        = {An operator-based approach to {STL}},
  year         = {2026},
  howpublished = {arXiv:2605.28092},
  url          = {https://arxiv.org/abs/2605.28092},
}

@article{rousseas2026feasibility,
  author       = {Rousseas, Panagiotis and Dimarogonas, Dimos V.},
  title        = {Feasibility-aware hybrid control for motion planning under signal temporal logics},
  journal      = {Nonlinear Analysis: Hybrid Systems},
  volume       = {61},
  note         = {Art. no. 101731},
  year         = {2026},
}

@inproceedings{mehdipour2019arithmetic,
  author       = {Mehdipour, Noushin and Vasile, Cristian-Ioan and Belta, Calin},
  title        = {Arithmetic-geometric mean robustness for control from signal temporal logic specifications},
  booktitle    = {Proceedings of the American Control Conference (ACC)},
  pages        = {1690--1695},
  year         = {2019},
}

@article{xiao_stl,
  author       = {Yu, Pian and Tan, Xiao and Dimarogonas, Dimos V.},
  title        = {Continuous-time control synthesis under nested signal temporal logic specifications},
  journal      = {IEEE Transactions on Robotics},
  volume       = {40},
  pages        = {2272--2286},
  year         = {2024},
  doi          = {10.1109/TRO.2024.3353081},
}

@book{lindemann2025formal,
  author       = {Lindemann, Lars and Dimarogonas, Dimos V.},
  title        = {Formal Methods for Multi-Agent Feedback Control Systems},
  publisher    = {The MIT Press},
  year         = {2025},
}

@inproceedings{maria,
  author       = {Charitidou, Maria and Dimarogonas, Dimos V.},
  title        = {Barrier function-based model predictive control under signal temporal logic specifications},
  booktitle    = {Proceedings of the European Control Conference (ECC)},
  pages        = {734--739},
  year         = {2021},
  doi          = {10.23919/ECC54610.2021.9655231},
}

@ARTICLE{eappen2026generalizable,
  author={Eappen, Joe and Xiong, Zikang and Iyengar, Shreyash S. and Jagannathan, Suresh},
  journal={IEEE Robotics and Automation Letters}, 
  title={Generalizable Multi-Agent Planning From Signal Temporal Logic Specifications via Diffusion}, 
  year={2026},
  volume={11},
  number={11},
  pages={12480-12487},
  doi={10.1109/LRA.2026.3730215}}

@inproceedings{liu2026zero,
  author       = {Liu, Ruijia and Hou, Ancheng and Yu, Xiao and Yin, Xiang},
  title        = {Zero-shot trajectory planning for signal temporal logic tasks},
  booktitle    = {Advances in Neural Information Processing Systems},
  volume       = {38},
  pages        = {130405--130442},
  year         = {2026},
}

@article{leung2023backpropagation,
  author       = {Leung, Karen and Ar{\'e}chiga, Nikos and Pavone, Marco},
  title        = {Backpropagation through signal temporal logic specifications: Infusing logical structure into gradient-based methods},
  journal      = {The International Journal of Robotics Research},
  volume       = {42},
  number       = {6},
  pages        = {356--370},
  year         = {2023},
}

@article{meng2023signal,
  author       = {Meng, Yue and Fan, Chuchu},
  title        = {Signal temporal logic neural predictive control},
  journal      = {IEEE Robotics and Automation Letters},
  volume       = {8},
  number       = {11},
  pages        = {7719--7726},
  year         = {2023},
}
